\pdfoutput=1
\documentclass[prb,reprint, epsfig,amssymb,bibliography,amsmath,footinbib]{revtex4-2}

\usepackage{blkarray}
\usepackage[dvipsnames]{xcolor}

\usepackage{amssymb,amsmath,bm,epsfig,graphicx,subfigure,hyperref}

\usepackage[utf8]{inputenc}
\usepackage[vietnamese, english]{babel}
\usepackage{chngcntr}
\usepackage{xcolor}
\usepackage{braket}
\usepackage{physics}
\usepackage{sidecap}
\usepackage{lipsum}
\usepackage{amsfonts}
\usepackage{amsmath}
\usepackage{amssymb}
\usepackage{tikz}
\usetikzlibrary{shapes}
\usepackage{xcolor}
\usepackage{wasysym}
\usepackage{array}
\usepackage{bbold}
\usepackage{tabularx}
\usepackage{mathdots}
\usepackage[normalem]{ulem}
\usepackage{cancel}
\usepackage{booktabs}
\usepackage{tabularx}
\usepackage{pdfpages}
\makeatletter
\AtBeginDocument{\let\LS@rot\@undefined}
\makeatother

\begin{document}
\title{\color{Blue}{Local Origins of Many-Body Gap Enhancement in Ideal Fractional Chern Insulators}}
\author{\foreignlanguage{vietnamese}{Võ Tiến Phong}$^{1,2,3}$}
\email{vophong@magnet.fsu.edu}
\author{\foreignlanguage{vietnamese}{Cyprian Lewandowski}$^{1,2,3}$}
\email{clewandowski@magnet.fsu.edu}
\affiliation{$^{1}$Department of Physics, Florida State University, Tallahassee, FL 32306, U.S.A.}
\affiliation{$^{2}$National High Magnetic Field Laboratory, Tallahassee, FL 32310, U.S.A.}
\affiliation{$^{3}$FSU Quantum, Florida State University, Tallahassee, FL 32310, U.S.A.}
\date{\today}

\begin{abstract}
In the class of flat ideal Chern bands with $\mathcal{C} = 1$, the Bloch wavefunction can be written as a product of the lowest-Landau-level wavefunction on the torus and a momentum-independent function that inherits its spatial modulation from the crystal field. For the dual-gate potential with gate-to-gate distance $2d_g$, we show that, at filling factor $\nu = 1/3$, the ground-state manifold of the power-series expansion of the interaction Hamiltonian up to order $d_g^5$ is exactly the lattice analog of the three-dimensional Laughlin manifold. The many-body gap is controlled primarily by the $d_g^3$-order two-body contact Hamiltonian in the relative angular momentum $m=1$ channel. In the limit  where  the $\mathbf{k}$-dependent normalization of the Bloch wavefunction is flat, this gap, in units of the corresponding Landau-level gap, can be rigorously bounded above and below by properties of the spatial modulation alone. We find that the \textit{lower} bound can  routinely be made larger than the Landau-level gap, which implies stability of the underlying fractionalized state. Our analysis  suggests  that a modulation profile with localized peaks  on  a sublattice can promote significant gap enhancement.
\end{abstract}

\maketitle

The experimental observations of fractional Chern insulators at zero applied magnetic field in superlattice graphene \cite{lu2024fractional,xie2025tunable,choi2025superconductivity, Aronson2025Displacement,butler20261,hadjri2026quantum} and transition metal dichalcogenide systems \cite{zeng2023thermodynamic,cai2023signatures,park2023observation,Xu2023Observation,ji2024local,redekop2024direct,park2026observation,Pan2026Optical,li2026signatures,holtzmann2026optical,chang2026evidence} provide an urgent research impetus to understand the origin of these exotic topologically ordered many-body ground states \cite{Wu2019Topological,Crepel2023Anomalous,Wang2024Fractional,Dong2024Anomalous,Zhou2024Fractional,Dong2024Theory,Guo2024Fractional,Yu2024Fractional,Soejima2024Anomalous,Lu2024FractionalChern,Jia2024Moire,Yang2025Fractional,hou2025stabilizing,Yu2025Moire,Wei2025Edge,Kwan2025Moire,Liu2025Characterization,tuo2025fractional,chen2025robust,chen2026fractional,He2026Fractional,aguilar2026fractional,Morales2026Band,Yan2026Anyon,Li2026Abelian,kwan2026regarding,regnault2026moir,ding2026composite,sarma2026quantum}. Beyond requiring a narrow isolated Chern band \cite{Neupert2011Fractional,Tang2011High,Sun2011Nearly,Regnault2011Fractional,sheng2011fractional,bergholtz2013topological,parameswaran2013fractional}, there exist several theoretical frameworks that propose analytic and geometric conditions believed to favor fractionalization of a partially filled Chern band. For example, in analogy to the Landau-level problem, uniform Berry curvature \cite{Girvin1986Magneto,Wu2012Zoology, Parameswaran2012Fractional, Roy2014Band, Scaffidi2014Exact, jackson2015geometric, Repellin2020Chern, Ledwith2020Fractional, Shi2026Effects} and quantum metric saturation (vanishing trace-condition violation) \cite{Roy2014Band,jackson2015geometric,Claassen2015Position,Lee2017Band,Ozawa2021Relations,Ledwith2022Family} have been proposed as possible figures of merit for fractional Chern insulating states. The latter condition has important consequences for the analytic structure of the corresponding wavefunctions. Namely, it implies that, up to exponential factors, the Bloch wavefunction is momentum-space holomorphic \cite{Wang2021Exact,Wang2022Hierarchy,Wang2023Origin,Liu2025Theory,cano2026ideal, Ledwith2020Fractional,Estienne2023Ideal,Li2025Variational}. Such a structure allows for the development of analytically controlled theories. There is also a parallel construction of vortexable bands that focuses on the real-space properties of the wavefunction \cite{Ledwith2023Vortexability,Fujimoto2025Higher}. Recently, using these analytic developments, Refs. \cite{Sarkar2026Similarity,zhang2026agentic,Zhang2026Beyond} have suggested mechanisms to optimize the many-body gap in these fractional Chern insulating systems by designing appropriate real-space envelope functions that multiply the lowest-Landau-level wavefunctions or by using higher vortexability. Complementarily, Ref. \cite{liu2026evaluate} has established a rigorous lower bound on the spectral gap in a class of vortexable bands, including the effects of nonuniform orbital normalization. The stability of an incompressible state is directly governed by its spectral gap. Thus, the enhancement of the many-body gap is crucial to both the understanding and realization of fractional Chern insulators. 

In this work, we make further theoretical advances in understanding the stability of ideal fractional Chern insulators. Using the realistic dual-gate screened Coulomb interaction, we expand the Hamiltonian in the gate distance $d_g$ with a bounded remainder. This makes rigorous the short-range power counting of Refs.~\cite{Trugman1985Exact,Ledwith2023Vortexability, zhang2026agentic}: the lattice analogs of the Laughlin states at $\nu=1/3$ span the kernel of the interaction Hamiltonian through fifth order in $d_g$ and are split only at order $d_g^7$ \cite{Laughlin1983Anomalous, Ledwith2023Vortexability,Trugman1985Exact}. The many-body gap is governed primarily by the two-body interaction at order $d_g^3$ that penalizes pairs with relative angular momentum $m=1$ \cite{Haldane1983Fractional,duncan1987hierarchy,wojs2000composite,Rezayi2000Incompressible,Morf2002Excitation}. By examining the analytic structure of this Hamiltonian, we show that, for uniform Bloch normalization, its gap is bounded above and below by the lowest-Landau-level gap on the same torus multiplied by factors that are fixed by the lattice-induced envelope function. The upper bound, anticipated as a scaling relation in Ref.~\cite{Sarkar2026Similarity} and  as an approximate operator identity in  Ref.~\cite{zhang2026agentic}, is proven here. A closely related lower bound, which also allows for nonuniform normalization, was recently derived for the plane and the sphere in Ref.~\cite{liu2026evaluate}. Working on the torus, we exploit the $2\times2$ Hermitian structure of the pair Hamiltonian to obtain the optimal constant of this lower bound and to show that it follows the upper bound, so that the gap exceeds that of the lowest Landau level by a factor that can be made large. Both bounds are improved by localizing electrons in real space, and the lower bound approaches the upper bound as the sublattice of localization centers becomes finer \cite{Sarkar2026Similarity}. Our bounds are controlled by the uniformity of the Bloch normalization, a weaker requirement than uniform Berry curvature \cite{Wu2012Zoology, Parameswaran2012Fractional, Roy2014Band, Scaffidi2014Exact, jackson2015geometric, Repellin2020Chern, Ledwith2020Fractional, Varjas2022Topological, Shi2026Effects, Wang2023Origin,  Wang2021Exact,Estienne2023Ideal}, but they do take advantage of vanishing trace-condition violation to preserve the holomorphic structure. While consistent with finite-size exact diagonalization results, our conclusions are based on analytic arguments applicable to any torus size. Therefore, our work establishes useful real-space recipes for realizing robust fractional states in a class of ideal Chern bands.

We consider an exactly flat ideal Chern band with $\mathcal{C} = 1$ whose Bloch wavefunctions are decomposable as \cite{Wang2021Exact, cano2026ideal, Ledwith2020Fractional,Wang2023Origin,Ledwith2023Vortexability,Estienne2023Ideal}
\begin{equation}
\label{eq: wavefunction decomposition - main text}
    \Psi_\mathbf{k}(\mathbf{r}) = \mathcal{N}_\mathbf{k}\psi_\mathbf{k}^\mathrm{0LL}(\mathbf{r}) \mathcal{B}(\mathbf{r}),
\end{equation}
where $\mathcal{N}_\mathbf{k}$ is a $\mathbf{k}$-dependent normalization constant, $\mathcal{B}(\mathbf{r})$ is a spatial modulation function that inherits structure from the crystal effects of the lattice, and $\psi_\mathbf{k}^\mathrm{0LL}(\mathbf{r})$ is the zeroth-Landau-level function on the torus. Using complex coordinates $z = x+iy$ and $k = k_x+ik_y$, we can write $\psi_\mathbf{k}^\mathrm{0LL}(z,\bar{z}) =N_\mathbf{0} \exp \left[ i\bar{k}z/2 \right] \tilde{\sigma}\left(z-z_k\right) \exp \left(-z\bar{z}/4\ell_B^2-k\bar{k}\ell_B^2/4 \right)$, where $\ell_B$ is the magnetic length determined by the unit cell area $A_\mathrm{UC} = 2\pi \ell_B^2$, $z_k = -ik\ell_B^2$, and $\tilde{\sigma}(z)$ is the modified Weierstrass sigma function defined on a lattice spanned by primitive vectors $\mathbf{a}_1$ and $\mathbf{a}_2$, $\Lambda = \lbrace n_1\mathbf{a}_1+n_2\mathbf{a}_2|n_1,n_2 \in \mathbb{Z}\rbrace$ \cite{haldane2018modular}. The $N_\mathbf{0}$ factor enforces unit-cell normalization of $\psi_\mathbf{k}^\mathrm{0LL}$. The modified Weierstrass sigma function $\tilde{\sigma}(z-z_k)$ is jointly entire in $z$ and $k$ and vanishes at lattice points $z-z_k\in \Lambda$. As $\tilde{\sigma}(z)$ is quasiperiodic, for $\mathbf{L} = n_1\mathbf{a}_1+n_2\mathbf{a}_2 \in \Lambda$, the zeroth-Landau-level wavefunction must satisfy $\psi^\mathrm{0LL}_\mathbf{k}(\mathbf{r}+\mathbf{L})= \xi(\mathbf{L})\exp \left[i \mathbf{k} \cdot \mathbf{L} +\frac{i}{2\ell_B^2} \left(\mathbf{L} \times \mathbf{r}\right)_z \right] \psi_\mathbf{k}^\mathrm{0LL}(\mathbf{r})$, where $\xi(\mathbf{L})=\left(-1\right)^{n_1+n_2+n_1n_2}$ is a sign factor. On the other hand, the Bloch wavefunctions are assumed to descend from a Hamiltonian \textit{without} a magnetic field and consequently must obey the usual Bloch condition: $\Psi_\mathbf{k}(\mathbf{r}+\mathbf{L}) = e^{i\mathbf{k}\cdot \mathbf{L}}\Psi_\mathbf{k}(\mathbf{r})$ for $\mathbf{L}\in \Lambda$. Therefore, we demand that $\mathcal{B}(\mathbf{r})$ transform according to the opposite rule:
\begin{equation}
\label{eq: B transform - main text}
    \mathcal{B}(\mathbf{r}+\mathbf{L}) = \xi(\mathbf{L})\exp \left[-\frac{i}{2\ell_B^2} \left(\mathbf{L} \times \mathbf{r}\right)_z \right] \mathcal{B}(\mathbf{r}).
\end{equation}
In other words, $\psi_\mathbf{k}^\mathrm{0LL}$ and $\mathcal{B}(\mathbf{r})$ experience magnetic fields of the same magnitude but opposite signs, so that the total wavefunction experiences no magnetic field at all.

Bloch bands that can be decomposed according to Eq. \eqref{eq: wavefunction decomposition - main text} are rather special. First, due to their analytic structure, for every fixed $\mathbf{k}$, the wavefunction must vanish somewhere in the unit cell, and for every fixed $\mathbf{r}$, the wavefunction must vanish somewhere in the Brillouin zone. Second, the trace of the quantum metric tensor $g_{\mu\nu}(\mathbf{k})$ saturates its lower bound given by the Berry curvature $\Omega(\mathbf{k})$ exactly \cite{Roy2014Band,Wang2021Exact,Ledwith2023Vortexability,Estienne2023Ideal}. However, it is worth highlighting that $\Omega(\mathbf{k})$ is \textit{not} uniform for any continuous $\mathcal{B}(\mathbf{r})$ satisfying Eq. \eqref{eq: B transform - main text} \cite{Varjas2022Topological,balian1981principe,low1985complete,battle1988heisenberg,benedetto1994differentiation,Zak1997Balian}. Third, under appropriate conditions, these bands are also Kähler bands \cite{Mera2021Kahler,Mera2021Engineering}. There exist semi-realistic material platforms, including certain limits of twisted bilayer graphene \cite{Tarnopolsky2019Origin,Ledwith2020Fractional}, twisted MoTe$_2$ \cite{Morales2024Magic,Yan2026Anyon}, and Aharonov-Casher systems \cite{Aharonov1979Ground,dubrovin1980ground,spasic2026designing}, that are well approximated by the decomposition in Eq. \eqref{eq: wavefunction decomposition - main text}. Therefore, these bands are quite interesting from both theoretical and practical points of view.

For the dual-gate Coulomb potential in the strongly screened limit, we now show that the many-body ground state at a filling of $\nu=1/3$ for ideal Chern bands satisfying Eq. \eqref{eq: wavefunction decomposition - main text} is exactly the lattice analog of the threefold-degenerate Laughlin manifold \cite{Trugman1985Exact,Rezayi1985Periodic,Haldane1985Finite,Ledwith2020Fractional,Wang2021Exact,Ledwith2023Vortexability,Estienne2023Ideal,yang2025equivalence,ji2026model}. Let us consider a torus spanned by $\mathbf{L}_1^\mathrm{Tor} = N_1\mathbf{a}_1$ and $\mathbf{L}_2^\mathrm{Tor} = N_2\mathbf{a}_2$, $\Lambda^\mathrm{Tor} = \lbrace n_1\mathbf{L}_1^\mathrm{Tor}+n_2\mathbf{L}_2^\mathrm{Tor}| n_1, n_2 \in \mathbb{Z} \rbrace$, that contains $N_\mathrm{UC} = N_1N_2$ unit cells and contains $N_\nu = \nu N_\mathrm{UC}$ electrons. The interaction Hamiltonian is $\hat{\mathcal{H}} = \frac{1}{2} \int_{\mathrm{Tor}\times \mathrm{Tor}} d^2\mathbf{r} d^2 \mathbf{r}' \mathcal{V}(\mathbf{r}-\mathbf{r}') \hat{\mathcal{P}}^\dagger(\mathbf{r},\mathbf{r'})\hat{\mathcal{P}}(\mathbf{r},\mathbf{r'})$,
where $\mathcal{V}(\mathbf{r})$ is the Coulomb interaction and $\hat{\mathcal{P}}(\mathbf{r},\mathbf{r'}) = \hat{c}(\mathbf{r}')\hat{c}(\mathbf{r})$, with $\hat{c}^\dagger(\mathbf{r})$ being the spatial creation operator. Upon projection onto our band of interest, we use $\hat{c}(\mathbf{r}) = \frac{1}{\sqrt{N_\mathrm{UC}}}\sum_{\mathbf{k} \in \mathrm{BZ}} \Psi_{\mathbf{k}}(\mathbf{r}) \hat{\Psi}_\mathbf{k}$ and $\hat{\mathcal{P}}(\mathbf{r},\mathbf{r}') = \frac{1}{N_\mathrm{UC}} \sum_{\mathbf{k},\mathbf{k}' \in \mathrm{BZ}} \Psi_{\mathbf{k}}(\mathbf{r}) \Psi_{\mathbf{k}'}(\mathbf{r}')\hat{\Psi}_{\mathbf{k}'} \hat{\Psi}_\mathbf{k}$, where $\hat{\Psi}^\dagger_\mathbf{k}$ is the band creation operator. Going to momentum space, with $\hat{\mathcal{F}}(\mathbf{r},\mathbf{r}') = \hat{\mathcal{P}}^\dagger(\mathbf{r},\mathbf{r'})\hat{\mathcal{P}}(\mathbf{r},\mathbf{r'})$ and $\hat{\mathcal{F}}(\mathbf{r},\mathbf{r}') = \sum_{\mathbf{p},\mathbf{p}'\in \Lambda_\mathrm{Tor}^*} \hat{\mathcal{F}}(\mathbf{p},\mathbf{p}') e^{i \mathbf{p} \cdot \mathbf{r}+i \mathbf{p}'\cdot \mathbf{r}'}$, the Hamiltonian now takes an especially simple form:
\begin{equation}
\label{eq: H interaction}
    \hat{\mathcal{H}} = \frac{A_\mathrm{Tor}}{2} \sum_{\mathbf{q} \in \Lambda_\mathrm{Tor}^*} \mathcal{V}(\mathbf{q}) \hat{\mathcal{F}}(-\mathbf{q},\mathbf{q}),
\end{equation}
where $A_\mathrm{Tor} = N_\mathrm{UC} A_\mathrm{UC}$ and $\mathcal{V}(\mathbf{q}) = 2\pi\ell_B\tanh\left( d_g q \right)/ q$, with $d_g$ being the distance between a gate and the active material. We have set $e^2 /4\pi\epsilon_0\epsilon_r \ell_B=1$. To proceed, we expand the Coulomb potential in a power series in $d_g$:
\begin{equation}
\label{eq: expansion of V - main text}
    \mathcal{V}(\mathbf{q}) = 2\pi \ell_B \left[ d_g - \frac{d_g^3q^2 }{3} + \frac{2d_g^5q^4 }{15} -\frac{R\left[ d_gq \right]}{q}\right],
\end{equation}
where only terms odd in $d_g$ survive because $\tanh$ is an odd function. The remainder $R(x)$ is bounded, with $0\leq R(x)\leq 17x^7/315$, which implies that our theory is analytically controlled for any $d_gq$. Substituting Eq. \eqref{eq: expansion of V - main text} into Eq. \eqref{eq: H interaction}, we can write the Hamiltonian as a power series in $d_g$ \cite{Zhang2026Beyond,zhang2026agentic,Trugman1985Exact,Ledwith2023Vortexability,Sarkar2026Similarity}:
\begin{equation}
    \begin{split}
        \hat{\mathcal{H}} &= d_g \hat{\mathcal{H}}_1 + d_g^3 \hat{\mathcal{H}}_3 + d_g^5 \hat{\mathcal{H}}_5 + \hat{\mathcal{H}}_R \\
        \hat{\mathcal{H}}_{2j+1} &= \pi\ell_B h_{2j+1} \int_\mathrm{Tor} d^2 \mathbf{Z} \left(\nabla_{\mathbf{v}}^{2}\right)^j \hat{\mathcal{F}} \left(\mathbf{Z}\pm\frac{\mathbf{v}}{2} \right) \bigg|_{\mathbf{v} = \mathbf{0}},
    \end{split}
\end{equation}
where $h_1= 1$, $h_3=1/3$, and $h_5=2/15$; $\hat{\mathcal{H}}_R$ is the remainder term; and $\mathbf{Z} = (\mathbf{r}+\mathbf{r}')/2$ and $\mathbf{v} = \mathbf{r}-\mathbf{r}'$ are the center-of-mass and relative coordinates. Using the bound on $R(x)$, we see that the remainder operator is bounded at order $d_g^7$: $\norm{\hat{\mathcal{H}}_R} \leq \left[\frac{17\pi \ell_B A_\mathrm{Tor} }{315} \sum_{\mathbf{q} \in \Lambda_\mathrm{Tor}^*} q^6 \norm{\hat{\mathcal{F}}(-\mathbf{q},\mathbf{q})}\right]d_g^7$, where the sum over $\mathbf{q}$ is finite because the form factors $\hat{\mathcal{F}}$ involve rapidly decaying Gaussians in $|\mathbf{q}|$. The other terms in $\hat{\mathcal{H}}$ are derivative contact interactions at $\mathbf{v} = \mathbf{0}$ \cite{Trugman1985Exact}. Due to the Pauli exclusion principle, $\hat{\mathcal{H}}_1$ can be discarded. Therefore, the first relevant interaction at small $d_g$ is of order $d_g^3$.

The third-order Hamiltonian $\hat{\mathcal{H}}_3$ can be written in a manifestly positive-semidefinite form \cite{Ledwith2020Fractional,zhang2026agentic, liu2026evaluate,Trugman1985Exact}:
\begin{equation}
\begin{split}
\label{eq: H_3 in terms of D in main text}
    \hat{\mathcal{H}}_3 &= \frac{1 }{3\pi N_\mathrm{UC}^2 \ell_B^3 }\int_\mathrm{Tor} d^2\mathbf{Z} \left[w(\mathbf{Z})\right]^2e^{ -\bar{Z}Z/\ell_B^2} \hat{U}_1^\dagger(\mathbf{Z}) \hat{U}_1(\mathbf{Z}), 
\end{split} 
\end{equation}
where $w(\mathbf{r}) = A_\mathrm{UC}\abs{\mathcal{B}(\mathbf{r})}^2$ is the squared modulus of the modulation function, $\hat{U}_1(Z)=\partial_v\hat{U}(Z,v)\big|_{v=0}$, and $\hat{U}(Z,v)$ is proportional to the analytic part of the pair operator $\hat{\mathcal{P}}(\mathbf{r},\mathbf{r}')$ without the $\mathcal{B}(\mathbf{r})\exp\left[-|\mathbf{r}|^2/4\ell_B^2 \right]$ factors. Here, $Z$ and $v$ are the complex versions of $\mathbf{Z}$ and $\mathbf{v}$. It is worth noting that $\hat{U}$ includes factors of $\mathcal{N}_\mathbf{k}$ in its definition, which constitute its only implicit dependence on $\mathcal{B}(\mathbf{r})$. The ground states of $\hat{\mathcal{H}}_3$ are precisely the states in the kernel of $\hat{\mathcal{H}}_3$ because $\hat{\mathcal{H}}_3 \succeq 0$. Clearly, if $\hat{U}_1(Z)\ket{\Phi} = 0$ for all $Z$, then $\ket{\Phi} \in \ker\hat{\mathcal{H}}_3$. Conversely, if $\hat{\mathcal{H}}_3 \ket{\Phi}=0$, then $\hat{U}_1(Z)\ket{\Phi} = 0$ on the set where $w(\mathbf{Z})>0,$ which is nonempty and open. Since $\hat U_1(Z)|\Phi\rangle$ is holomorphic in $Z$, it then vanishes for all $Z$. Using this condition, we can search for the kernel solutions in the space of possible $N_\nu$-body wavefunctions, $\Phi(\lbrace\mathbf{r}_i\rbrace )\propto \prod_{i=1}^{N_\nu} \mathcal{B}\left( \mathbf{r}_i\right) e^{-|z_i|^2/4\ell_B^2} f_\Phi(\lbrace z_i \rbrace)$, where $f_\Phi$ is antisymmetric under position exchanges and is holomorphic in each coordinate. Because $\hat{U}$ is essentially just the analytic part of the pair operator, the condition $\hat{U}_1(Z)\ket{\Phi} = 0$ implies that, with any $N_\nu-2$ coordinates fixed, $\partial_vf_\Phi(Z,v=0) = 0$, where $Z$ and $v$ are defined in terms of the remaining two coordinates $z_i$ and $z_j$. Due to wavefunction antisymmetry, this means that $f_\Phi$ must vanish at least as $(z_i-z_j)^3$ \cite{Rezayi1985Periodic,Trugman1985Exact} at pairwise particle coincidence. Furthermore, we require that the many-body wavefunction $\Phi$ be periodic around the torus $\Lambda^\mathrm{Tor}$. This condition is satisfied if the analytic part obeys $f_\Phi(z_i+L) = \xi(\mathbf{L}) \exp \left[ \frac{\bar{L}}{2\ell_B^2} \left( z_i+\frac{L}{2}\right) \right]f_\Phi(z_i)$ for $L\in\Lambda^\mathrm{Tor}$. The kernel solutions that satisfy all of these conditions are \cite{Laughlin1983Anomalous,liu2026evaluate, Rezayi1985Periodic, haldane2018modular}
\begin{equation}
 \label{eq: Phi solution - main text}
    \Phi_\mathrm{Laughlin}\left(\lbrace \mathbf{r}_i\rbrace \right) \propto \prod_{i=1}^{N_\nu}\mathcal{B}(\mathbf{r}_i) e^{-\frac{|z_i|^2}{4\ell_B^2} } \prod_{i<j}\left[ \tilde{\sigma}_\mathrm{Tor}\left(z_i-z_j \right)\right]^3\mathcal{G}\left(z_{\Sigma} \right),
\end{equation}
where $z_{\Sigma} = \sum_{i=1}^{N_\nu} z_i$, $\tilde{\sigma}_\mathrm{Tor}$ is the modified Weierstrass sigma function on $\Lambda^\mathrm{Tor}$ \cite{haldane2018modular}, and we choose $\mathcal{G}\left( z_\Sigma\right)$ to be
\begin{equation}
\begin{split}
 \label{eq: explicit functional form for G - main text}
    \mathcal{G}\left(z_\Sigma \right) &= \exp \left[ \frac{\pi}{A_\mathrm{Tor}} z_\Sigma\sum_{\mu=1}^3 \bar{c}_\mu\right] \prod_{\mu=1}^3 \tilde{\sigma}_\mathrm{Tor} \left( z_\Sigma - c_\mu \right), 
\end{split}
\end{equation}
where $\sum_{\mu=1}^3 c_\mu = \frac{1}{2} \left( N_2 + N_\nu \right) L_1^\mathrm{Tor}+\frac{1}{2} \left( N_1 + N_\nu \right) L_2^\mathrm{Tor}$. Eq. \eqref{eq: explicit functional form for G - main text} identifies $\mathcal{G}$ as a degree-three theta function on the torus, the space of which has dimension three \cite{mumford1983tata}. Therefore, the kernel of $\hat{\mathcal{H}}_3$ is three-dimensional and spanned by the solutions in Eq. \eqref{eq: Phi solution - main text}. These solutions are the lattice analogs of the threefold-degenerate Laughlin wavefunctions \cite{Yoshioka1983Ground,Tao1984Gauge,Niu1985Quantized,Haldane1985Many,Wen1990Ground}. The effects of the crystal enter the solutions via $\mathcal{B}(\mathbf{r})$, which implies the presence of ``holes" in real space that electrons are not allowed to occupy.

Interestingly, the solutions in Eq. \eqref{eq: Phi solution - main text} are also annihilated by $\hat{\mathcal{H}}_5$ \cite{Ledwith2023Vortexability,Trugman1985Exact}. This follows immediately because $\hat{\mathcal{H}}_5 \propto \int_\mathrm{Tor} d^2\mathbf{Z} w^2e^{ -\bar{Z}Z/\ell_B^2} \mathcal{Y}\hat{U}_1^\dagger\hat{U}_1$, where $\mathcal{Y}(\mathbf{Z}) = \frac{1}{8}\nabla_\mathbf{Z}^2\ln w(\mathbf{Z}) - \frac{1}{4\ell_B^2}$. Thus, the three lattice Laughlin states are zero modes of the Hamiltonian through order $d_g^5$. Any splitting among these zero modes must therefore be generated at order $d_g^7$. The leading correction to the kernel wavefunctions is of order $d_g^4$.

The preceding analysis shows that as $d_g\rightarrow 0$, an ideal Chern band hosts a threefold-degenerate ground-state manifold that is well approximated by the Laughlin solutions for any permissible $\mathcal{N}_\mathbf{k}$; whether it is topologically ordered depends on the modulation \cite{Moitra2026Instability}. We now show that this ground state is stable in the sense that it is gapped if the corresponding homogeneous Landau-level Hamiltonian on the torus is gapped. It should be noted that the Laughlin problem has recently been shown to be gapped on the sphere \cite{openai2026fock,gao2026improving,scheer2026hierarchy}. We denote the energies of the full Hamiltonian $\hat{\mathcal{H}}$ by $0\leq E_1(\hat{\mathcal{H}})\leq E_2(\hat{\mathcal{H}})\leq E_3(\hat{\mathcal{H}})\leq E_4(\hat{\mathcal{H}})\leq \dots$. Using the min-max principle applied to the zero modes, we find $E_3(\hat{\mathcal{H}}) = O(d_g^7)$ \cite{horn2012matrix}. By Weyl's inequality, $\abs{E_4(d_g^3\hat{\mathcal{H}}_3) -E_4(\hat{\mathcal{H}}) }\leq \norm{\hat{\mathcal{H}}-d_g^3\hat{\mathcal{H}}_3}$ \cite{horn2012matrix}. As $\norm{\hat{\mathcal{H}}-d_g^3\hat{\mathcal{H}}_3} = O(d_g^5)$, $\Delta(d_g) = E_4(\hat{\mathcal{H}})-E_3(\hat{\mathcal{H}}) = d_g^3 \Delta_3 + O(d_g^5)$, where $\Delta_3$ is the fourth eigenvalue of $\hat{\mathcal{H}}_3$. This analysis implies that, as $d_g\rightarrow 0$, the full many-body gap $\Delta(d_g)$ is controlled principally by the third-order gap $\Delta_3$.

We now study the gap structure of $\hat{\mathcal{H}}_3$. This is the short-range two-body interaction that penalizes two fermions approaching each other with relative angular momentum $m=1$. It is the lattice-generalized version of the first Haldane pseudopotential responsible for stabilizing the $\nu=1/3$ Laughlin state \cite{Haldane1983Fractional, Trugman1985Exact,Haldane1985Finite}. To make analytic progress, we now assume that $\abs{\mathcal{N}_\mathbf{k}}^2 = A_\mathrm{UC}$. In this case, Eq. \eqref{eq: H_3 in terms of D in main text} can be written as $\hat{\mathcal{H}}_3 = \frac{1}{12\pi N_\mathrm{UC}^2\ell_B^3} \int_\mathrm{Tor} d^2\mathbf{Z}w^2 \hat{D}^\dagger\hat{D}$, where $\hat{D}(\mathbf{Z}) = A_\mathrm{UC}N_\mathbf{0}^2 \sum_{\mathbf{k},\mathbf{k}'} e^{-(|k|^2+|k'|^2)\ell_B^2/4} e^{-|Z|^2/2\ell_B^2}h_{\mathbf{k},\mathbf{k}'}(Z)\hat{\Psi}_{\mathbf{k}'}\hat{\Psi}_\mathbf{k}$ and $h_{\mathbf{k},\mathbf{k}'}$ satisfies the transformation law, for $\mathbf{L}\in \Lambda$ and $\mathbf{Q} = \mathbf{k}+\mathbf{k}'$,
\begin{equation}
\label{eq: hkk in main text}
    h_{\mathbf{k},\mathbf{k}'}(Z+L) = e^{i\mathbf{Q}\cdot \mathbf{L}} \exp\left[ \frac{2\bar{L}}{2\ell_B^2} \left( Z+\frac{L}{2}\right) \right]h_{\mathbf{k},\mathbf{k}'}(Z).
\end{equation}
Eq. \eqref{eq: hkk in main text} is a degree-two transformation law, reflecting the fact that the Hamiltonian describes a charge-$2e$ pair that experiences two flux quanta per unit cell. The space of analytic functions satisfying Eq. \eqref{eq: hkk in main text} is two-dimensional \cite{mumford1983tata}. By choosing two appropriate orthonormal basis functions $\chi_s$, we can write $\hat{D} = \sum_{\mathbf{Q}\in \mathrm{BZ},s=1,2}\chi_{\mathbf{Q},s} \hat{d}_{\mathbf{Q},s}$ and the Hamiltonian in terms of a $2\times2$ Hermitian matrix:
\begin{equation}
\label{eq: H_3 in pair basis - main text}
    \begin{split}
        \hat{\mathcal{H}}_3 &= \frac{1 }{12\pi N_\mathrm{UC} \ell_B^3 } \sum_{\mathbf{Q}\in \mathrm{BZ},s,s'=1,2}\hat{d}_{\mathbf{Q},s'}^\dagger \mathbb{H}_{s',s}(\mathbf{Q}) \hat{d}_{\mathbf{Q},s},\\
        \mathbb{H}(\mathbf{Q}) &= \sum_{\mathbf{G}\in \Lambda^*} \left(w^2 \right)_\mathbf{G} e^{-|\mathbf{L}_\mathbf{G}|^2/8\ell_B^2+i\mathbf{Q}\cdot\mathbf{L}_\mathbf{G}/2} i^{n_1n_2} \sigma_x^{n_2}\sigma_z^{n_1},
    \end{split}
\end{equation}
where $\mathbf{L}_\mathbf{G} = \ell_B^2 \mathbf{e}_z \times \mathbf{G} = n_1\mathbf{a}_1+n_2\mathbf{a}_2$, $(w^2)_\mathbf{G}$ is the Fourier coefficient of $w^2$, and $\sigma_i$ are Pauli matrices. It is worth emphasizing that in the constant-$\mathcal{N}_\mathbf{k}$ approximation, the only dependence of $\hat{\mathcal{H}}_3$ on $\mathcal{B}(\mathbf{r})$ is through $(w^2)_\mathbf{G}$.

Eq. \eqref{eq: H_3 in pair basis - main text} allows us to establish rigorous bounds on $\Delta_3$. To compare with the corresponding Landau-level problem, we define $\hat{\mathcal{H}}_3^\mathrm{0LL}$ as the Hamiltonian in Eq. \eqref{eq: H_3 in pair basis - main text} with $\mathbb{H}(\mathbf{Q}) = \mathbb{1}$ for all $\mathbf{Q}$. As an operator statement, it is clear that $\lambda_\mathrm{min} \hat{\mathcal{H}}_3^\mathrm{0LL} \leq \hat{\mathcal{H}}_3 \leq \lambda_\mathrm{max} \hat{\mathcal{H}}_3^\mathrm{0LL}$ \cite{zhang2026agentic}, where $\lambda_\mathrm{min}$ and $\lambda_\mathrm{max}$ are the smallest and largest eigenvalues of $\mathbb{H}(\mathbf{Q})$, respectively. This upper bound is not optimal, so we focus only on the lower bound for now. The kernel of $\hat{\mathcal{H}}_3$ is the same as the kernel of $\hat{\mathcal{H}}_3^\mathrm{0LL}$, as both are annihilated by $\hat{U}_1$; states $\Phi$ orthogonal to $\ker \left[\hat{\mathcal{H}}_3 \right]$ are also orthogonal to $\ker \left[\hat{\mathcal{H}}_3^\mathrm{0LL} \right]$. For normalized $\Phi\perp \ker \left[\hat{\mathcal{H}}_3 \right]$ with $\Delta_3 = \bra{\Phi}\hat{\mathcal{H}}_3\ket{\Phi}$, $\Delta_3 \geq \lambda_\mathrm{min} \bra{\Phi}\hat{\mathcal{H}}_3^\mathrm{0LL}\ket{\Phi}\geq \lambda_\mathrm{min} \Delta_3^\mathrm{0LL}$, where $\Delta_3^\mathrm{0LL}$ is the smallest nonzero eigenvalue of $\hat{\mathcal{H}}_3^\mathrm{0LL}$. This analysis shows that the third-order gap $\Delta_3$ is at least as large as the corresponding Landau-level gap $\Delta_3^\mathrm{0LL}$ multiplied by $\lambda_\mathrm{min}$. We shall show models in which $\lambda_\mathrm{min} \gg 1$, illustrating that the modulated lattice fractional Chern state is much more stable than the corresponding Landau-level problem.

$\lambda_\mathrm{min}$ is the smallest contact weight that a pair of fermions in the lowest Landau level can experience. Mathematically, it is the minimum of the functional $\lambda_\mathrm{min}= \min_{\mathbf{Q},\varphi} \int_\mathrm{UC} d^2\mathbf{Z}\left[ w(\mathbf{Z})\right]^2 \abs{\varphi(\mathbf{Z})}^2$, where $\varphi$ is a normalized pair wavefunction. If we write $\mathbb{H} =\sum_{\mu=0,x,y,z} \mathbb{h}_\mu \sigma_\mu$, where $\mathbb{h}_\mu$ are the sums in Eq. \eqref{eq: H_3 in pair basis - main text} over $\mathbf{G} = m_1\mathbf{b}_1+m_2\mathbf{b}_2,$ where $\mathbf{b}_i$ are reciprocal lattice vectors, restricted to $(m_1,m_2)=(\mathrm{even},\mathrm{even})$ for $\mathbb{h}_0$, $(m_1,m_2)=(\mathrm{odd},\mathrm{even})$ for $\mathbb{h}_x$, $(m_1,m_2)=(\mathrm{odd},\mathrm{odd})$ for $\mathbb{h}_y$, and $(m_1,m_2)=(\mathrm{even},\mathrm{odd})$ for $\mathbb{h}_z$, then the lower eigenvalue of $\mathbb{H}(\mathbf{Q})$ is $\lambda_-(\mathbf{Q}) = \mathbb{h}_0(\mathbf{Q}) - \sqrt{\sum_{\mu=x,y,z}|\mathbb{h}_\mu(\mathbf{Q})|^2}$, and $\lambda_\mathrm{min} = \min_\mathbf{Q}\lambda_-(\mathbf{Q})$. Defining \cite{Sarkar2026Similarity,zhang2026agentic,abrikosov1957magnetic,Kleiner1964Bulk}
\begin{equation}
\label{eq: M_2 - main text}
    M_2 = \frac{1}{A_\mathrm{UC}} \int_\mathrm{UC} \left[w(\mathbf{r})\right]^2 d^2\mathbf{r} =\sum_{\mathbf{G}\in \Lambda^*}\abs{w_\mathbf{G}}^2,
\end{equation}
we can bound the various terms as $\abs{\mathbb{h}_0-M_2} \leq S_0 = \sum_{m_1,m_2 \text{ both even} \neq0} \abs{(w^2)_\mathbf{G}} e^{-|\mathbf{G}|^2\ell_B^2/8}$ and $\abs{\mathbb{h}_\mu} \leq S_\mu =\sum_\mu \abs{(w^2)_\mathbf{G}} e^{-|\mathbf{G}|^2\ell_B^2/8}$, where $\mu=x,y,z$ denotes the appropriate domain over $(m_1,m_2)$. Using these bounds, we obtain $M_2-S_0-\abs{\mathbf{S}} \leq \lambda_\mathrm{min},$ where $\mathbf{S}=(S_x,S_y,S_z)$. Therefore, to maximize $\lambda_\mathrm{min}$, and consequently the many-body gap, we need to simultaneously maximize $M_2$ and minimize $S_0$ and $\mathbf{S}$.

We now study the upper bound on $\Delta_3$. We consider a many-body magnetic translation operator $\mathbb{T}_{N_\nu}(\boldsymbol{\delta})$ \cite{Zak1964Magnetic,Zak1964Magnetic2,Haldane1985Many} that commutes with $\hat{\mathcal{H}}_3^\mathrm{0LL}$ and acts on $\hat{\mathcal{H}}_3$ as follows: $\mathbb{T}_{N_\nu}^\dagger(\boldsymbol{\delta})\hat{\mathcal{H}}_3\mathbb{T}_{N_\nu}(\boldsymbol{\delta}) = \frac{1}{12\pi N_\mathrm{UC}^2\ell_B^3} \int_\mathrm{Tor} d^2\mathbf{Z}\left[w(\mathbf{Z}-\boldsymbol{\delta})\right]^2 \hat{D}^\dagger(\mathbf{Z})\hat{D}(\mathbf{Z})$, where $\boldsymbol{\delta} = (m_1 \mathbf{L}_1^\mathrm{Tor}+m_2\mathbf{L}_2^\mathrm{Tor})/N_\mathrm{UC}$ and $0 \leq m_i < N_\mathrm{UC}$. By averaging over these translations, we obtain \cite{Sarkar2026Similarity,zhang2026agentic}
\begin{equation}
    \frac{1}{N_\mathrm{UC}^2}\sum_{\boldsymbol{\delta}} \mathbb{T}_{N_\nu}^\dagger(\boldsymbol{\delta})\hat{\mathcal{H}}_3\mathbb{T}_{N_\nu}(\boldsymbol{\delta}) = M_2 \hat{\mathcal{H}}^\mathrm{0LL}_3 + \hat{\mathcal{R}}_3,
\end{equation}
where $\hat{\mathcal{R}}_3$ is a remainder term that vanishes exponentially rapidly with increasing system size. Let $\Phi$ be orthogonal to $\ker\left[\hat{\mathcal{H}}_3\right]$ and satisfy $\bra{\Phi}\hat{\mathcal{H}}_3^\mathrm{0LL}\ket{\Phi}=\Delta_3^\mathrm{0LL}$. Because $\mathbb{T}_{N_\nu}(\boldsymbol{\delta})$ commutes with $\hat{\mathcal{H}}_3^\mathrm{0LL}$, $\mathbb{T}_{N_\nu}(\boldsymbol{\delta})\Phi$ is orthogonal to both $\ker\left[\hat{\mathcal{H}}_3\right]$ and $\ker\left[\hat{\mathcal{H}}_3^\mathrm{0LL}\right]$. Therefore, we have, up to exponentially small finite-size effects \cite{Sarkar2026Similarity,zhang2026agentic}
\begin{equation}
    \Delta_3 \leq \frac{1}{N_\mathrm{UC}^2}\sum_{\boldsymbol{\delta}} \bra{\mathbb{T}_{N_\nu}(\boldsymbol{\delta})\Phi}\hat{\mathcal{H}}_3\ket{\mathbb{T}_{N_\nu}(\boldsymbol{\delta})\Phi} = M_2\Delta_3^\mathrm{0LL}.
\end{equation}
Thus, we have shown that the third-order gap $\Delta_3$ is bounded above by $M_2\Delta_3^\mathrm{0LL}$. Optimizing both the lower and upper bounds on the gap therefore requires maximizing $M_2$.

\begin{figure}
    \centering
    \includegraphics[width=\linewidth]{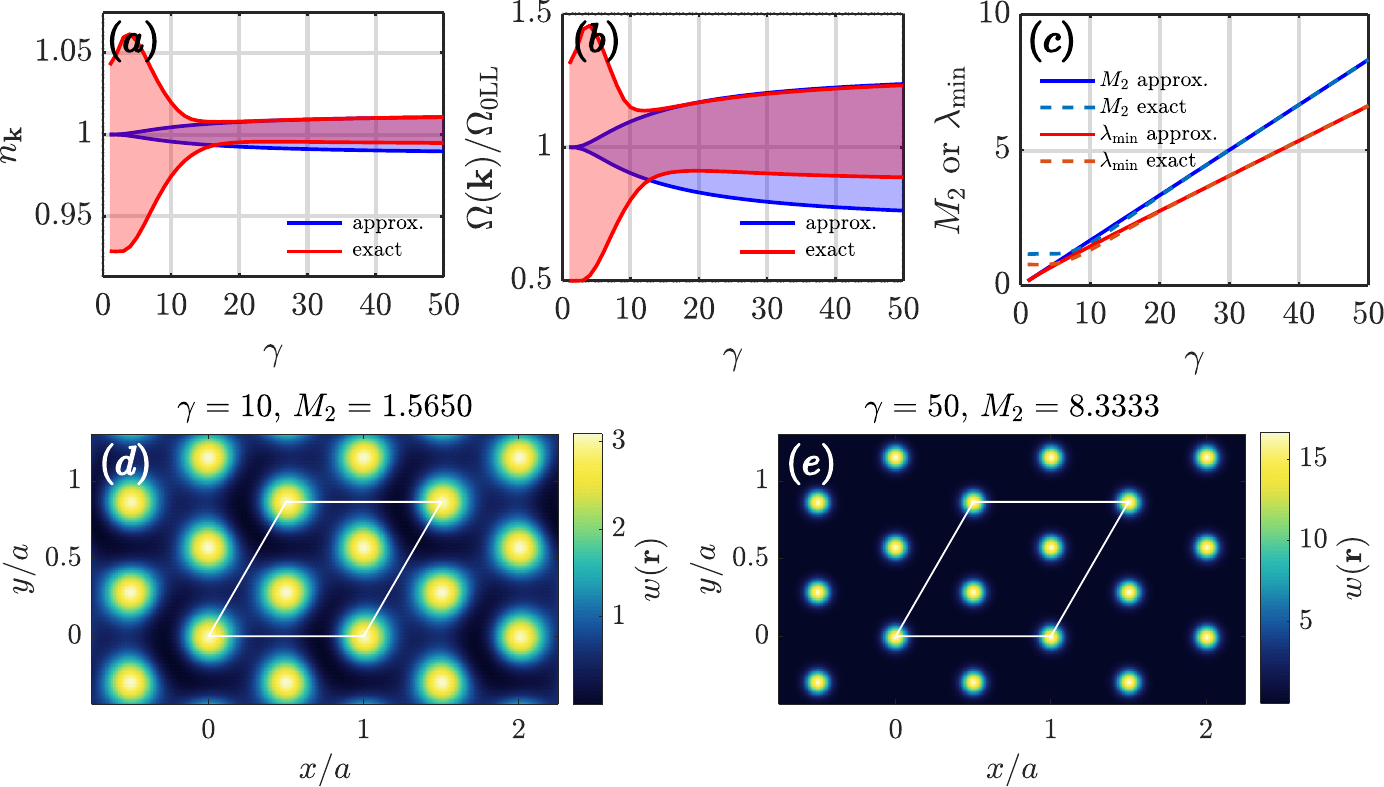}
    \caption{\textbf{Gaussian model on a triangular lattice defined by Eq. \eqref{eq: Gaussian b_n - main text} with $N_p = 3.$}  Here, $\kappa = 2\sqrt{3}$ and $\mathfrak{r} = \sqrt{3} \sqrt{4\pi/\sqrt{3}}$. The bounds of $n_\mathbf{k} = |\mathcal{N}_\mathbf
    k|/\sqrt{A_\mathrm{UC}}$ (a), the bounds of the Berry curvature $\Omega(\mathbf{k})$ (b), and $\lambda_\mathrm{min}$ and $M_2$ (c) computed exactly using Eq. \eqref{eq: Gaussian b_n - main text} and approximately using Eq. \eqref{eq: various quantities} and the approximate bounds for  $\Omega$ derived in \cite{SupplementaryInformation} as  functions of $\gamma$. Density plots of $w(\mathbf{r})$ for $\gamma = 10$ (d) and $\gamma = 50$ (e) showing three peaks per unit cell. $\Omega_\mathrm{0LL} = \ell_B^2$ is the constant Berry curvature of a Landau level. }
    \label{fig1}
\end{figure}

Our analysis advocates three conditions for optimizing the many-body gap in the $d_g\rightarrow 0$ limit:
\begin{enumerate}
    \item Flat $|\mathcal{N}_\mathbf{k}|^{-2}= A_\mathrm{UC}^{-1} \sum_{\mathbf{G}\in \Lambda^*} \xi \left(\mathbf{L}_\mathbf{G} \right) w_\mathbf{G} e^{-|\mathbf{G}|^2\ell_B^2/4}e^{i\mathbf{L}_\mathbf{G}\cdot \mathbf{k}}$. Fourier components at large $\abs{\mathbf{G}}$ are suppressed by the one-electron Landau-level blur factor. Therefore, to keep $\abs{\mathcal{N}_\mathbf{k}}$ relatively flat, we want to suppress $w_\mathbf{G}$ for small $\abs{\mathbf{G}}$.
    \item Large $M_2 = \sum_{\mathbf{G}\in \Lambda^*}\abs{w_\mathbf{G}}^2$. $M_2$ counts every harmonic of the weight $w$ without any Landau-level blur factor. In order to obtain $M_2 \gg 1$, we must include finite Fourier components at nonzero $\mathbf{G}$. In general, we need many such Fourier components. In real space, this implies that $w(\mathbf{r})$ should have significant fluctuations.
    \item Small $S_\mu=\sum_{\mathbf{G}\neq \mathbf{0},\mathbf{G}\in \mu}\abs{\left(w^2 \right)_\mathbf{G}} e^{-|\mathbf{G}|^2\ell_B^2/8}$. The Fourier coefficients of the squared weight are damped by the pair Landau-level blur factor. Thus, to keep $S_0$ and $\mathbf{S}$ small, we want to suppress the small-$\mathbf{G}$ coefficients of $w^2$.
\end{enumerate}
The first condition is required because the validity of our analysis depends on it, while the last two are required to raise the upper and lower bounds on $\Delta_3$. To satisfy all three conditions, we choose the weight $w$ and its square $w^2$ to be sharp but also to have a Fourier mode gap: vanishingly small harmonics of $w$ and of $w^2$ between $\mathbf{G} = \mathbf{0}$ and some shell $\abs{\mathbf{G}_\mathrm{gap}}$. We emphasize that $w$ having a Fourier mode gap does \textit{not} generically imply that $w^2$ does as well. However, if $w$ is periodic on a finer lattice $\Lambda'\supset \Lambda$, then both  $w$ and $w^2$ are guaranteed to have the same Fourier mode gap because $(\Lambda')^*\subset \Lambda^*$. This illustrates the utility of sublattice structure in minimizing $S_\mu$. Notice that the Hamiltonian is not invariant under translations of the finer lattice; only $w$ and $w^2$ are. The restriction of low-order harmonics of $w$ is also advocated by Ref. \cite{Sarkar2026Similarity}.

In our analysis, uniformity of the Berry curvature is not a requirement for fractionalization \cite{Wu2012Zoology, Parameswaran2012Fractional, Roy2014Band, Scaffidi2014Exact, jackson2015geometric, Repellin2020Chern, Ledwith2020Fractional, Varjas2022Topological, Shi2026Effects, Wang2023Origin, Wang2021Exact,Estienne2023Ideal}. The Berry curvature is given by $\Omega(\mathbf{k}) = \ell_B^2 +\frac{1}{2} \nabla^2_\mathbf{k} \ln |\mathcal{N}_\mathbf{k}|^{-2}$ \cite{Wang2021Exact,Wang2023Origin,Estienne2023Ideal}. If $\Omega$ is nearly flat, then $|\mathcal{N}_\mathbf{k}|$ is nearly flat as well, but the converse is not necessarily true. Since the Berry curvature never directly enters our calculations, we do not constrain it needlessly. Our numerical calculations also support the conclusion that homogeneous Berry curvature is not a necessary condition for fractionalization.

\begin{figure}
    \centering
    \includegraphics[width=\linewidth]{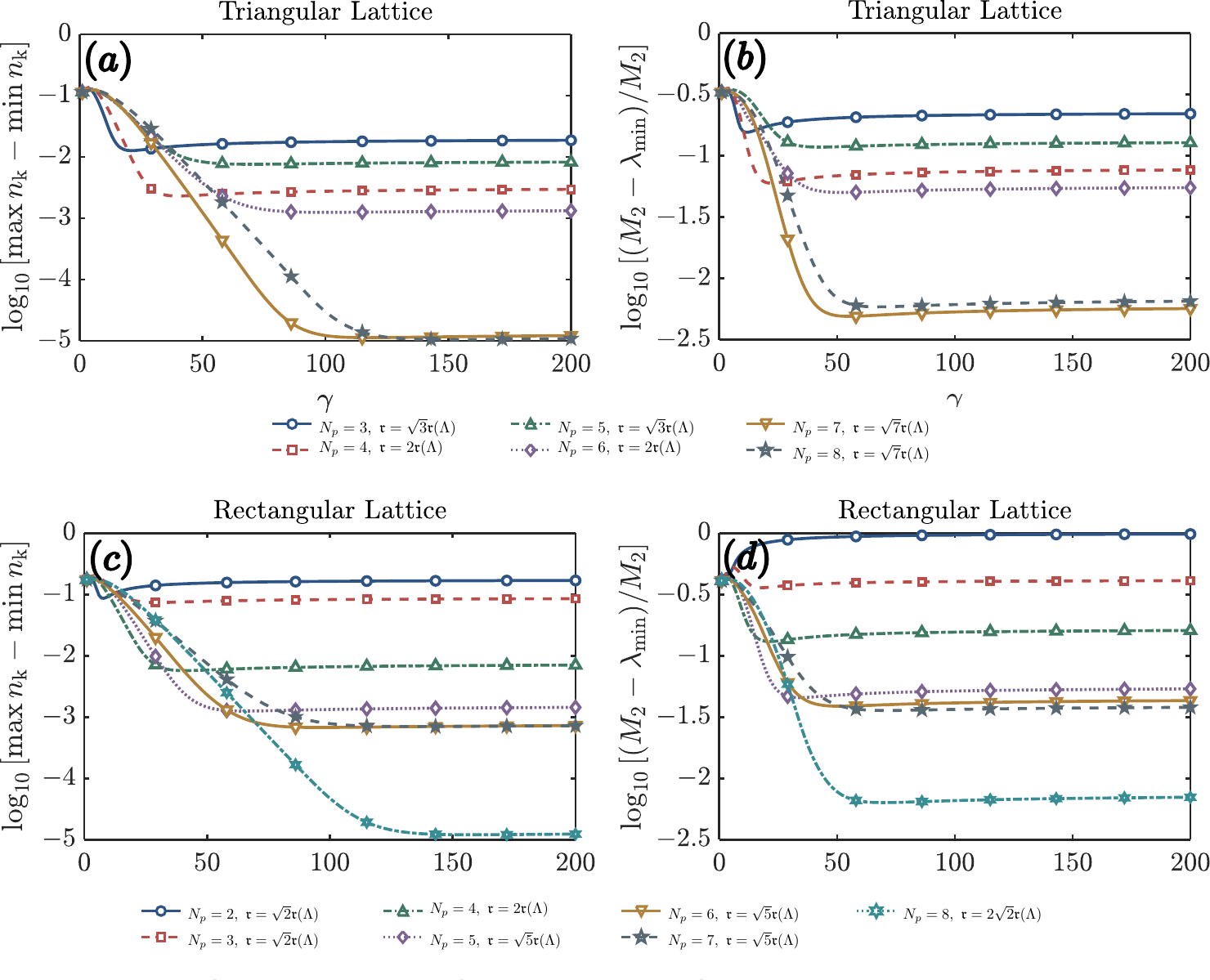}
    \caption{\textbf{Effect of sublattice structure.} $\log_{10}\left[\max n_\mathbf{k}-\min n_\mathbf{k}\right]$ as a function of $\gamma$ for various sublattice structures with different values of $N_p$ and $\mathfrak{r}$ on the triangular lattice (a) and the rectangular lattice (c). Variation of the width of the gap bracket $\log_{10}\left[ (M_2-\lambda_\mathrm{min})/M_2\right]$ as a function of $\gamma$ for various sublattice structures with different values of $N_p$ and $\mathfrak{r}$ on the triangular lattice (b) and the rectangular lattice (d). Here, $\mathfrak{r}(\Lambda)=\ell_B |\mathbf{b}_1|$. These simulations are done using the exact model in Eq. \eqref{eq: Gaussian b_n - main text} and \textit{not} the approximate model in Eq. \eqref{eq: Gaussian - main text}.}
    \label{fig3}
\end{figure}

To illustrate the conclusions above, we now present a class of models that satisfy all three conditions for gap enhancement. We consider a $w(\mathbf{r})$ profile of $N_p$ Gaussian peaks located at $\mathbf{r}_p$ within a unit cell, each with the same localization width $\ell_B/\sqrt{\gamma}$:
\begin{equation}
\label{eq: Gaussian - main text}
    w(\mathbf{r}) \simeq \frac{\gamma}{N_p} \sum_{p=1}^{N_p} \sum_{\mathbf{L} \in \Lambda} \exp \left(-\frac{\gamma \abs{\mathbf{r}-\mathbf{L}-\mathbf{r}_p}^2}{2\ell_B^2} \right).
\end{equation}
Similar Gaussian-peak models have also been studied in Ref. \cite{Sarkar2026Similarity}.  As $\gamma \rightarrow \infty$, many harmonics of $w$ proliferate. The purpose of including multiple peaks per unit cell is to build a sublattice structure to suppress the low-order harmonics as needed to keep $\mathcal{N}_\mathbf{k}$ flat and $S_\mu$ small. To realize this profile, we choose \cite{Gottesman2001Encoding,Menicucci2014Fault,Tzitrin2020Progress}
\begin{equation}
\label{eq: Gaussian b_n - main text}
    \mathcal{B}(\mathbf{r}) = \sum_{n=0}^\infty b_n \overline{\psi^\mathrm{nLL}_\mathbf{0}(\mathbf{r})}, \quad b_n \propto e^{-\tau n} \sum_{p=1}^{N_p} \psi_\mathbf{0}^\mathrm{nLL}(\mathbf{r}_p),
\end{equation}
where $\gamma = \coth(\tau/2)$. Expanding $\mathcal{B}(\mathbf{r})$  in terms of $\overline{\psi_\mathbf{0}^\mathrm{nLL}}$ guarantees that it transforms properly according to Eq. \eqref{eq: B transform - main text}. Our choice of $b_n$ makes $\mathcal{B}$ the heat kernel of the Landau-level problem \cite{davies1989heat}, where $\tau$ plays the role of time. As $\tau \rightarrow 0$ $(\gamma\rightarrow\infty)$, the square of Eq. \eqref{eq: Gaussian b_n - main text} becomes Eq. \eqref{eq: Gaussian - main text}. For large $\tau$, there are interference terms between different peaks that are not captured in Eq. \eqref{eq: Gaussian - main text}. In the limit where Eq. \eqref{eq: Gaussian - main text} is a good approximation, we obtain explicit formulas for the properties of interest:
\begin{equation}
\label{eq: various quantities}
    \begin{split}
    \frac{1}{\sqrt{1+\delta_N}} &\leq n_\mathbf{k}=\frac{|\mathcal{N}_\mathbf{k}|}{\sqrt{A_\mathrm{UC}}} \leq \frac{1}{\sqrt{1-\delta_N}},\\
    \delta_N &= \frac{1}{N_p}\sum_{\mathbf{G}\neq \mathbf{0}} \abs{ \sum_{p=1}^{N_p}e^{-i\mathbf{G}\cdot \mathbf{r}_p} } \exp \left[-\ell_B^2\abs{\mathbf{G}}^2\frac{2+\gamma}{4\gamma} \right],\\
        M_2 &= \frac{\gamma}{2N_p}, \\
         \frac{\lambda_\mathrm{min}}{M_2} &\simeq 1 - \kappa \exp \left[-\frac{\mathfrak{r}^2}{8} \left( 1+\frac{2}{\gamma}\right) \right],
    \end{split}
\end{equation}
where $0\leq \kappa\leq 6$ is a parameter that depends on the lattice structure and the distribution of the peaks within a unit cell, and $\mathfrak{r}=\ell_B\abs{\mathbf{G}_\mathrm{gap}}$ is the radius of the Fourier mode gap. As $\int_\mathrm{UC} w d^2\mathbf{r} = A_\mathrm{UC}$ is fixed, $M_2$ depends on both the number of peaks and their localization. At a fixed $N_p$, the more localized the peaks, the larger $M_2$ becomes. For a larger Fourier mode gap, $\mathfrak{r}$ increases, and the suppression factor $\kappa \exp \left[-\frac{\mathfrak{r}^2}{8} \left( 1+\frac{2}{\gamma}\right)\right]$ decreases. This enhances the value of $\lambda_\mathrm{min}$. The same reasoning applies to $\delta_N$: as $\mathfrak{r}\rightarrow \infty$, $\delta_N\rightarrow 0$, and $\mathcal{N}_\mathbf{k}$ becomes more uniform. In Fig. \ref{fig1}, we show an example on a triangular lattice with $\mathbf{a}_1 = a(1,0)$ and $\mathbf{a}_2 = a(1/2,\sqrt{3}/2)$, with $N_p=3$ peaks located at $\mathbf{r}_{j=0,1,2} = \frac{j}{3}\left(\mathbf{a}_1+\mathbf{a}_2\right)$. In Fig. \ref{fig1}(d,e), we show two examples of $w(\mathbf{r})$ at $\gamma = 10,50$, where the Gaussian peaks are clearly visible. In Fig. \ref{fig1}(a,b), we show the ranges of $n_\mathbf{k}$ and $\Omega(\mathbf{k})$ computed exactly in red and computed using Eq. \eqref{eq: various quantities} in blue. For $\gamma \gg 1$, we see that the two methods agree remarkably well for the upper bound. In the regime where the Gaussian approximation holds, $n_\mathbf{k}$ fluctuates by less than $2\%$ up to $\gamma=50$, while $\Omega(\mathbf{k})$ fluctuates by more than $20\%$ at $\gamma = 50$. This supports the observation that $n_\mathbf{k}$ can be relatively flat while the corresponding Berry curvature is not. In Fig. \ref{fig1}(c), we show $\lambda_\mathrm{min}$ and $M_2$ calculated exactly and approximately; the results of the two methods again agree as $\gamma\rightarrow \infty$. This is the Kapit-Mueller limit \cite{Kapit2010Exact,ji2026model}. As demonstrated, $\lambda_\mathrm{min}$ can reach values well above one for larger $\gamma$, implying that the \textit{lower} bound on $\Delta_3$ can be many times greater than $\Delta_3^\mathrm{0LL}$. In Fig. \ref{fig3}, we examine the effect of imposing a sublattice structure on $w(\mathbf{r})$. We use two different underlying lattice structures: triangular and rectangular. The details are specified in Ref. \cite{SupplementaryInformation}. For both lattice structures, as we increase the number of peaks $N_p$ within a unit cell, we also increase the Fourier spectral gap $\mathfrak{r}$, though not monotonically. This leads to the suppression of fluctuations of $n_\mathbf{k}$ and the tightening of the gap bracket $\left[\lambda_\mathrm{min},M_2\right]$ for sufficiently large $\gamma$.

\begin{figure}
    \centering
    \includegraphics[width=\linewidth]{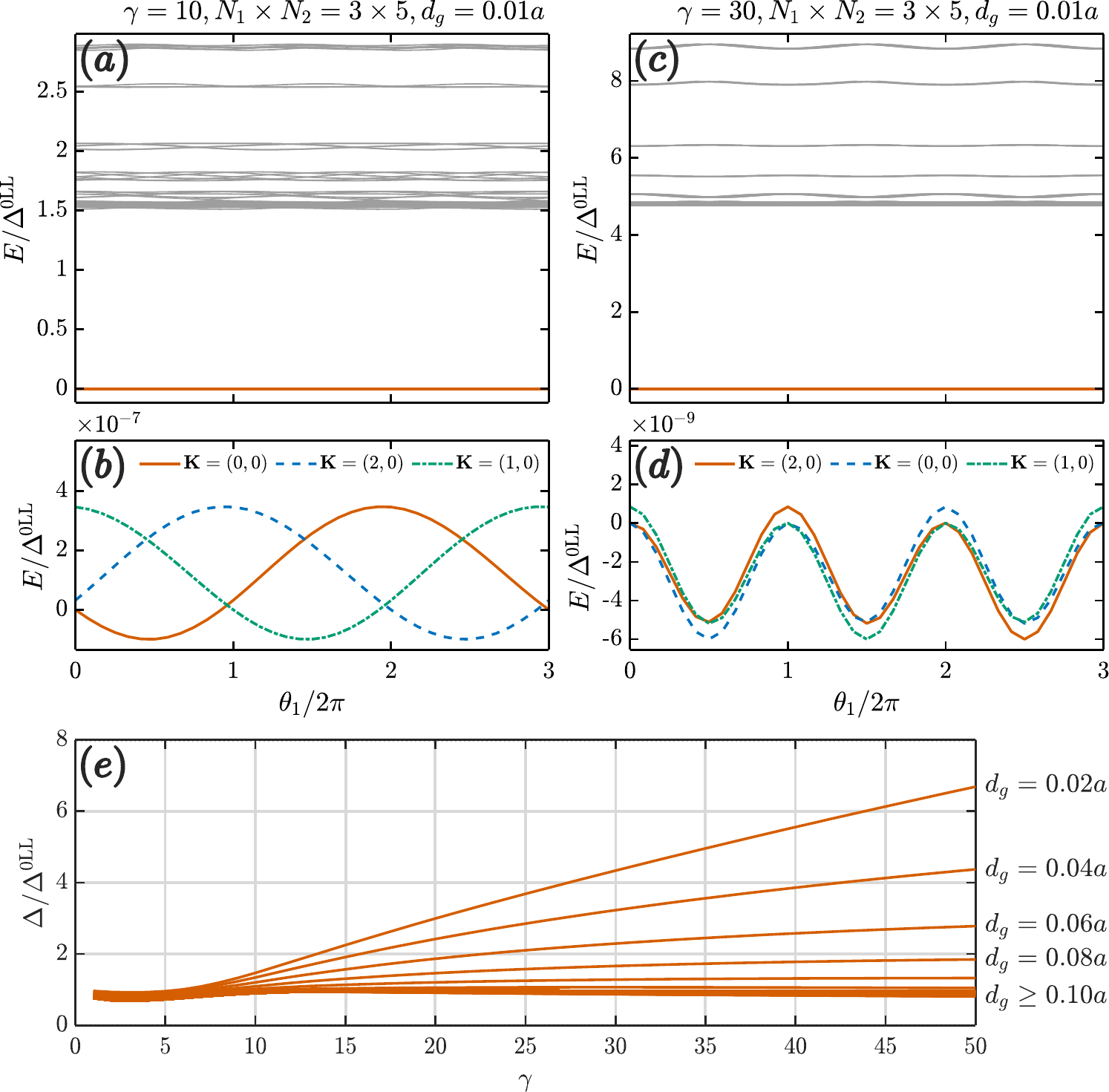}
    \caption{\textbf{Exact diagonalization results.} (a–d) Spectral flow for $d_g=0.01a\approx 0.027\ell_B$ under flux insertion. (a,c) Many-body energy spectra as functions of the twisted boundary angle $\theta_1$ for $\gamma=10$ and $\gamma=30$, respectively. The system contains $N_1\times N_2=3\times5$ unit cells at filling $\nu=1/3$. The lattice structure is the same as in Fig. \ref{fig1} with $N_p=3$. (b,d) Enlarged views of the three lowest-energy states, labeled by their momentum sectors $\mathbf{K}$. The three states exhibit spectral flow under flux insertion and remain separated from higher-energy excitations. (e) Evolution of the many-body gap as a function of $\gamma$ for different values of $d_g$. Energies are normalized by the corresponding Landau-level many-body gap $\Delta^\mathrm{0LL}$.}
    \label{fig2}
\end{figure}

Our work establishes rigorous bounds on the many-body gap for any lattice size in the limit where $d_g\rightarrow 0$ and $\mathcal{N}_\mathbf{k}$ is flat. We now show that our conclusions are fully consistent with finite-size exact diagonalization results. Using the same lattice as in Fig. \ref{fig1}, we show in Fig. \ref{fig2} the spectral flow of many-body states under flux insertion at $\nu=1/3$ on a torus with $N_1\times N_2=3\times 5$ unit cells for $\gamma=10$ (a,b) and $\gamma=30$ (c,d). In both cases, we observe three nearly degenerate states around zero energy that are separated from other states by a significant gap. These three states evolve cyclically under the insertion of three flux quanta \cite{Niu1985Quantized, Regnault2011Fractional}. We have also confirmed that the many-body Chern number is $\mathcal{C}_\text{many-body}=1$ \cite{fukui2005chern}. These independent verifications confirm that the ground state is indeed a fractional Chern insulator and not a competing state like a Wigner crystal or a charge-density wave. For $\gamma=10$, the many-body gap from exact diagonalization is $\Delta \approx 1.512 \Delta^\mathrm{0LL}$, where $\Delta^\mathrm{0LL}$ is the corresponding Landau-level gap. At this $\gamma$, $M_2 \approx 1.565 \text{ (exact) or }1.667 \text{ (approx.)}$ and $\lambda_\mathrm{min} \approx 1.316 \text{ (exact) or }1.446 \text{ (approx.)}$. For $\gamma=30$, the many-body gap from exact diagonalization is $\Delta \approx 4.764 \Delta^\mathrm{0LL}$, where $\Delta^\mathrm{0LL}$ is the corresponding Landau-level gap. At this $\gamma$, $M_2 \approx 4.998 \text{ (exact) or } 5.000 \text{ (approx.)}$ and $\lambda_\mathrm{min} \approx 4.050 \text{ (exact) or }4.049 \text{ (approx.)}$. In both cases, we see that the numerically calculated gaps lie within the bounds $\lambda_\mathrm{min}\leq \Delta/\Delta^\mathrm{0LL} \leq M_2$ for values of $\lambda_\mathrm{min}$ and $M_2$ calculated both exactly and using the Gaussian approximation. In Fig. \ref{fig2}(e), we show the many-body gap $\Delta$ as a function of $\gamma$ for various values of $d_g$. We see that for $d_g\lesssim0.1a$, the gap increases as localization increases. However, for larger $d_g$, this gain does not survive. This is consistent with the $d_g\rightarrow 0$ analysis. Therefore, our analytic arguments are fully supported by finite-size numerical evidence.

In this work, we have proposed an analytically controlled framework to understand the enhancement of the many-body gap of fractional Chern insulators in ideal Chern bands. For uniform Bloch normalization, we have established rigorous lower and upper bounds on the gap in terms of the corresponding lowest-Landau-level gap and the spatial modulation of the Bloch wavefunction envelope. Our analysis identifies three complementary conditions for gap enhancement: nearly uniform Bloch normalization, large real-space fluctuations of the modulation weight, and suppression of the weight's low-order Fourier harmonics through the inclusion of a sublattice structure. Interestingly, we do not find nearly uniform Berry curvature to be a necessary condition for fractionalization. In addition to our analytic analysis, we present numerical calculations that support this perspective. All in all, our work provides quantitative real-space criteria for designing ideal Chern bands that support robust fractional Chern insulators. It is an interesting future research direction to search for realistic platforms in which to experimentally examine the proposed design principles.

This work has been synthesized from extensive interactions between dual sources of intelligence: natural (the authors) and artificial (Claude Opus 5.5, Claude Fable 5.1, Claude Fable 5.2, and GPT-5.6 Sol). The principal ideas originated from the human authors, but most of the technical derivations and numerical simulations were aided by the artificial sources. The human authors hereby certify the veracity of all that is presented on these pages and are solely responsible for its content. V.T.P. was supported by the ACS-Moore Postdoctoral Bridge Award in Quantum Materials. V.T.P. and C.L. were supported  by NSF CAREER grant No. DMR-2543710.

\bibliography{references}

\clearpage

\setcounter{equation}{0}
\setcounter{figure}{0}
\renewcommand{\theequation}{S\arabic{equation}}
\renewcommand{\thefigure}{S\arabic{figure}}
\renewcommand{\thetable}{S\Roman{table}}
\renewcommand{\bibnumfmt}[1]{[#1]}
\renewcommand{\citenumfont}[1]{#1}

\onecolumngrid
\begin{center}
\Large
    Supplementary Information
\end{center}
 
\tableofcontents

\section{Landau-Level Wavefunctions}
 
\subsection{Quasiperiodicity}
\label{sec: Quasiperiodicity}
 
In this section, we review the properties of Landau-level wavefunctions, primarily to set a consistent notation. The Hamiltonian for a free particle in a magnetic field is given by $\mathcal{H} = \frac{1}{2m} \mathbf{\Pi} \cdot \mathbf{\Pi},$ where $\mathbf{\Pi} = \mathbf{p} -e\mathbf{A}(\mathbf{r}),$ $\mathbf{p} = -i\hbar \nabla_\mathbf{r},$ $\mathbf{A}(\mathbf{r}) = B(-y,x)/2,$  $\mathbf{B}=B\hat{z},$ $B>0,$ and $e>0.$ We have chosen the symmetric gauge for the vector potential $\mathbf{A}(\mathbf{r}).$ Defining the magnetic length $\ell_B = \sqrt{\hbar/eB},$ cyclotron frequency $\omega_c = eB/m,$ $z = x+iy,$ $\bar{z} = x-iy,$ $\partial_z = \frac{1}{2} \left( \partial_x-i\partial_y \right),$ $\partial_{\bar{z}} = \frac{1}{2} \left( \partial_x+i\partial_y \right),$ the Hamiltonian is $\mathcal{H} = \hbar \omega_c \left( \hat{a}^\dagger\hat{a}+\frac{1}{2} \right),$ where 
\begin{equation}
    \begin{split}
        \hat{a} = \sqrt{2}\ell_B \left(\partial_{\bar{z}} + \frac{z}{4\ell_B^2} \right), \quad
        \hat{a}^\dagger = \sqrt{2}\ell_B \left(-\partial_z + \frac{\bar{z}}{4\ell_B^2} \right).
    \end{split}
\end{equation}
We write the $n^\mathrm{th}$ Landau level wavefunctions $\psi^\mathrm{nLL}(z,\bar{z}),$ where internal indices are left implicit for now. The zeroth Landau level wavefunctions are defined by the property that $\hat{a}\psi^\mathrm{0LL}(z,\bar{z}) = 0,$ which implies that they are $\psi^\mathrm{0LL} = f(z) \exp \left(-z\bar{z}/4\ell_B^2 \right),$ where $f(z)$ is a holomorphic function \cite{Girvin1984Formalism}: $\partial_{\bar{z}} f=0$. Higher Landau level wavefunctions are obtained by repeated application of $\hat{a}^\dagger$: $\psi^\mathrm{nLL}(z,\bar{z}) = \left(n!\right)^{-\frac{1}{2}} \left(\hat{a}^\dagger\right)^n \psi^\mathrm{0LL}(z,\bar{z}).$ Throughout, overlines are used to denote complex conjugation.

We choose $f(z)$ to satisfy quasiperiodic boundary conditions on a real-space torus defined by two primitive translation vectors $\mathbf{a}_1 = \left(a_{1,x},a_{1,y}\right)$ and $\mathbf{a}_2=\left(a_{2,x},a_{2,y}\right)$; we also define complex numbers $a_1=a_{1,x}+ia_{1,y}$ and $a_2=a_{2,x}+ia_{2,y}.$ In any gauge for the magnetic vector potential, the Hamiltonian is not invariant under ordinary translation in both directions, but it is invariant under magnetic translation, although the explicit representation depends on the gauge chosen. In the symmetric gauge, we define the magnetic translation operator as $    \mathbb{T}(\mathbf{L}) = \exp \left( \frac{i}{\hbar} \mathbf{L} \cdot \mathbf{K} \right),$ where $\mathbf{K} = \mathbf{p} +e\mathbf{A}(\mathbf{r})$. Because $\left[K_i,\Pi_j \right] = 0,$ the magnetic translation operator commutes with the Hamiltonian, $\left[ \mathbb{T}(\mathbf{L}) , \mathcal{H} \right]=0.$ Because of this, for a fixed $\mathbf{L}$, we can find simultaneous eigenstates of the Hamiltonian and magnetic translation. The action of the magnetic translation operator on any wavefunction (though for our present interest, we only consider Landau-level wavefunctions here) is \cite{Zak1964Magnetic, Zak1964Magnetic2}
\begin{equation}
\label{eq: Landau level transformation}
    \mathbb{T}(\mathbf{L}) \psi^\mathrm{nLL}(\mathbf{r}) = \exp \left[ -\frac{ie}{2\hbar} \mathbf{B} \cdot \left(\mathbf{L} \times \mathbf{r}\right) \right] \psi^\mathrm{nLL}(\mathbf{r}+\mathbf{L}).
\end{equation}
Using the Baker–Campbell–Hausdorff formula and $\left[K_x,K_y \right] = -i \hbar^2\ell_B^{-2}$, we have $\mathbb{T}(\mathbf{L}')\mathbb{T}(\mathbf{L}) = \exp \left[\frac{ie}{2\hbar} \mathbf{B} \cdot \left(\mathbf{L}'\times\mathbf{L} \right)  \right]\mathbb{T}(\mathbf{L}'+\mathbf{L})$. This implies that the magnetic translation operators do \textit{not} generally commute:
\begin{equation}
    \mathbb{T}(\mathbf{L}')\mathbb{T}(\mathbf{L}) = \exp \left[\frac{ie}{\hbar} \mathbf{B} \cdot \left(\mathbf{L}'\times\mathbf{L} \right)  \right]\mathbb{T}(\mathbf{L})\mathbb{T}(\mathbf{L}').
\end{equation}
We consider an integral flux piercing the fundamental unit cell $e\mathbf{B}\cdot \left(\mathbf{a}_1\times\mathbf{a}_2\right)/h = N_\phi=1,$ in which case, the translation operators do commute for $\mathbf{L}' = n_1'\mathbf{a}_1+n_2'\mathbf{a}_2$ and $\mathbf{L} = n_1\mathbf{a}_1+n_2\mathbf{a}_2$:
\begin{equation}
\begin{split}
     \mathbb{T}(\mathbf{L}')\mathbb{T}(\mathbf{L})  &= \exp \left[2\pi i \left(n_1'n_2-n_2'n_1\right) \right] \mathbb{T}(\mathbf{L})\mathbb{T}(\mathbf{L}').   
\end{split}
\end{equation}
Using this commutation and the projective composition law above, we can factorize a general translation into its components
\begin{equation}
   \mathbb{T}(n_1\mathbf{a}_1+n_2\mathbf{a}_2)= \left(-1\right)^{n_1n_2}\mathbb{T}(\mathbf{a}_2)^{n_2}\mathbb{T}(\mathbf{a}_1)^{n_1}. 
\end{equation}
We choose eigenfunctions $\psi_\mathbf{k}^\mathrm{nLL}(\mathbf{r})$ labeled by $\mathbf{k}$ so that they transform in the following ways
\begin{equation}
\label{eq: two different conventions}
\begin{split}
    \text{Convention 1: }  &\mathbb{T}(n_1\mathbf{a}_1+n_2\mathbf{a}_2)\psi_\mathbf{k}^\mathrm{nLL}(\mathbf{r}) = \left(-1\right)^{n_1+n_2+n_1n_2} \exp \left[ i\mathbf{k} \cdot \left(n_1\mathbf{a}_1+n_2\mathbf{a}_2\right)\right]\psi_\mathbf{k}^\mathrm{nLL}(\mathbf{r}),\\
    \text{Convention 2: }  &\mathbb{T}(n_1\mathbf{a}_1+n_2\mathbf{a}_2)\psi_\mathbf{k}^\mathrm{nLL}(\mathbf{r}) = \left(-1\right)^{n_1n_2} \exp \left[ i\mathbf{k} \cdot \left(n_1\mathbf{a}_1+n_2\mathbf{a}_2\right)\right]\psi_\mathbf{k}^\mathrm{nLL}(\mathbf{r}).   
\end{split}
\end{equation}
The phase factor $(-1)^{n_1+n_2}$ is a choice of lattice character or, equivalently, of momentum-space origin, while the phase factor $(-1)^{n_1n_2}$ originates from the projective magnetic-translation algebra that is absent in ordinary translation. Convention 1 is more convenient because it can be represented by the modified Weierstrass sigma function \cite{haldane2018modular}. Therefore, in this section, we adopt Convention 1. In this case, the Landau-level Bloch wavefunctions obey twisted boundary conditions, with $\xi(\mathbf{L}=n_1\mathbf{a}_1+n_2\mathbf{a}_2) = (-1)^{n_1+n_2+n_1n_2},$
\begin{equation}
     \psi^\mathrm{nLL}_\mathbf{k}(\mathbf{r}+\mathbf{L})= \xi(\mathbf{L})\exp \left[i \mathbf{k} \cdot \mathbf{L} +\frac{i}{2\ell_B^2} \mathbf{e}_z \cdot \left(\mathbf{L} \times \mathbf{r}\right) \right] \psi_\mathbf{k}^\mathrm{nLL}(\mathbf{r}).
\end{equation}
We notice that translation by $\mathbf{L}$ causes the wavefunction to acquire a pure phase. In complex coordinates, this implies that for $L=L_x+iL_y$
\begin{equation}
    \psi_\mathbf{k}^\mathrm{nLL}(z+L,\bar{z}+\bar{L}) = \xi(\mathbf{L})e^{i\mathbf{k} \cdot \mathbf{L}} \exp \left[  \frac{\bar{L}z-\bar{z}L}{4\ell_B^2}  \right]\psi_\mathbf{k}^\mathrm{nLL}(z,\bar{z}).
\end{equation}
For the zeroth Landau level, this means that the holomorphic function transforms as follows under lattice translation
\begin{equation}
\label{eq: quasiperodicity of f}
    f_\mathbf{k}(z+L) = \xi(\mathbf{L})e^{i\mathbf{k}\cdot \mathbf{L}} \exp \left[ \frac{\bar{L}}{2\ell_B^2}\left(z+\frac{L}{2}\right) \right] f_\mathbf{k}(z).
\end{equation}
Since $f(z)$ is holomorphic, it cannot satisfy strict periodicity unless it is a constant function.  Quasiperiodicity in the form of Eq. \eqref{eq: quasiperodicity of f} admits more general holomorphic functions. The holomorphic function $f_\mathbf{k}(z)$ can be represented by the modified Weierstrass sigma function defined on the lattice $\Lambda=\lbrace n_1a_1+n_2a_2|n_1,n_2\in\mathbb{Z}\rbrace$, which obeys the following quasiperiodicity condition: $ \tilde{\sigma}(z+L) = \xi\left(L\right)\exp \left[ \frac{\pi\bar{L}}{A_\mathrm{UC}} \left(z+ \frac{L}{2} \right) \right] \tilde{\sigma}(z),$ where $A_\mathrm{UC} = |\mathbf{a}_1\times\mathbf{a}_2|=2\pi \ell_B^2.$ We claim that the following representation obeys the proper quasiperiodicity
\begin{equation}
    f_\mathbf{k}(z) = \exp \left[ \frac{i\bar{k}z}{2}\right] \tilde{\sigma}\left(z-z_k\right),
\end{equation}
where $z_k=-ik\ell_B^2$ and $k=k_x+ik_y.$ Up to normalization $N_\mathbf{k}$, we can write the zeroth Landau-level wavefunction as $\psi_\mathbf{k}^\mathrm{0LL}(z,\bar{z}) =N_\mathbf{k} \exp \left[ i\bar{k}z/2\right] \tilde{\sigma}\left(z-z_k\right) \exp \left(-z\bar{z}/4\ell_B^2 \right).$

In momentum space, let $\mathbf{b}_i$ be primitive reciprocal lattice vectors such that $\mathbf{a}_i \cdot \mathbf{b}_j = 2\pi \delta_{ij}.$ We denote a reciprocal lattice vector by $\mathbf{G} = m_1\mathbf{b}_1+m_2\mathbf{b}_2.$ In complex notation, with $G = m_1b_1+m_2b_2$ and $b_i = b_{i,x}+ib_{i,y},$ we can choose $\ell_B^2b_1 = -ia_2$ and $\ell_B^2b_2 = ia_1$ so that $-iG\ell_B^2 = m_2a_1-m_1a_2 = -L_G \in \Lambda.$ We have
\begin{equation}
\begin{split}
  f_{\mathbf{k}+\mathbf{G}}(z) &= \exp \left[ \frac{i\bar{G}z}{2}\right] \exp \left[ \frac{i\bar{k}z}{2}\right] \tilde{\sigma}\left(z-z_{k}+L_G\right) = \xi\left(L_G\right)\exp \left[ \frac{i\bar{G}z}{2}\right]\exp \left[ \frac{-i\bar{G}}{2} \left(z-z_k+ \frac{iG\ell_B^2}{2} \right) \right] f_\mathbf{k}(z)\\
  &= \xi\left(L_G \right) \exp \left[ \frac{\bar{G}k\ell_B^2}{2} + \frac{G\bar{G} \ell_B^2}{4} \right] f_\mathbf{k}(z).
\end{split}
\end{equation}
In order that the full wavefunction only acquires an overall phase with translations by $\mathbf{G},$ we choose the normalization as follows:
$N_{\mathbf{k}+\mathbf{G}} = \exp \left[ -(\bar{G}k+G\bar{k}+G\bar{G})\ell_B^2/4  \right]N_\mathbf{k}.$
With this, the wavefunction transforms as follows in momentum space
\begin{equation}
\label{eq: Transformation in momentum space}
\psi_{\mathbf{k}+\mathbf{G}}^\mathrm{0LL}(\mathbf{r}) = \xi\left( L_G\right) \exp \left[ \frac{i\ell_B^2}{2} \mathbf{e}_z \cdot (\mathbf{G} \times \mathbf{k}) \right]\psi_{\mathbf{k}}^\mathrm{0LL}(\mathbf{r}).
\end{equation}
We can prove Eq. \eqref{eq: Transformation in momentum space} using a constructive approach. Let $\mathbf{L}_\mathbf{k} = \ell_B^2 (-k_y,k_x) = \ell_B^2 \mathbf{e}_z\times\mathbf{k}.$ We claim that $\psi_\mathbf{k}^\mathrm{0LL}(\mathbf{r}) = \mathbb{T}\left(\mathbf{L}_\mathbf{k} \right) \psi_\mathbf{0}^\mathrm{0LL}(\mathbf{r}).$ This follows from
\begin{equation}
    \mathbb{T}\left(\mathbf{L}_\mathbf{k} \right) \psi_\mathbf{0}^\mathrm{0LL}(\mathbf{r}) =\exp \left[ -\frac{i}{2\ell_B^2} \mathbf{e}_z \cdot \left(\mathbf{L}_\mathbf{k} \times \mathbf{r}\right) \right] \psi_\mathbf{0}^\mathrm{0LL}(\mathbf{r}+\mathbf{L}_\mathbf{k}) = N_\mathbf{0}\exp \left(-\frac{k\bar{k}\ell_B^2}{4} \right) \exp \left[ \frac{i\bar{k}z}{2}\right] \tilde{\sigma}\left(z-z_k\right) \exp \left(-\frac{z\bar{z}}{4\ell_B^2} \right) = \psi_\mathbf{k}^\mathrm{0LL}(\mathbf{r}),
\end{equation}
where we identify $N_\mathbf{k} = N_\mathbf{0}\exp \left(-k\bar{k}\ell_B^2/4 \right).$ The constant $N_\mathbf{0}$ is chosen so that the wavefunction is normalized within a unit cell to $\int_\mathrm{UC} |\psi_\mathbf{0}^\mathrm{0LL}(\mathbf{r})|^2 d^2\mathbf{r} = 1.$  We see that using this representation for $\psi_\mathbf{k}^\mathrm{0LL}(\mathbf{r}),$ Eq. \eqref{eq: Transformation in momentum space} follows immediately. This transformation in momentum space also applies to higher Landau levels because $\hat{a}^\dagger$ does not depend on $\mathbf{k}.$ Thus, in general, we have
\begin{equation}
\label{eq: Transformation in momentum space for general n}
\psi_{\mathbf{k}+\mathbf{G}}^\mathrm{nLL}(\mathbf{r}) = \xi\left( L_G\right) \exp \left[ \frac{i\ell_B^2}{2} \mathbf{e}_z \cdot (\mathbf{G} \times \mathbf{k}) \right]\psi_{\mathbf{k}}^\mathrm{nLL}(\mathbf{r}).
\end{equation}
 
The modified Weierstrass sigma function is jointly entire  in $z$ and $k$, and thus is continuous in both variables. Because the exponential factors involve $\bar{z}$ and $\bar{k}$, $\psi_\mathbf{k}^\mathrm{0LL}(\mathbf{r})$ is not holomorphic in $z$ or $k$. However, it is real analytic in both variables $\mathbf{r}$ and $\mathbf{k}$: $\psi_\mathbf{k}^\mathrm{0LL}(\mathbf{r}) \in C^\omega\left(\mathbb{R}_\mathbf{r}^2\times \mathbb{R}_\mathbf{k}^2\right) \subset C^\infty\left(\mathbb{R}_\mathbf{r}^2\times \mathbb{R}_\mathbf{k}^2\right).$ The modified Weierstrass sigma function has zeros exactly at $z = -ik\ell_B^2\mod \Lambda.$ This means, for every fixed $z$ in a real-space unit cell, there exists some $k$ in the Brillouin zone where the wavefunction vanishes. Conversely, for every fixed $k$ in the Brillouin zone, there exists some $z$ in a real-space unit cell where the wavefunction vanishes. This duality is special to Landau-level wavefunctions and is not a generic property of all Chern bands. In the current convention, the zero coincides with the origins in both real and momentum space. Of course, this can be shifted to a new origin $\mathbf{r}_0$: $\mathbf{r} \mapsto \mathbf{r}-\mathbf{r}_0$.

\subsection{Chern Number Calculation}
\label{sec: Chern Number Calculation}

In Sec. \ref{sec: Quasiperiodicity}, we have shown that the Landau-level wavefunctions, when represented by real analytic functions in both real and reciprocal spaces, obey twisted boundary conditions. These nontrivial boundary conditions immediately imply the possibility of a nonzero Chern number, which we now demonstrate explicitly. We do this in two different ways using (1) Berry curvature and (2) sewing relations. 
 
We define the magnetic-cell-periodic function $u_\mathbf{k}^\mathrm{nLL}(\mathbf{r}) = e^{-i\mathbf{k}\cdot \mathbf{r}}\psi_\mathbf{k}^\mathrm{nLL}(\mathbf{r}).$ This function satisfies quasiperiodicity
\begin{equation}
\label{eq: quasiperiodicity of u}
    \begin{split}
        u_\mathbf{k}^\mathrm{nLL}(\mathbf{r}+\mathbf{L}) &= \xi(\mathbf{L})\exp \left[\frac{i}{2\ell_B^2} \mathbf{e}_z \cdot \left(\mathbf{L} \times \mathbf{r}\right) \right] u_\mathbf{k}^\mathrm{nLL}(\mathbf{r}),\\
        u_{\mathbf{k}+\mathbf{G}}^\mathrm{nLL}(\mathbf{r}) &= \xi\left( \mathbf{L}_\mathbf{G}\right) \exp \left[-i\mathbf{G}\cdot \mathbf{r}+ \frac{i\ell_B^2}{2} \mathbf{e}_z \cdot (\mathbf{G} \times \mathbf{k}) \right]u_{\mathbf{k}}^\mathrm{nLL}(\mathbf{r}),
    \end{split}
\end{equation}
where, again, $\mathbf{L}_\mathbf{G} = \ell_B^2 \mathbf{e}_z\times\mathbf{G}.$ We define the momentum-space Berry connection as $\mathcal{A}(\mathbf{k}) = -i\bra{u_\mathbf{k}^\mathrm{nLL}}\ket{du_\mathbf{k}^\mathrm{nLL}},$ where $du$ is the momentum exterior derivative of $u$ and the bra-ket notation indicates the inner product integrated over a real-space unit cell. The band index on $\mathcal{A}(\mathbf{k})$ is not included here because, as we shall show, $\mathcal{A}(\mathbf{k})$ is the same for every band, up to exact one-forms. Recall that $\ket{u_\mathbf{k}^\mathrm{nLL}} = e^{-i\mathbf{k}\cdot\mathbf{r}} \mathbb{T}(\mathbf{L}_\mathbf{k}) \ket{u_\mathbf{0}^\mathrm{nLL}}$; so we have $\mathcal{A}(\mathbf{k}) = -i \bra{u_\mathbf{0}^\mathrm{nLL}}\mathbb{T}^\dagger(\mathbf{L}_\mathbf{k}) e^{i\mathbf{k}\cdot \mathbf{r}} d \left[e^{-i\mathbf{k}\cdot\mathbf{r}} \mathbb{T}(\mathbf{L}_\mathbf{k}) \right] \ket{u_\mathbf{0}^\mathrm{nLL}}$. It follows that
\begin{equation}
\begin{split}
        \mathcal{A}(\mathbf{k}) &= - \bra{u_\mathbf{0}^\mathrm{nLL}}\mathbb{T}^\dagger(\mathbf{L}_\mathbf{k})\left[ \mathbf{r} \cdot d\mathbf{k} \right] \mathbb{T}(\mathbf{L}_\mathbf{k})  \ket{u_\mathbf{0}^\mathrm{nLL}} -i \bra{u_\mathbf{0}^\mathrm{nLL}}\mathbb{T}^\dagger(\mathbf{L}_\mathbf{k})d \mathbb{T}(\mathbf{L}_\mathbf{k})  \ket{u_\mathbf{0}^\mathrm{nLL}} \\
        &= \mathbf{L}_\mathbf{k}\cdot d\mathbf{k} + \frac{1}{2\ell_B^2} \left(L_ydL_x-L_xdL_y \right)+\text{exact one-forms that depend on Landau level index}.
\end{split}
\end{equation}
Thus, up to exact one-forms, we find that the Berry connection is $\mathcal{A}(\mathbf{k}) = \frac{\ell_B^2}{2}\left(k_xdk_y-k_ydk_x \right)$. The Berry curvature is $\mathcal{F}(\mathbf{k}) = d \mathcal{A}(\mathbf{k}) =  \Omega(\mathbf{k})dk_x \wedge dk_y,$ where $\Omega(\mathbf{k}) = \ell_B^2.$ The Berry curvature is constant as is well known. Therefore, the momentum-space Chern number is $\mathcal{C} = \frac{1}{2\pi} \int \ell_B^2 dk_x\wedge dk_y = 1 $ because the area of the Brillouin zone is $2\pi/\ell_B^2.$

Because $u_\mathbf{k}^\mathrm{nLL}(\mathbf{r})$ is smooth, we can calculate the Chern number using sewing relations $s_\mathbf{G}(\mathbf{k})$ defined by $u_{\mathbf{k}+\mathbf{G}}^\mathrm{nLL}(\mathbf{r}) = e^{-i\mathbf{G}\cdot \mathbf{r}}s_\mathbf{G}(\mathbf{k})u^\mathrm{nLL}_{\mathbf{k}}(\mathbf{r}).$ From Eq. \eqref{eq: quasiperiodicity of u}, we find $s_\mathbf{G}(\mathbf{k}) = e^{i\chi_\mathbf{G}(\mathbf{k})} =  \exp \left[i\arg(\xi\left( \mathbf{L}_\mathbf{G}\right))+ \frac{i\ell_B^2}{2} \mathbf{e}_z \cdot (\mathbf{G} \times \mathbf{k}) \right].$ In the two independent directions, we have $s_{\mathbf{b}_1}(\mathbf{k}) =  \exp \left[i\pi + \frac{i}{2}  \mathbf{a}_2 \cdot \mathbf{k} \right]$ and $s_{\mathbf{b}_2}(\mathbf{k}) = \exp \left[i\pi - \frac{i}{2}  \mathbf{a}_1 \cdot \mathbf{k} \right]$. It is easy to verify that these sewing relations are consistent with the Berry connection: $\mathcal{A}(\mathbf{k}+\mathbf{G})-\mathcal{A}(\mathbf{k}) = d\chi_\mathbf{G}(\mathbf{k}).$ By Stokes' theorem, we have
\begin{equation}
  \mathcal{C} =   \frac{1}{2\pi}\int_\mathrm{BZ} d\mathcal{A}(\mathbf{k}) = \frac{1}{2\pi} \int_{\partial BZ} \mathcal{A}(\mathbf{k}) = \frac{\chi_{\mathbf{b}_1}(\mathbf{b}_2)-\chi_{\mathbf{b}_1}(\mathbf{0})-\left(\chi_{\mathbf{b}_2}(\mathbf{b}_1)-\chi_{\mathbf{b}_2}(\mathbf{0})\right)}{2\pi} = 1.
\end{equation}
This confirms once again that the Chern number is exactly one.




\section{Factorization of a Chern-One Nontrivial Wavefunction}
\label{sec: Factorization of a Chern-One Nontrivial Wavefunction}
 
\subsection{Factorization Basis}
 
We consider a spectrally isolated band whose single-component Bloch wavefunction $\Psi_\mathbf{k}(\mathbf{r})$ is known over all of real space $\mathbf{r}$ and momentum space $\mathbf{k}.$ For now, we are agnostic about the bandwidth of this band, though we will later assume that it is narrow in some quantifiable sense. This Bloch wavefunction has been chosen to satisfy the following periodic boundary condition for any translation lattice vector $\mathbf{a}$
\begin{equation}
\label{eq: Bloch periodicity}
\begin{split}
    \Psi_\mathbf{k}(\mathbf{r}+\mathbf{a}) = e^{i\mathbf{k} \cdot \mathbf{a}} \Psi_{\mathbf{k}}(\mathbf{r}).
\end{split}
\end{equation}
In the usual way, we can write $\Psi_\mathbf{k}(\mathbf{r}) = e^{i \mathbf{k} \cdot \mathbf{r}}u_{\mathbf{k}}(\mathbf{r}),$ where $u_\mathbf{k}(\mathbf{r}+\mathbf{a}) =  u_{\mathbf{k}}(\mathbf{r}).$ Now, let us assume that the band in question carries a unity Chern number. In this work, we study wavefunctions that can be factorized in the following way \cite{Ledwith2020Fractional, Wang2021Exact, Wang2023Origin, cano2026ideal, Estienne2023Ideal, Ledwith2023Vortexability}
\begin{equation}
\label{eq: factorization}
    \Psi_{\mathbf{k}}(\mathbf{r}) =  \psi_\mathbf{k}^\mathrm{0LL}(\mathbf{r})\mathcal{N}_\mathbf{k}\mathcal{B}(\mathbf{r}),
\end{equation}
where $\psi_\mathbf{k}^\mathrm{0LL}(\mathbf{r})$ is a quasiperiodic zeroth Landau level wavefunction in a suitably chosen gauge, $\mathcal{B}(\mathbf{r})$ is only a function of $\mathbf{r},$ and $\mathcal{N}_\mathbf{k}$ is a $\mathbf{k}$-dependent normalization function. This decomposition is only well-defined when the zeros of $\psi_\mathbf{k}^\mathrm{0LL}(\mathbf{r})$ are aligned with the zeros of $\Psi_\mathbf{k}(\mathbf{r})$ with at least the same multiplicities and holomorphic structure. This is only true if $\Psi_\mathbf{k}(\mathbf{r})$ has zeros in real space for every value of $\mathbf{k}$ in a particular way, as encoded in the modified Weierstrass sigma function. This is not guaranteed for a generic Chern-nontrivial wavefunction. In this work, we consider only cases where the factorization in Eq. \eqref{eq: factorization} applies \cite{Ledwith2020Fractional, Tarnopolsky2019Origin, Yan2026Anyon, Morales2024Magic, Aharonov1979Ground, dubrovin1980ground, spasic2026designing}.

The quasiperiodic conditions of $u_\mathbf{k}(\mathbf{r}) = u_\mathbf{k}^\mathrm{0LL}(\mathbf{r}) \mathcal{N}_\mathbf{k}\mathcal{B}(\mathbf{r})$ are inherited from the quasiperiodic conditions of $u_\mathbf{k}^\mathrm{0LL}(\mathbf{r}).$ Because we demand that, at fixed $\mathbf{k},$ $u_\mathbf{k}(\mathbf{r})$ is periodic in $\mathbf{r},$ $ \mathcal{N}_\mathbf{k}\mathcal{B}(\mathbf{r})$ transforms in the opposite way to $u_{\mathbf{k}}^\mathrm{0LL}(\mathbf{r})$:
\begin{equation}
\label{eq: B transform}
    \mathcal{B}(\mathbf{r}+\mathbf{L}) = \xi(\mathbf{L})\exp \left[-\frac{i}{2\ell_B^2} \mathbf{e}_z \cdot \left(\mathbf{L} \times \mathbf{r}\right) \right] \mathcal{B}(\mathbf{r}).
\end{equation}
To preserve the Chern number, we choose the momentum-space gauge of $u_{\mathbf{k}}$ such that its reciprocal-lattice sewing functions coincide with those of $u_{\mathbf{k}}^{\mathrm{0LL}}$. Equivalently, the normalization function is periodic on the Brillouin-zone torus, $\mathcal{N}_{\mathbf{k}+\mathbf{G}} = \mathcal{N}_{\mathbf{k}}.$ Indeed, if $u_{\mathbf{k}+\mathbf{G}}^{\mathrm{0LL}}(\mathbf{r}) = e^{-i\mathbf{G}\cdot\mathbf{r}} s_{\mathbf{G}}(\mathbf{k}) u_{\mathbf{k}}^{\mathrm{0LL}}(\mathbf{r}),$ then $ u_{\mathbf{k}+\mathbf{G}}(\mathbf{r}) = e^{-i\mathbf{G}\cdot\mathbf{r}} s_{\mathbf{G}}(\mathbf{k}) u_{\mathbf{k}}(\mathbf{r}). $ Thus, the modified band and the reference lowest Landau level have the same momentum-space transition functions and therefore the same first Chern number, provided that $u_{\mathbf{k}}^{\mathrm{0LL}}(\mathbf{r})\mathcal{N}_{\mathbf{k}}\mathcal{B}(\mathbf{r})$ is smooth in $\mathbf{k}$ and has nonzero norm at every $\mathbf{k}$. Pointwise zeros as a function of $\mathbf{r}$ are allowed.

The most general square-integrable such function in the relevant $L^2$ section space is given by 
\begin{equation}
\label{eq: decomposition of B(r)}
    \mathcal{B}(\mathbf{r}) = \sum_{n=0}^\infty b_n \overline{\psi^\mathrm{nLL}_\mathbf{0}(\mathbf{r})}, \quad \mathcal{N}_\mathbf{k} = \sum_{\mathbf{L} \in \Lambda} a_\mathbf{L}e^{i\mathbf{k}\cdot \mathbf{L}},
\end{equation}
where the complex conjugation of the $n^\mathrm{th}$ Landau level wavefunctions ensures that these functions transform with the opposite magnetic field. We assume that the Landau-level wavefunctions are properly normalized, $\int_{\mathrm{UC}} \overline{\psi_\mathbf{k}^\mathrm{mLL}(\mathbf{r}) }\psi_\mathbf{k}^\mathrm{nLL}d^2\mathbf{r} = \delta_{mn},$ and the coefficients for $\mathcal{B}$ are normalized to $\sum_{n=0}^\infty |b_n|^2 = 1.$ Once $\lbrace b_n\rbrace_{n=0}^\infty$ is specified, $\mathcal{N}_\mathbf{k}$ and $a_\mathbf{L}$ are determined. Thus, the only free parameters in our model are the $b_n$ coefficients.  We now rewrite $\mathcal{N}_\mathbf{k}$ in terms of $\mathcal{B}(\mathbf{r})$ using the requirement that $\abs{\mathcal{N}_\mathbf{k}}^{-2} = \int_\mathrm{UC} d^2\mathbf{r} \abs{\mathcal{B}(\mathbf{r})\psi_\mathbf{k}^\mathrm{0LL}(\mathbf{r})}^2= \sum_{mn} \bar{b}_m \mathbb{K}_{mn}(\mathbf{k}) b_n,$
where $\mathbb{K}_{mn}(\mathbf{k})$ is the kernel
\begin{equation}
\label{eq: Kmn}
    \mathbb{K}_{mn}(\mathbf{k}) = \int_\mathrm{UC} d^2\mathbf{r} \abs{\psi^\mathrm{0LL}_\mathbf{k}(\mathbf{r})}^2 \psi_\mathbf{0}^\mathrm{mLL}(\mathbf{r}) \overline{\psi_\mathbf{0}^\mathrm{nLL}(\mathbf{r})}.
\end{equation}
Because the integrand in  Eq. \eqref{eq: Kmn} is periodic in $\mathbf{r}$, the integral in Eq. \eqref{eq: Kmn} can be turned into a Fourier sum:
\begin{equation}
\label{eq: Kmn in Fourier space}
    \mathbb{K}_{mn}(\mathbf{k}) = \frac{1}{A_\mathrm{UC}} \sum_{\mathbf{L}} e^{i\mathbf{k}\cdot \mathbf{L}} e^{-|\mathbf{L}|^2/4\ell_B^2} \overline{\mathbb{D}_{mn}(\mathbf{L})},
\end{equation}
where $\mathbb{D}_{mn}(\mathbf{L})$ is the displacement-operator matrix element projected onto the Landau-level basis. To show Eq. \eqref{eq: Kmn in Fourier space}, we Fourier expand both the charge density $|u^\mathrm{0LL}_\mathbf{k}(\mathbf{r})|^2 = A_\mathrm{UC}^{-1} \sum_{\mathbf{G}}e^{i\mathbf{G}\cdot \mathbf{r}} \rho_\mathbf{G}^{00}(\mathbf{k}) $ and the factor $\psi_\mathbf{0}^\mathrm{mLL}(\mathbf{r}) \overline{\psi_\mathbf{0}^\mathrm{nLL}(\mathbf{r})} =  A_\mathrm{UC}^{-1} \sum_{\mathbf{G}}e^{i\mathbf{G}\cdot \mathbf{r}} \rho_\mathbf{G}^{nm}(\mathbf{0}),$ where $ \rho^{mn}_\mathbf{G}(\mathbf{k}) = \bra{\psi_\mathbf{k}^\mathrm{mLL}} e^{-i\mathbf{G}\cdot \mathbf{r}} \ket{\psi_\mathbf{k}^\mathrm{nLL}}.$ To make further progress, we decompose the position vector $\mathbf{r}$ using the $\boldsymbol{\Pi}$ and $\mathbf{K}$ operators: $\mathbf{r} = \ell_B^2\hbar^{-1} \mathbf{K} \times \mathbf{e}_z-  \ell_B^2\hbar^{-1} \boldsymbol{\Pi}\times \mathbf{e}_z$ and
\begin{equation}
    \mathbf{G} \cdot \mathbf{r} = \frac{\ell_B^2}{\hbar} \left(\mathbf{e}_z \times \mathbf{G}\right) \cdot \mathbf{K} - \frac{\ell_B^2}{\hbar} \left(\mathbf{e}_z \times \mathbf{G}\right) \cdot \mathbf{\Pi} = \frac{1}{\hbar} \mathbf{L}_\mathbf{G} \cdot \mathbf{K}- \frac{1}{\hbar} \mathbf{L}_\mathbf{G} \cdot \mathbf{\Pi},
\end{equation}
where, again, $\mathbf{L}_\mathbf{G} = \ell_B^2 \mathbf{e}_z \times \mathbf{G}$. Because $[K_i,\Pi_j]=0,$ we find \cite{Zak1964Magnetic,Zak1964Magnetic2,Girvin1984Formalism, Girvin1986Magneto}
\begin{equation}
    e^{i\mathbf{G}\cdot \mathbf{r}} = \exp \left(- \frac{i}{\hbar} \mathbf{L}_\mathbf{G} \cdot \mathbf{\Pi}\right)\exp\left(\frac{i}{\hbar} \mathbf{L}_\mathbf{G}\cdot \mathbf{K}\right)  =  \mathbb{D}\left(\mathbf{L}_\mathbf{G}\right)\mathbb{T}\left({\mathbf{L}_\mathbf{G}}\right),
\end{equation}
where $\mathbb{T}\left(\mathbf{L}_\mathbf{G} \right)$ is the magnetic translation operator that acts on the guiding center and does not mix states belonging to different Landau levels while $\mathbb{D}\left(\mathbf{L}_\mathbf{G}\right)$ is the cyclotron displacement operator that is the same as the harmonic-oscillator displacement operator. This is the mathematically precise statement of the intuitive statement that total displacement can be decomposed into the cyclotron displacement and the guiding center displacement. The action of $\mathbb{T}\left(\mathbf{L}_\mathbf{G}\right)$ is already considered in Sec. \ref{sec: Quasiperiodicity}. The action of $\mathbb{D}\left(\mathbf{L}_\mathbf{G}\right)$ on the Landau-level basis is well-known \cite{Cahill1969Ordered}. This operator is nothing more than the coherent-state displacement operator $\mathbb{D}\left(\mathbf{L}_\mathbf{G}\right) = \exp \left( - i \mathbf{L}_\mathbf{G} \cdot \boldsymbol{\Pi}/\hbar \right) = \exp \left( \left[L \hat{a}^\dagger-\bar{L}\hat{a}\right]/\sqrt{2}\ell_B \right),$ whose matrix elements are given by 
\begin{equation}
   \mathbb{D}_{mn}(\mathbf{L}) = \bra{\psi_\mathbf{k}^\mathrm{mLL}} \mathbb{D}(\mathbf{L})\ket{\psi_\mathbf{k}^\mathrm{nLL}} = e^{-|\mathbf{L}|^2/4\ell_B^2}\sqrt{\frac{n!}{m!}} \left[ \frac{L}{\sqrt{2}\ell_B} \right]^{m-n} \mathcal{L}_{n}^{m-n} \left( \frac{|\mathbf{L}|^2}{2\ell_B^2} \right), \quad m\geq n,
\end{equation}
where $\mathcal{L}^{m}_n(x)$ is the associated Laguerre polynomial and $\mathbb{D}_{mn}(\mathbf{L}) = \overline{\mathbb{D}_{nm}(-\mathbf{L})}$. The diagonal elements are simply $\mathbb{D}_{mm}(\mathbf{L}) = e^{-|\mathbf{L}|^2/4\ell_B^2} \mathcal{L}_{m}^0\left(|\mathbf{L}|^2/2\ell_B^2\right).$ Putting all the pieces together, the density matrix has the following matrix elements
\begin{equation}
    \rho^{mn}_\mathbf{G}(\mathbf{k}) = \bra{\psi_\mathbf{k}^\mathrm{mLL}} e^{-i\mathbf{G}\cdot \mathbf{r}} \ket{\psi_\mathbf{k}^\mathrm{nLL}} = \bra{\psi_\mathbf{k}^\mathrm{mLL}} \mathbb{D}\left(-\mathbf{L}_\mathbf{G}\right)\mathbb{T}\left(-{\mathbf{L}_\mathbf{G}}\right) \ket{\psi_\mathbf{k}^\mathrm{nLL}}  = \xi(\mathbf{L}_\mathbf{G}) e^{-i \mathbf{k} \cdot \mathbf{L}_\mathbf{G}} \mathbb{D}_{mn}(-\mathbf{L}_\mathbf{G}),
\end{equation}
and the kernel has the following matrix elements,
\begin{equation}
    \mathbb{K}_{mn}(\mathbf{k}) = \frac{1}{A_\mathrm{UC}}\int_\mathrm{UC} d^2\mathbf{r}  \sum_{\mathbf{G}}e^{i\mathbf{G}\cdot \mathbf{r}} \rho_\mathbf{G}^{00}(\mathbf{k}) \psi_\mathbf{0}^\mathrm{mLL}(\mathbf{r}) \overline{\psi_\mathbf{0}^\mathrm{nLL}(\mathbf{r})} = \frac{1}{A_\mathrm{UC}} \sum_\mathbf{G} \rho_\mathbf{G}^{00}(\mathbf{k}) \overline{\rho_\mathbf{G}^{mn}(\mathbf{0)}} = \frac{1}{A_\mathrm{UC}} \sum_\mathbf{G}  e^{-i\mathbf{k} \cdot \mathbf{L}_\mathbf{G}} e^{-|\mathbf{L}_\mathbf{G}|^2/4\ell_B^2}\overline{\mathbb{D}_{mn}(-\mathbf{L}_\mathbf{G})},
\end{equation}
which is exactly Eq. \eqref{eq: Kmn in Fourier space} under an exchange of variables: $\mathbf{L}_\mathbf{G} \mapsto -\mathbf{L}.$ We can now expand the normalization function in terms of the displacement operator
\begin{equation}
    \abs{\mathcal{N}_\mathbf{k}}^{-2} = \sum_{mn} \bar{b}_m\mathbb{K}_{mn}(\mathbf{k}) b_n =\frac{1}{A_\mathrm{UC}} \sum_\mathbf{L} e^{i\mathbf{k} \cdot \mathbf{L}} e^{-\abs{\mathbf{L}}^2/4\ell_B^2}  \bra{\mathbf{b}}\mathbb{D}(-\mathbf{L})  \ket{\mathbf{b}} = \sum_\mathbf{L} e^{i\mathbf{k}\cdot \mathbf{L}}\mathcal{S}_\mathbf{L},
\end{equation}
where $\ket{\mathbf{b}} = \sum_{n} \bar{b}_n\ket{\psi_\mathbf{k}^\mathrm{nLL}}$ and $\mathcal{S}_\mathbf{L} = A_\mathrm{UC}^{-1}e^{-\abs{\mathbf{L}}^2/4\ell_B^2}  \bra{\mathbf{b}}\mathbb{D}(-\mathbf{L})  \ket{\mathbf{b}}.$ We bring particular attention to the quantity $\bra{\mathbf{b}}\mathbb{D}(-\mathbf{L})  \ket{\mathbf{b}}$ because it is proportional to the Fourier harmonics of $|\mathcal{B}(\mathbf{r})|^2$:
\begin{equation}
    w(\mathbf{r}) = A_\mathrm{UC}\abs{\mathcal{B}(\mathbf{r})}^2 =  \sum_{\mathbf{G}} e^{i\mathbf{G} \cdot \mathbf{r}} \rho_\mathbf{G}^\mathcal{B}, \quad \quad \rho_\mathbf{G}^\mathcal{B} = \xi(\mathbf{L}_\mathbf{G}) \bra{\mathbf{b}}\mathbb{D}(-\mathbf{L}_\mathbf{G})  \ket{\mathbf{b}} = \int_\mathrm{UC} e^{-i\mathbf{G}\cdot \mathbf{r}} |\mathcal{B}(\mathbf{r})|^2 d^2\mathbf{r}.
\end{equation}
Using this, we can write the Fourier components of the normalization function in terms of the Fourier components of $w$: $\mathcal{S}_\mathbf{L} = A_\mathrm{UC}^{-1} e^{-\abs{\mathbf{L}}^2/4\ell_B^2}\xi(\mathbf{L}) \rho_{\mathbf{G}_\mathbf{L}}^\mathcal{B},$ where $\mathbf{G}_\mathbf{L}$ is the reciprocal lattice vector with $\mathbf{L}_{\mathbf{G}_\mathbf{L}}=\mathbf{L}$. Below, the Fourier components of $w$ are also written as $w_\mathbf{G}\equiv\rho^\mathcal{B}_\mathbf{G}$. This demonstrates the well-known fact that the normalization only depends on the norm of $\mathcal{B}(\mathbf{r})$ and not its phase \cite{Wang2021Exact, Estienne2023Ideal}. It is worth pointing out that $\abs{\mathcal{N}_\mathbf{k}}^{-2}$ is real, $\mathcal{S}_{-\mathbf{L}} = \overline{\mathcal{S}_\mathbf{L}},$ and positive definite because $\psi_\mathbf{k}^\mathrm{0LL}(\mathbf{r})$ vanishes only at isolated points and $\mathcal{B}(\mathbf{r})$ is assumed not to vanish on a dense set. It is also smooth in $\mathbf{k}$ because the Fourier coefficients decay exponentially.

\subsection{Wannier Functions}
 
There exists an intuitive explanation of $\mathcal{S}_\mathbf{L}$ in terms of localized orbitals.  To see this, we observe that since $\psi_\mathbf{k}^\mathrm{0LL}(\mathbf{r}) \mathcal{B}(\mathbf{r})$ obeys Bloch periodicity, we can write it as a conventional Bloch sum
\begin{equation}
    \psi_\mathbf{k}^\mathrm{0LL}(\mathbf{r}) \mathcal{B}(\mathbf{r}) = \sum_\mathbf{L} e^{i\mathbf{k}\cdot \mathbf{L}} W\left(\mathbf{r}-\mathbf{L}\right), \quad \psi_\mathbf{k}^\mathrm{0LL}\left(\mathbf{r}+\mathbf{L}\right) \mathcal{B}\left(\mathbf{r}+\mathbf{L} \right) = e^{i\mathbf{k} \cdot \mathbf{L}}\psi_\mathbf{k}^\mathrm{0LL}(\mathbf{r}) \mathcal{B}(\mathbf{r}),
\end{equation}
where $W(\mathbf{r})$ is a Wannier-like function defined by $    W(\mathbf{r}) = \mathcal{B}(\mathbf{r}) w_0(\mathbf{r}) = \sum_{n=0}^\infty b_n \overline{\psi_\mathbf{0}^\mathrm{nLL}(\mathbf{r})} w_0(\mathbf{r}) = \sum_{n=0}^\infty b_n W_n, $  $ W_n = \overline{\psi_\mathbf{0}^\mathrm{nLL}(\mathbf{r})} w_0(\mathbf{r}),$ and $w_0(\mathbf{r}) = A_\mathrm{BZ}^{-1} \int_\mathrm{BZ} d^2\mathbf{k}  \psi_\mathbf{k}^\mathrm{0LL}(\mathbf{r}).$ However, the lattice translates of this function do not form an orthonormal set because 
\begin{equation}
\begin{split}
    \abs{\mathcal{N}_\mathbf{k}}^{-2} &= \int_\mathrm{UC} d^2\mathbf{r} \abs{\mathcal{B}(\mathbf{r})\psi_\mathbf{k}^\mathrm{0LL}(\mathbf{r})}^2 = \sum_\mathbf{L}e^{i\mathbf{k} \cdot \mathbf{L}} \left[\int_{\mathbb{R}^2} d^2\mathbf{r} \overline{W\left(\mathbf{r}\right)}W\left(\mathbf{r}-\mathbf{L}\right)\right]  = \sum_{\mathbf{L}} e^{i\mathbf{k}\cdot \mathbf{L}}\mathcal{S}_\mathbf{L},    \\
    \mathcal{S}_\mathbf{L}&= \int_{\mathbb{R}^2} d^2\mathbf{r} \overline{W\left(\mathbf{r}\right)}W\left(\mathbf{r}-\mathbf{L}\right).
\end{split}
\end{equation}
Thus, we observe that $\mathcal{S}_\mathbf{L}$ is the overlap measure of $W(\mathbf{r})$ and $W(\mathbf{r}+\mathbf{L}),$ which shows that the $W(\mathbf{r})$ functions in different unit cells are not orthogonal to each other. To obtain an orthonormal basis, we perform the usual Löwdin symmetric orthonormalization $a_\mathbf{L} = \left[ \mathcal{S}^{-1/2} \right]_\mathbf{L}$ and define $\tilde{W}\left(\mathbf{r}\right) = \sum_\mathbf{L} a_\mathbf{L} W\left(\mathbf{r}+\mathbf{L} \right).$ Here, $a_\mathbf{L}$ are the Fourier coefficients of $\mathcal{N}_\mathbf{k}.$ From this, we can write $\mathcal{N}_\mathbf{k} \psi_\mathbf{k}^\mathrm{0LL}(\mathbf{r}) \mathcal{B}(\mathbf{r}) = \sum_{\mathbf{L}} e^{i\mathbf{k}\cdot \mathbf{L}} \tilde{W}\left( \mathbf{r} - \mathbf{L} \right).$ Of course, these \textit{orthonormal} functions cannot decay exponentially in all directions because of the nontrivial Chern classification of the band projection \cite{balian1981principe, low1985complete, battle1988heisenberg, benedetto1994differentiation, Zak1997Balian}.

\subsection{Quantum Geometry and Topology}
 
The Berry curvature can be written as a function of only $\mathcal{N}_\mathbf{k}$  since $\mathcal{B}(\mathbf{r})$ is independent of $\mathbf{k}$ and $u_\mathbf{k}^\mathrm{0LL}(\mathbf{r})$ is holomorphic in $k$ up to an exponential factor of the form $\exp \left(-k\bar{k}\ell_B^2/4 \right)$ \cite{Ledwith2020Fractional, Wang2021Exact, Wang2022Hierarchy, Wang2023Origin, Liu2025Theory, cano2026ideal, Estienne2023Ideal, Li2025Variational}. It is given by \cite{Wang2021Exact, Wang2023Origin, Estienne2023Ideal}
\begin{equation}
\label{eq: berry curvature as a function of S_L}
    \Omega(\mathbf{k}) = \ell_B^2 - \nabla^2_\mathbf{k} \ln |\mathcal{N}_\mathbf{k}| = \ell_B^2+\frac{1}{2} \nabla_\mathbf{k}^2 \ln \left[ \sum_\mathbf{L} e^{i \mathbf{k} \cdot \mathbf{L}} \mathcal{S}_\mathbf{L}\right] = \ell_B^2+\frac{1}{2} \nabla_\mathbf{k}^2 \ln \left[ \frac{1}{A_\mathrm{UC}}\sum_\mathbf{L} e^{i \mathbf{k} \cdot \mathbf{L}}  e^{-\abs{\mathbf{L}}^2/4\ell_B^2}\xi(\mathbf{L}) \rho_{\mathbf{G}_\mathbf{L}}^\mathcal{B}\right].
\end{equation}
By construction, the separable limit features ideal band geometry such that the quantum metric is given by $2g_{\mu\nu}(\mathbf{k})= \Omega(\mathbf{k}) \delta_{\mu\nu}$ \cite{Roy2014Band, Wang2021Exact, Estienne2023Ideal, Ledwith2023Vortexability}. The non-uniformity of $g_{\mu\nu}$ is inherited from $\Omega(\mathbf{k}).$ Eq. \eqref{eq: berry curvature as a function of S_L} makes it explicit that the variation of $\Omega(\mathbf{k})$ is directly related to the nonzero overlap of the lattice translates of $W(\mathbf{r}).$ If the overlaps were zero, $\mathcal{S}_{\mathbf{L} \neq \mathbf{0}} = 0$ and the $\mathbf{k}$ dependence of $\mathcal{N}_\mathbf{k}$ would drop out, leading to a uniform Berry curvature \cite{Varjas2022Topological,balian1981principe, low1985complete, battle1988heisenberg, benedetto1994differentiation, Zak1997Balian}. We can write Eq. \eqref{eq: berry curvature as a function of S_L} explicitly as
\begin{equation}
    \begin{split}
        \Omega(\mathbf{k}) &= \ell_B^2 -\frac{1}{2} \left[ \langle \abs{\mathbf{L}}^2\rangle_\mathbf{k} - \langle \mathbf{L}\rangle_\mathbf{k}\cdot \langle \mathbf{L}\rangle_\mathbf{k}\right], \\
        \langle \abs{\mathbf{L}}^2\rangle_\mathbf{k}  &= \frac{\sum_\mathbf{L} \abs{\mathbf{L}}^2 \mathcal{S}_\mathbf{L}e^{i\mathbf{k} \cdot \mathbf{L}}}{\sum_\mathbf{L} \mathcal{S}_\mathbf{L}e^{i\mathbf{k} \cdot \mathbf{L}}}, \quad \langle \mathbf{L}\rangle_\mathbf{k}  = \frac{\sum_\mathbf{L} \mathbf{L} \mathcal{S}_\mathbf{L}e^{i\mathbf{k} \cdot \mathbf{L}}}{\sum_\mathbf{L} \mathcal{S}_\mathbf{L}e^{i\mathbf{k} \cdot \mathbf{L}}}.
    \end{split}
\end{equation}
This has the form of a lattice-vector variance with complex weights $\frac{ \mathcal{S}_\mathbf{L}e^{i\mathbf{k} \cdot \mathbf{L}}}{\sum_\mathbf{L} \mathcal{S}_\mathbf{L}e^{i\mathbf{k} \cdot \mathbf{L}}}.$

\section{Projected Interaction Hamiltonian and Ground State Properties}

\subsection{Hamiltonian Expansion}

In this section, we work on a torus spanned by $\mathbf{L}_1^\mathrm{Tor} = N_1\mathbf{a}_1$ and $\mathbf{L}_2^\mathrm{Tor} = N_2\mathbf{a}_2$ that contains $N_\mathrm{UC} = N_1N_2$ unit cells and a filling of $N_\nu = \nu N_\mathrm{UC}$ electrons with $\nu = 1/3$. Imposing periodic boundary conditions around the torus, we partition momentum within a Brillouin zone into a discrete subset; sums over $\mathbf{k} \in \mathrm{BZ}$ should be understood that way. We ignore any band dispersion and write the interaction Hamiltonian as
\begin{equation}
    \hat{\mathcal{H}} = \frac{1}{2} \int_{\mathrm{Tor}\times \mathrm{Tor}} d^2\mathbf{r} d^2 \mathbf{r}' \mathcal{V}(\mathbf{r}-\mathbf{r}') \hat{\mathcal{P}}^\dagger(\mathbf{r},\mathbf{r'})\hat{\mathcal{P}}(\mathbf{r},\mathbf{r'}),
\end{equation}
where $\mathcal{V}(\mathbf{r})$ is the Coulomb interaction and $\hat{\mathcal{P}}(\mathbf{r},\mathbf{r'}) = \hat{c}(\mathbf{r}')\hat{c}(\mathbf{r}).$ Projecting to our band of interest, we use $\hat{c}(\mathbf{r}) = \frac{1}{\sqrt{N_\mathrm{UC}}}\sum_{\mathbf{k} \in \mathrm{BZ}} \Psi_{\mathbf{k}}(\mathbf{r}) \hat{\Psi}_\mathbf{k}$ and $ \hat{\mathcal{P}}(\mathbf{r},\mathbf{r}') = \frac{1}{N_\mathrm{UC}}  \sum_{\mathbf{k},\mathbf{k}' \in \mathrm{BZ}} \Psi_{\mathbf{k}}(\mathbf{r}) \Psi_{\mathbf{k}'}(\mathbf{r}')\hat{\Psi}_{\mathbf{k}'} \hat{\Psi}_\mathbf{k} $ to obtain
\begin{equation}
\label{eq: hamiltonian in Fourier space}
    \hat{\mathcal{H}} = \frac{1}{2A_\mathrm{Tor}} \sum_{\mathbf{k},\mathbf{k}'\in \mathrm{BZ}} \sum_{\mathbf{q} \in \Lambda_\mathrm{Tor}^*} \mathcal{V}(\mathbf{q}) \Lambda(\mathbf{k},\mathbf{q}) \Lambda(\mathbf{k}',-\mathbf{q}) \hat{\Psi}_{\left[\mathbf{k}+\mathbf{q}\right]}^\dagger \hat{\Psi}_{\left[\mathbf{k}'-\mathbf{q}\right]}^\dagger \hat{\Psi}_{\mathbf{k}'} \hat{\Psi}_{\mathbf{k}},
\end{equation}
where $A_\mathrm{Tor}  = N_\mathrm{UC}A_\mathrm{UC},$ $\mathcal{V}(\mathbf{q}) = \int_\mathrm{Tor} d^2 \mathbf{r} e^{-i\mathbf{q} \cdot \mathbf{r}}\mathcal{V}(\mathbf{r}) = \left[ e^2 /4\pi\epsilon_0\epsilon_r \ell_B\right] 2\pi\ell_B\tanh\left( d_g q \right)/ q$, $\left[\mathbf{k}\right]$ means folding $\mathbf{k}$ to reside within the first Brillouin zone, and the form factors are
\begin{equation}
\begin{split}
     \Lambda(\mathbf{k},\mathbf{q}) &=  \overline{\mathcal{N}_{\mathbf{k}+\mathbf{q}}}\mathcal{N}_\mathbf{k} \frac{1}{A_\mathrm{UC}} \sum_{\mathbf{G}\in \Lambda^*} \rho_\mathbf{G}^\mathcal{B} \Lambda_0(\mathbf{k}, \mathbf{q}+\mathbf{G}),\\
     \Lambda_0(\mathbf{k}, \mathbf{q}) &= \int_\mathrm{UC} d^2\mathbf{r} \overline{\psi^\mathrm{0LL}_{\left[\mathbf{k}+\mathbf{q} \right]}(\mathbf{r})} e^{i \mathbf{q}\cdot \mathbf{r}} \psi_\mathbf{k}^\mathrm{0LL}(\mathbf{r}).
\end{split}
\end{equation}
Since $\mathcal{N}_\mathbf{k}$ also only depends on $|\mathcal{B}(\mathbf{r})|^2,$ the entire interaction Hamiltonian only sees the norm of the modulation function $\mathcal{B}(\mathbf{r})$ and not its phase.

Next, we expand the Hamiltonian in a power series in $d_g/\ell_B$ \cite{Ledwith2023Vortexability, Sarkar2026Similarity, zhang2026agentic, Zhang2026Beyond, Trugman1985Exact}. To proceed, we use the expansion $\tanh(x) = x-x^3/3+2x^5/15-R(x),$ where the remainder is bounded by a polynomial, $0\leq R(x)\leq 17x^7/315$ for $x\geq0.$ This can be obtained from the Mittag-Leffler expansion $\tanh(x) = \sum_{n=0}^\infty 8x/\left[ 4x^2+\pi^2 \left(2n+1 \right)^2  \right]$ \cite{conway1978functions}. Using the partial fraction decomposition $\left(a+y \right)^{-1} = a^{-1}-ya^{-2}+y^2a^{-3}-y^3a^{-3}(a+y)^{-1},$ for $a>0$ and $y \geq 0,$ we find
\begin{equation}
\begin{split}
    \frac{\tanh x}{x} &= 8 \sum_{n=0}^\infty \frac{1}{a_n} - 32x^2 \sum_{n=0}^\infty \frac{1}{a_n^2}+ 128x^4 \sum_{n=0}^\infty \frac{1}{a_n^3} - 512x^6 \sum_{n=0}^\infty \frac{1}{a_n^3 \left(a_n+4x^2 \right)},    \\
    &= 1- \frac{x^2}{3} + \frac{2x^4}{15} - 512x^6 \sum_{n=0}^\infty \frac{1}{a_n^3 \left(a_n+4x^2 \right)},
\end{split}
\end{equation}
where $a_n = \pi^2\left(2n+1\right)^2.$ The exact expression for $R(x)$ is  $R(x) = 512x^7 \sum_{n=0}^\infty a_n^{-3} \left(a_n+4x^2 \right)^{-1}.$ The lower bound on $R(x)$ is trivial because every term in the sum is non-negative. The upper bound is obtained by noting that, since $x \geq 0,$ we have $\sum_{n=0}^\infty a_n^{-3} \left(a_n+4x^2 \right)^{-1} \leq \sum_{n=0}^\infty a_n^{-4}=17/161280.$ This leads to the desired inequality: $0\leq R(x)\leq 17x^7/315$. Using this result, in units where $e^2/4\pi\epsilon_0\epsilon_r\ell_B = 1,$ we have
\begin{equation}
\label{eq: expansion of V}
    \mathcal{V}(\mathbf{q}) = 2\pi \ell_B \left[ d_g - \frac{d_g^3q^2 }{3} + \frac{2d_g^5q^4 }{15} -\frac{R\left[ d_gq \right]}{q}\right].
\end{equation}
Substituting Eq. \eqref{eq: expansion of V} into Eq. \eqref{eq: hamiltonian in Fourier space}, we can write the Hamiltonian as a power series in $d_g/\ell_B$ in momentum space. To go back to real space, we use the usual substitution $q^2 \mapsto -\nabla^2.$ To derive this, let us define $\hat{\mathcal{F}}(\mathbf{r},\mathbf{r}') = \hat{\mathcal{P}}^\dagger(\mathbf{r},\mathbf{r'})\hat{\mathcal{P}}(\mathbf{r},\mathbf{r'})$ and perform a double Fourier transform  $\hat{\mathcal{F}}(\mathbf{r},\mathbf{r}') = \sum_{\mathbf{p},\mathbf{p}'\in \Lambda_\mathrm{Tor}^*} \hat{\mathcal{F}}(\mathbf{p},\mathbf{p}') e^{i \mathbf{p} \cdot \mathbf{r}+i \mathbf{p}'\cdot \mathbf{r}'}$ to arrive at 
\begin{equation}
\begin{split}
        \hat{\mathcal{H}} &= \frac{1}{2 A_\mathrm{Tor}}\sum_{\mathbf{q},\mathbf{p},\mathbf{p}'\in \Lambda_\mathrm{Tor}^*}  \int_{\mathrm{Tor}\times \mathrm{Tor}} d^2\mathbf{r} d^2 \mathbf{r}' \mathcal{V}\left( \mathbf{q}\right) \hat{\mathcal{F}}(\mathbf{p},\mathbf{p}') e^{i (\mathbf{p}+\mathbf{q}) \cdot \mathbf{r}+i (\mathbf{p}'-\mathbf{q})\cdot \mathbf{r}'} = \frac{A_\mathrm{Tor}}{2} \sum_{\mathbf{q} \in \Lambda_\mathrm{Tor}^*} \mathcal{V}(\mathbf{q}) \hat{\mathcal{F}}(-\mathbf{q},\mathbf{q}) \\
        &= \frac{1}{2 A_\mathrm{Tor}}\sum_{\mathbf{q}\in \Lambda_\mathrm{Tor}^*}  2\pi \ell_B \left[ d_g - \frac{d_g^3q^2 }{3} + \frac{2d_g^5q^4 }{15} -\frac{R\left[ d_gq \right]}{q}\right] \int_{\mathrm{Tor}\times \mathrm{Tor}} d^2\mathbf{Z} d^2 \mathbf{v}\hat{\mathcal{F}}\left(\mathbf{Z}+\frac{\mathbf{v}}{2},\mathbf{Z}-\frac{\mathbf{v}}{2}\right) e^{i \mathbf{q} \cdot \mathbf{v}},
\end{split}
\end{equation}
where $\mathbf{Z} = (\mathbf{r}+\mathbf{r}')/2$ and $\mathbf{v} = \mathbf{r}-\mathbf{r}'$ are the center-of-mass and relative coordinates, respectively. We use the identity $\left(\nabla^{2}\right)^j e^{i\mathbf{q} \cdot \mathbf{v}} = (-q^2)^{j} e^{i\mathbf{q} \cdot \mathbf{v}}$ together with $\frac{1}{ A_\mathrm{Tor}}\sum_{\mathbf{q}\in \Lambda_\mathrm{Tor}^*} e^{i\mathbf{q}\cdot \mathbf{r}} = \delta_{\mathrm{Tor}}^{(2)}(\mathbf{r})$ and integration by parts to find that 
\begin{equation}
    \begin{split}
        \hat{\mathcal{H}} &= d_g \hat{\mathcal{H}}_1 + d_g^3 \hat{\mathcal{H}}_3 + d_g^5 \hat{\mathcal{H}}_5 + \hat{\mathcal{H}}_R \\
        \hat{\mathcal{H}}_{2j+1} &= \pi\ell_B h_{2j+1} \int_\mathrm{Tor} d^2 \mathbf{Z} \left[ \left(\nabla_{\mathbf{v}}^{2}\right)^j \hat{\mathcal{F}} \left(\mathbf{Z}+\frac{\mathbf{v}}{2},\mathbf{Z}-\frac{\mathbf{v}}{2} \right)  \right]_{\mathbf{v} = \mathbf{0}}, \\
        \hat{\mathcal{H}}_R &= -\frac{1}{2 A_\mathrm{Tor}}\sum_{\mathbf{q}\in \Lambda_\mathrm{Tor}^*}  2\pi \ell_B \frac{R\left[ d_gq \right]}{q} \int_{\mathrm{Tor}\times \mathrm{Tor}} d^2\mathbf{Z} d^2 \mathbf{v}\hat{\mathcal{F}}\left(\mathbf{Z}+\frac{\mathbf{v}}{2},\mathbf{Z}-\frac{\mathbf{v}}{2}\right) e^{i \mathbf{q} \cdot \mathbf{v}},
    \end{split}
\end{equation}
where $h_1= 1,$ $h_3=1/3,$ and $h_5=2/15.$ The polynomial terms in this small-$d_g$ expansion are local in the relative coordinates in the sense that after we have taken the appropriate derivatives of $\hat{\mathcal{F}}$, we set $\mathbf{v} = \mathbf{0}$. In other words, these are all low-order derivative-contact operators \cite{Trugman1985Exact,Haldane1983Fractional, duncan1987hierarchy}. The $\hat{\mathcal{H}}_1$ term is identically zero because of the Pauli exclusion principle. In the following analysis, we show that the $\hat{\mathcal{H}}_3$ and $\hat{\mathcal{H}}_5$ terms annihilate the threefold-degenerate Laughlin states  \cite{Laughlin1983Anomalous, Rezayi1985Periodic}  while the remainder term $\hat{\mathcal{H}}_R$ is bounded in operator norm.

\subsection{Holomorphic Structure of Many-Body States}
 
Using the single-particle states in Sec. \ref{sec: Factorization of a Chern-One Nontrivial Wavefunction}, we construct general many-body states and examine their analytic structure \cite{Girvin1984Formalism, Ledwith2020Fractional, Wang2021Exact, Ledwith2023Vortexability}. We show that every wavefunction in a separable band factors into a product of the usual non-holomorphic function and an antisymmetric entire function $f_\Phi\left(z_1,z_2,\dots,z_{N_\nu}\right)$:
\begin{equation}
\label{eq: general many body state}
    \Phi(\mathbf{r}_1,\mathbf{r}_2, \dots, \mathbf{r}_{N_\nu}) =\frac{1}{N_\mathrm{UC}^{N_\nu/2}} \left[ \prod_{i=1}^{N_\nu} \mathcal{B}\left(\mathbf{r}_i\right) e^{-|z_i|^2/4\ell_B^2}\right] f_\Phi\left(z_1,z_2,\dots,z_{N_\nu}\right).
\end{equation}
To show this, we write 
\begin{equation}
\begin{split}
    \Phi(\mathbf{r}_1,\mathbf{r}_2, \dots, \mathbf{r}_{N_\nu}) = \frac{1}{\sqrt{N_\nu!}}\bra{0} \hat{c}\left( \mathbf{r}_{N_\nu}\right)\dots \hat{c}\left(\mathbf{r}_1 \right)\ket{\Phi}.
\end{split}
\end{equation}
Using the explicit form for the position annihilation operator
\begin{equation}
\begin{split}
    \hat{c}(\mathbf{r}) &= \frac{1}{\sqrt{N_\mathrm{UC}}}\mathcal{B}(\mathbf{r}) \exp\left[- \frac{z\bar{z}}{4\ell_B^2} \right]\sum_{\mathbf{k} \in \mathrm{BZ}}  \mathcal{N}_\mathbf{k} N_\mathbf{0} \exp \left[ \frac{i\bar{k}z}{2} - \frac{k\bar{k}\ell_B^2}{4} \right] \tilde{\sigma}\left(z+ik\ell_B^2\right)   \hat{\Psi}_\mathbf{k} = \frac{1}{\sqrt{N_\mathrm{UC}}}\mathcal{B}(\mathbf{r}) \exp\left[- \frac{z\bar{z}}{4\ell_B^2} \right] \hat{F}(z),    \\
    \hat{F}(z) &=\sum_{\mathbf{k} \in \mathrm{BZ}}  \mathcal{N}_\mathbf{k} N_\mathbf{0} \exp \left[ \frac{i\bar{k}z}{2} - \frac{k\bar{k}\ell_B^2}{4} \right] \tilde{\sigma}\left(z+ik\ell_B^2\right)   \hat{\Psi}_\mathbf{k},
\end{split}
\end{equation}
where $\hat{F}(z)$ is a holomorphic operator, $\partial_{\bar{z}}\hat{F}(z) = 0,$ we find 
\begin{equation}
\begin{split}
    \Phi(\mathbf{r}_1,\mathbf{r}_2, \dots, \mathbf{r}_{N_\nu}) &= \frac{1}{\sqrt{N_\nu!}N_\mathrm{UC}^{N_\nu/2}} \prod_{i=1}^{N_\nu}\mathcal{B}(\mathbf{r}_i) \exp \left[-\frac{|z_i|^2}{4\ell_B^2} \right]\bra{0} \hat{F}\left( z_{N_\nu}\right)\dots \hat{F}\left(z_1 \right)\ket{\Phi}.
\end{split}
\end{equation}
Defining $f_\Phi\left(z_1,z_2,\dots,z_{N_\nu}\right) = (N_\nu!)^{-1/2}\bra{0} \hat{F}\left( z_{N_\nu}\right)\dots \hat{F}\left(z_1 \right)\ket{\Phi},$ we obtain exactly Eq. \eqref{eq: general many body state}. Because $\hat{F}(z_1)\hat{F}(z_2) = -\hat{F}(z_2)\hat{F}(z_1)$ and $\partial_{\bar{z_i}} \left[ \hat{F}\left( z_{N_\nu}\right)\dots \hat{F}\left(z_1 \right)\right]=0,$ $f_\Phi\left(z_1,z_2,\dots,z_{N_\nu}\right)$ is antisymmetric under exchange of positions and holomorphic. $\ket{\Phi}$ and $f_\Phi$ can be expanded using a basis of Slater determinants:
\begin{equation}
    \begin{split}
        \ket{\Phi} = \sum_{K} c_K \ket{K}, \quad K=\lbrace \mathbf{k}_1, \mathbf{k}_2, \dots, \mathbf{k}_{N_\nu} \rbrace, \quad \ket{K} = \hat{\Psi}_{\mathbf{k}_1}^\dagger\hat{\Psi}_{\mathbf{k}_2}^\dagger\dots \hat{\Psi}_{\mathbf{k}_{N_\nu}}^\dagger\ket{0}.
    \end{split}
\end{equation}
Next, we inspect the boundary conditions of the many-body states. We denote the torus lattice by $\Lambda_\mathrm{Tor} = \lbrace n_1 \mathbf{L}_1^\mathrm{Tor} +  n_2 \mathbf{L}_2^\mathrm{Tor} | n_1,n_2 \in \mathbb{Z} \rbrace$. For $\mathbf{L} \in \Lambda_\mathrm{Tor}$ and $\mathbf{k} \in \mathrm{BZ},$ we have $e^{i\mathbf{k}\cdot \mathbf{L}} = 1.$ All of the wavefunctions from Eq. \eqref{eq: quasiperodicity of f} satisfy the following law, $f(z+L) = \xi(\mathbf{L})\exp \left[ \frac{z\bar{L}}{2\ell_B^2}+\frac{L\bar{L}}{4\ell_B^2} \right] f(z),$ while the Bloch wavefunctions in Eq. \eqref{eq: Bloch periodicity} are periodic under translation around the torus. Therefore, the many-body wavefunctions are periodic on the torus:
\begin{equation}
    \Phi(\mathbf{r}_1,\dots,\mathbf{r}_i+\mathbf{L}, \dots, \mathbf{r}_{N_\nu}) = \Phi(\mathbf{r}_1,\dots,\mathbf{r}_i, \dots, \mathbf{r}_{N_\nu}),
\end{equation}
which requires its analytic part to satisfy
\begin{equation}
    f_\Phi\left(z_1,\dots, z_i+L,\dots,z_{N_\nu}\right) =  \xi(\mathbf{L})\exp \left[ \frac{\bar{L}}{2\ell_B^2} \left(z_i+\frac{L}{2}\right) \right]f_\Phi\left(z_1,\dots, z_i,\dots,z_{N_\nu}\right).
\end{equation}

\subsection{Kernel of Low-Order Terms}
 
We show that the kernel of the cubic Hamiltonian $\hat{\mathcal{H}}_3$ is spanned by the threefold-degenerate Laughlin states \cite{Trugman1985Exact, Rezayi1985Periodic, Haldane1985Finite, Ledwith2020Fractional, Wang2021Exact, Estienne2023Ideal, Ledwith2023Vortexability, yang2025equivalence, ji2026model}. The $d_g^3$ term is 
\begin{equation}
\begin{split}
     \hat{\mathcal{H}}_3 &= \frac{\pi \ell_B}{3} \int_\mathrm{Tor} d^2 \mathbf{Z} \left[ \nabla_\mathbf{v}^2 \left( \hat{\mathcal{P}}^\dagger \hat{\mathcal{P}} \right)  \right]_{\mathbf{v} = \mathbf{0}} = \frac{\pi \ell_B}{3} \int_\mathrm{Tor} d^2 \mathbf{Z} \left[ \cancel{\nabla_\mathbf{v}^2 \left( \hat{\mathcal{P}}^\dagger\right) \hat{\mathcal{P}}} +2 \nabla_\mathbf{v} \hat{\mathcal{P}}^\dagger\cdot \nabla_\mathbf{v} \hat{\mathcal{P}} +\cancel{\hat{\mathcal{P}}^\dagger \nabla_\mathbf{v}^2 \hat{\mathcal{P}}}  \right]_{\mathbf{v} = \mathbf{0}}\\
     &=    \frac{2\pi \ell_B}{3} \int_\mathrm{Tor} d^2 \mathbf{Z}  \left[\nabla_\mathbf{v} \hat{\mathcal{P}}^\dagger\cdot \nabla_\mathbf{v} \hat{\mathcal{P}} \right]_{\mathbf{v} = \mathbf{0}}.
\end{split}
\end{equation}
The terms that are omitted vanish because of the Pauli exclusion principle. The remaining term shows that $\hat{\mathcal{H}}_3$ is manifestly positive semidefinite: $\hat{\mathcal{H}}_3 \geq 0$ \cite{Ledwith2020Fractional, zhang2026agentic, liu2026evaluate, Trugman1985Exact}. To take the derivative of $\hat{\mathcal{P}}(\mathbf{r}_1,\mathbf{r}_2),$ we write
\begin{equation}
    \begin{split}
        \hat{\mathcal{P}}(\mathbf{r}_1,\mathbf{r}_2) &= \frac{1}{N_\mathrm{UC}} \mathcal{B}(\mathbf{r}_1)\mathcal{B}(\mathbf{r}_2) \exp\left[- \frac{|\mathbf{r}_1|^2+|\mathbf{r}_2|^2}{4\ell_B^2} \right] \hat{F}(z_2)\hat{F}(z_1) = \frac{1}{N_\mathrm{UC}} g(\mathbf{r}_1,\mathbf{r}_2) \hat{U}(z_1,z_2) \\
        g(\mathbf{r}_1,\mathbf{r}_2) &= \mathcal{B}(\mathbf{r}_1)\mathcal{B}(\mathbf{r}_2) \exp\left[- \frac{|\mathbf{r}_1|^2+|\mathbf{r}_2|^2}{4\ell_B^2} \right]\\
        \hat{U}(z_1,z_2) &= \hat{F}(z_2)\hat{F}(z_1) = \sum_{j\geq 1 \text{, } \mathrm{odd}} v^j \hat{U}_j(Z), \quad v = z_1-z_2, \quad Z = \frac{z_1+z_2}{2}.
    \end{split}
\end{equation}
The expansion of $\hat{U}(z_1,z_2)$ uses the antisymmetry under exchange of the coordinates.  Differentiating $\hat{\mathcal{P}}$ and using antisymmetry $\hat{U}(z_1 = z_2) = 0,$ we find
\begin{equation}
    \left[\nabla_\mathbf{v}\hat{\mathcal{P}}\right]_{\mathbf{v}=\mathbf{0}} =\frac{1}{N_\mathrm{UC}} \left[\cancel{(\nabla_\mathbf{v}g) \hat{U}}+g(\nabla_\mathbf{v}\hat{U})\right]_{\mathbf{v}= \mathbf{0}} = \frac{1}{N_\mathrm{UC}}\left[g(\nabla_\mathbf{v}\hat{U})\right]_{\mathbf{v}= \mathbf{0}}  = \frac{1}{N_\mathrm{UC}} \mathcal{B}(\mathbf{Z})^2 \exp \left[- \frac{|\mathbf{Z}|^2}{2\ell_B^2} \right](\mathbf{e}_x+i \mathbf{e}_y)\hat{U}_1(Z).
\end{equation}
Substituting this result into the cubic Hamiltonian, we find $\hat{\mathcal{H}}_3 = \frac{4\pi \ell_B}{3N_\mathrm{UC}^2} \int_\mathrm{Tor} d^2 \mathbf{Z} \abs{\mathcal{B}(\mathbf{Z})}^4 \exp \left[ - \frac{|\mathbf{Z}|^2}{\ell_B^2} \right] \hat{U}_1^\dagger(Z)\hat{U}_1 (Z).$ The $\hat{U}_1$ operator is  found using the formula $\hat{U}_1(Z) = \partial_v\hat{U}(Z)|_{v=0}$:
\begin{equation}
    \begin{split}
        \hat{U}_1(Z) &= \frac{\partial}{\partial v} \left[ \sum_{\mathbf{k},\mathbf{k}' \in \mathrm{BZ}} \mathcal{N}_{\mathbf{k}}\mathcal{N}_{\mathbf{k}'}N_\mathbf{k}N_{\mathbf{k}'} f_{\mathbf{k}} \left(Z+\frac{v}{2} \right) f_{\mathbf{k}'} \left(Z-\frac{v}{2} \right) \hat{\Psi}_{\mathbf{k}'}\hat{\Psi}_\mathbf{k}  \right]_{v=0} \\
        &= \frac{1}{2}\sum_{\mathbf{k},\mathbf{k}' \in \mathrm{BZ}} \mathcal{N}_{\mathbf{k}}\mathcal{N}_{\mathbf{k}'}N_\mathbf{k}N_{\mathbf{k}'} \left[ \frac{\partial f_{\mathbf{k}} \left(Z \right)}{\partial Z} f_{\mathbf{k}'} \left(Z \right)-f_{\mathbf{k}} \left(Z \right)\frac{\partial f_{\mathbf{k}'} \left(Z \right)}{\partial Z}  \right] \hat{\Psi}_{\mathbf{k}'}\hat{\Psi}_\mathbf{k}.
    \end{split}
\end{equation}
We absorb the decaying exponential into $\hat{U}_1$ to write
\begin{equation}
\label{eq: definition of D}
    \hat{D}(\mathbf{Z}) = 2  \exp \left[- \frac{\bar{Z}Z}{2\ell_B^2} \right]\hat{U}_1(Z) = \sum_{\mathbf{k},\mathbf{k}' \in \mathrm{BZ}} \mathcal{N}_{\mathbf{k}}\mathcal{N}_{\mathbf{k}'} \left[ \frac{\partial \psi^\mathrm{0LL}_{\mathbf{k}} \left(\mathbf{Z} \right)}{\partial Z} \psi^\mathrm{0LL}_{\mathbf{k}'} \left(\mathbf{Z} \right)-\psi^\mathrm{0LL}_{\mathbf{k}} \left(\mathbf{Z} \right)\frac{\partial \psi^\mathrm{0LL}_{\mathbf{k}'} \left(\mathbf{Z} \right)}{\partial Z}  \right] \hat{\Psi}_{\mathbf{k}'}\hat{\Psi}_\mathbf{k}.
\end{equation}
The cubic Hamiltonian now has an especially simple form 
\begin{equation}
\label{eq: H_3 in terms of D}
    \hat{\mathcal{H}}_3 = \frac{1 }{12\pi N_\mathrm{UC}^2 \ell_B^3 }\int_\mathrm{Tor} d^2\mathbf{Z} \left[w(\mathbf{Z})\right]^2  \hat{D}^\dagger(\mathbf{Z}) \hat{D}(\mathbf{Z}).
\end{equation}
This term depends on the modulation in two ways: as an overall local multiplicative factor $w^2$ and through $\mathcal{N}_\mathbf{k}$ hidden in the definition of $\hat{D}.$ Again, because the coefficient $12\pi N_\mathrm{UC}^2 \ell_B^3$ is positive, the cubic Hamiltonian in Eq. \eqref{eq: H_3 in terms of D} is manifestly positive semidefinite. That is, for any many-body state $\ket{\Phi},$ we have $\bra{\Phi} \hat{\mathcal{H}}_3\ket{\Phi}= \frac{1}{12\pi N_\mathrm{UC}^2 \ell_B^3} \int_\mathrm{Tor} d^2\mathbf{Z}  \left[  w(\mathbf{Z})\right]^2 \norm{\hat{D}(\mathbf{Z}) \Phi}^2 \geq 0.$

Next, we consider the kernel of $\hat{\mathcal{H}}_3.$ With $\ket{\Phi} \in \mathrm{ker} \text{ } \hat{\mathcal{H}}_3,$ we have $\hat{\mathcal{H}}_3\ket{\Phi} = 0$ by definition. Because $\mathcal{B}(\mathbf{Z})$ does not vanish on a dense set and consequently $w(\mathbf{Z})$ does not vanish on a dense set either, this implies that $\hat{D}(\mathbf{Z})\ket{\Phi} = 0$ on a dense set of $\mathbf{Z}$. Since $\hat{D}(\mathbf{Z})$ is continuous in $\mathbf{Z},$ this means that $\hat{D}(\mathbf{Z})\ket{\Phi} = 0$ for all $\mathbf{Z}.$ Now, since $\hat{D}$ and $\hat{U}_1$ differ only by a smooth nonzero exponential factor, this means that $\hat{U}_1(Z) \ket{\Phi} = 0$ for all $\mathbf{Z}.$ In brief, we have
\begin{equation}
    \ket{\Phi} \in \mathrm{ker} \text{ } \hat{\mathcal{H}}_3 \iff \hat{D}(\mathbf{Z}) \ket{\Phi} = 0 \iff \hat{U}_1(Z) \ket{\Phi} = 0 \quad \forall Z.
\end{equation}
The converse direction is trivially true. To derive the consequence of this, we consider
\begin{equation}
\begin{split}
    &\frac{1}{\sqrt{N_\nu!}}\bra{0} \hat{c}\left( \mathbf{r}_{N_\nu}\right)\dots \hat{c}\left(\mathbf{r}_3 \right)\hat{c}\left(\mathbf{r}_2\right)\hat{c}\left(\mathbf{r}_1 \right)\ket{\Phi} = \frac{1}{\sqrt{N_\nu!}}\bra{0} \hat{c}\left( \mathbf{r}_{N_\nu}\right)\dots \hat{c}\left(\mathbf{r}_3 \right)\hat{\mathcal{P}}(\mathbf{r}_1,\mathbf{r}_2)\ket{\Phi} \\
    &=  \frac{1}{N_\mathrm{UC}^{N_\nu/2}}  \prod_{i=1}^{N_\nu}\mathcal{B}(\mathbf{r}_i) \exp \left[-\frac{|z_i|^2}{4\ell_B^2} \right]f_\Phi\left(z_1,z_2,\dots,z_{N_\nu}\right) \\
    &= \frac{1}{\sqrt{N_\nu!}} \frac{1}{N_\mathrm{UC}} \mathcal{B}(\mathbf{r}_1)\mathcal{B}(\mathbf{r}_2) \exp\left[- \frac{|\mathbf{r}_1|^2+|\mathbf{r}_2|^2}{4\ell_B^2} \right] \bra{0} \hat{c}\left( \mathbf{r}_{N_\nu}\right)\dots \hat{c}\left(\mathbf{r}_3 \right)\hat{U}(z_1,z_2)\ket{\Phi}.
\end{split}
\end{equation}
Dividing both sides by $\mathcal{B}(\mathbf{r}_1)$ and $\mathcal{B}(\mathbf{r}_2)$ where they are not zero and extending by continuity, we obtain
\begin{equation}
    \bra{0} \hat{c}\left( \mathbf{r}_{N_\nu}\right)\dots \hat{c}\left(\mathbf{r}_3 \right)\hat{U}(z_1,z_2)\ket{\Phi} = \frac{\sqrt{N_\nu!}}{N_\mathrm{UC}^{(N_\nu-2)/2}}  \prod_{i=3}^{N_\nu}\mathcal{B}(\mathbf{r}_i) \exp \left[-\frac{|z_i|^2}{4\ell_B^2} \right]f_\Phi\left(z_1,z_2,\dots,z_{N_\nu}\right).
\end{equation}
Now, we take the derivative with respect to $v$ at fixed $Z$ and then take $v\rightarrow 0.$ This gives $\hat{U}_1\left(Z \right)$ on the left side. On the right side, we obtain $\partial_v f_\Phi|_{v=0},$ which must be zero on a dense set wherever $\prod_{i=3}^{N_\nu}\mathcal{B}(\mathbf{r}_i)\neq 0$ and then again by analyticity must be zero everywhere. Therefore, $\hat{U}_1(Z)\ket{\Phi} = 0$ implies that $\partial_{v}f_{\Phi}(v,Z,\mathbf{r}_3,\dots,\mathbf{r}_{N_\nu})|_{v=0} = 0$ for all $Z,\mathbf{r}_3,\dots,\mathbf{r}_{N_\nu}.$ Conversely, if $\partial_{v}f_{\Phi}(v,Z,\mathbf{r}_3,\dots,\mathbf{r}_{N_\nu})|_{v=0} = 0$ for all $Z,\mathbf{r}_3,\dots,\mathbf{r}_{N_\nu},$ then $\bra{0} \hat{c}\left( \mathbf{r}_{N_\nu}\right)\dots \hat{c}\left(\mathbf{r}_3 \right)\hat{U}_1(Z)\ket{\Phi} = 0$  for all $Z,\mathbf{r}_3,\dots,\mathbf{r}_{N_\nu}.$ Since the bras span the dual of the $(N_\nu-2)$-particle band space, because a many-body state is determined by its wavefunction, we have $\hat{U}_1(Z)\ket{\Phi}=0.$ Finally, by antisymmetry, any two particles must have at least a zero of order three \cite{Trugman1985Exact, Rezayi1985Periodic} as they approach at $z_i = z_j,$ at fixed $Z$ and fixed other coordinates. Because $f_\Phi$ is analytic, we can write it as a convergent power series
\begin{equation}
    f_\Phi = v f_1 +v^3 f_3 + v^5 f_5 + \dots,
\end{equation}
where $f_1 = \partial_v f|_{v=0} = 0.$

The above considerations require us to find $f_\Phi\left(z_1,z_2,\dots, z_{N_\nu}\right)$ that is entire in each coordinate, antisymmetric when two coordinates are exchanged, has torus quasiperiodicity in each coordinate, and vanishes as $(z_i-z_j)^3$ at pairwise coincidence. We consider the following function
\begin{equation}
    \Gamma\left(z_1,z_2,\dots,z_{N_\nu}\right) = \frac{f_\Phi\left(z_1,z_2,\dots, z_{N_\nu}\right)}{\prod_{i<j}\left[ \tilde{\sigma}_\mathrm{Tor}\left(z_i-z_j  \right)\right]^3},
\end{equation}
where $\tilde{\sigma}_\mathrm{Tor}$ is the modified Weierstrass sigma function \cite{haldane2018modular, Rezayi1985Periodic}. Because $\tilde{\sigma}_\mathrm{Tor}(z)$ is entire and has simple zeros on the torus lattice $\Lambda_\mathrm{Tor},$ $\left[\tilde{\sigma}_\mathrm{Tor}(z)\right]^3$ has cubic zeros. Because $f_\Phi$ is assumed to have zeros of order at least three there too, $\Gamma$ has no poles and is entire in each coordinate. Both the numerator and denominator have known quasiperiodic transformation laws. Their ratio must therefore satisfy
\begin{equation}
\label{eq: R function}
    \Gamma\left(z_1,\dots,z_i+L,\dots,z_{N_\nu} \right) =  \xi \left(\mathbf{L}\right)\xi^{N_\nu-1}_\mathrm{Tor} \left( \mathbf{L}\right) \exp \left[\frac{3\pi}{A_\mathrm{Tor}} \bar{L} \left(z_\Sigma   + \frac{L}{2}\right) \right] \Gamma\left(z_1,\dots,z_i,\dots,z_{N_\nu} \right),
\end{equation}
where $z_\Sigma = \sum_{i=1}^{N_\nu}z_i.$ It is remarkable that the quasiperiodic condition only depends on the total coordinate $z_\Sigma$ and not on individual coordinates $z_i$ in nontrivial ways.  This is our first hint that the ratio $\Gamma$ depends only on $z_\Sigma.$ To show this, we consider the function $h(\delta) = \Gamma(z_1+\delta,z_2-\delta,\dots)$ with all $z_i$ fixed. Applying a shift $\delta \mapsto \delta +L,$ we find that $h(\delta+L)=h(\delta).$ This shows that $h(\delta)$ is periodic in $\delta;$ since it is also entire, by Liouville's theorem \cite{conway1978functions}, it must be a constant for all $\delta.$ This shows that $\Gamma$ can only depend on $z_1+z_2.$ This proof, of course, holds for any pair of coordinates. Applying it successively, we find
\begin{equation}
\label{eq: equivalence between R and G}
   \begin{split}
        \Gamma\left(z_1,z_2,z_3,z_4,\dots,z_{N_\nu} \right) &= \Gamma\left(z_1+z_2,0,z_3,z_4,\dots,z_{N_\nu} \right)= \Gamma\left(z_1+z_2+z_3,0,0,z_4,\dots,z_{N_\nu} \right) \\
        &= \Gamma\left(z_1+z_2+z_3+\dots+z_{N_\nu},0,0,\dots \right) = \mathcal{G}\left(z_\Sigma\right),
   \end{split}
\end{equation}
where $\mathcal{G}(z_\Sigma)$ is entire. With this information, the zero modes that satisfy antisymmetry, have triple zeros, are entire, and obey quasiperiodic boundary conditions are  \cite{Laughlin1983Anomalous, liu2026evaluate, Rezayi1985Periodic}
\begin{equation}
    \Phi_L\left(\mathbf{r}_1,\mathbf{r}_2, \dots, \mathbf{r}_{N_\nu} \right) = \frac{1}{N_\mathrm{UC}^{N_\nu/2}}\prod_{i=1}^{N_\nu}\mathcal{B}(\mathbf{r}_i) \exp \left[-\frac{|z_i|^2}{4\ell_B^2} \right] \prod_{i<j}\left[ \tilde{\sigma}_\mathrm{Tor}\left(z_i-z_j  \right)\right]^3\mathcal{G}\left(z_{\Sigma} \right), \quad z_{\Sigma} = \sum_{i=1}^{N_\nu} z_i,
\end{equation}
where $\tilde{\sigma}_\mathrm{Tor}$ is the modified Weierstrass sigma function and  we choose $\mathcal{G}\left( z_\Sigma\right)$ to be
\begin{equation}
\label{eq: explicit functional form for G}
    \mathcal{G}\left(z_\Sigma \right) = \exp \left[ \frac{\pi}{A_\mathrm{Tor}} \overline{c}_\Sigma z_\Sigma\right] \prod_{\mu=1}^3 \tilde{\sigma}_\mathrm{Tor} \left( z_\Sigma - c_\mu \right), \quad c_1+c_2+c_3 = c_\Sigma = \frac{1}{2} \left( N_2 + N_\nu \right) L_1^\mathrm{Tor}+\frac{1}{2} \left( N_1 + N_\nu \right) L_2^\mathrm{Tor}.
\end{equation}
Because $\lim_{z\rightarrow 0}\tilde{\sigma}_\mathrm{Tor}(z)/z = 1,$ we see that these functions satisfy the correct nodal structure in real space. Furthermore, these functions are antisymmetric because of $\tilde{\sigma}_\mathrm{Tor}(z) = - \tilde{\sigma}_\mathrm{Tor}(-z).$ We now check the boundary condition 
\begin{equation}
    \begin{split}
        \mathcal{G}\left(z_\Sigma+L \right) &= \exp \left[ \frac{\pi}{A_\mathrm{Tor}} \overline{c}_\Sigma L\right] \xi^3_\mathrm{Tor} \left( \mathbf{L}\right) \exp \left[\frac{\pi}{A_\mathrm{Tor}} \bar{L} \left(3z_\Sigma - c_\Sigma  + \frac{3}{2}L\right) \right]\mathcal{G}\left(z_\Sigma \right), \\
        &= \exp \left[ \frac{\pi}{A_\mathrm{Tor}} \left(\overline{c}_\Sigma L-c_\Sigma \bar{L}\right)\right] \xi^3_\mathrm{Tor} \left( \mathbf{L}\right) \exp \left[\frac{3\pi}{A_\mathrm{Tor}} \bar{L} \left(z_\Sigma   + \frac{L}{2}\right) \right]\mathcal{G}\left(z_\Sigma \right)\\
        &= \xi \left(\mathbf{L}\right)\xi^{N_\nu-1}_\mathrm{Tor} \left( \mathbf{L}\right) \exp \left[\frac{3\pi}{A_\mathrm{Tor}} \bar{L} \left(z_\Sigma   + \frac{L}{2}\right) \right]\mathcal{G}\left(z_\Sigma \right),
    \end{split}
\end{equation}
where we have used the following identity
\begin{equation}
    \begin{split}
        \exp \left[ \frac{\pi}{A_\mathrm{Tor}} \left(\overline{c}_\Sigma L-c_\Sigma \bar{L}\right)\right]\xi^3_\mathrm{Tor} \left( \mathbf{L}\right)  &= \exp \left[ \frac{2\pi i}{A_\mathrm{Tor}} \mathrm{Im}\left(\overline{c}_\Sigma L\right)\right]\xi_\mathrm{Tor} \left( \mathbf{L}\right)  = \exp \left[ \frac{2\pi i}{A_\mathrm{Tor}} \mathrm{Im}\left(\overline{c}_\Sigma m_1L_1^\mathrm{Tor}+\overline{c}_\Sigma m_2L_2^\mathrm{Tor}\right)\right]\xi_\mathrm{Tor} \left( \mathbf{L}\right)  \\
        & = \exp \left[ \frac{\pi i}{A_\mathrm{Tor}} \mathrm{Im}\left((N_1+N_\nu) m_1\bar{L}_2^\mathrm{Tor}L_1^\mathrm{Tor}+(N_2+N_\nu) m_2\bar{L}_1^\mathrm{Tor}L_2^\mathrm{Tor}\right)\right]\xi_\mathrm{Tor} \left( \mathbf{L}\right) 
         \\
        & = (-1)^{(N_1+N_\nu) m_1-(N_2+N_\nu) m_2}\xi_\mathrm{Tor} \left( \mathbf{L}\right) = \xi \left(\mathbf{L}\right)\xi^{N_\nu-1}_\mathrm{Tor} (\mathbf{L}).
    \end{split}
\end{equation}
On the other hand, we also have
\begin{equation}
\begin{split}
    \prod_{j \neq i} \left[\tilde{\sigma}_\mathrm{Tor}\left(z_i+L-z_j \right) \right]^3 &= \xi^{3(N_\nu-1)}_\mathrm{Tor} (\mathbf{L}) \exp \left[\frac{3\pi}{A_\mathrm{Tor}}\bar{L} \left( \sum_{j \neq i}(z_i-z_j) + \frac{N_\nu-1}{2}L \right) \right] \prod_{j \neq i} \left[\tilde{\sigma}_\mathrm{Tor}\left(z_i-z_j \right) \right]^3\\&= \xi^{3(N_\nu-1)}_\mathrm{Tor} (\mathbf{L}) \exp \left[\frac{3\pi}{A_\mathrm{Tor}}\bar{L} \left( N_\nu z_i - z_\Sigma + \frac{N_\nu-1}{2}L \right) \right] \prod_{j \neq i} \left[\tilde{\sigma}_\mathrm{Tor}\left(z_i-z_j \right) \right]^3.
\end{split}
\end{equation}
Putting these results together, we find
\begin{equation}
    f_\Phi\left(z_1,\dots,z_i+L,\dots,z_{N_\nu}\right) = \xi(\mathbf{L})\exp\left[ \frac{\bar{L}}{2\ell_B^2}  \left( z_i  + \frac{L}{2}\right) \right]f_\Phi\left(z_1,\dots,z_i,\dots,z_{N_\nu}\right) ,
\end{equation}
which shows that the many-body state follows the proper boundary condition around the torus. Finally, we comment on the dimensionality of the space of the zero modes of $\hat{\mathcal{H}}_3$. Eq. \eqref{eq: explicit functional form for G} identifies $\mathcal{G}$ as a degree-three theta function on the torus. It is a standard theorem that the space of degree-$D$ theta functions on a torus has dimension $D$ \cite{mumford1983tata}. Therefore, the space of solutions satisfying Eq. \eqref{eq: R function} is three-dimensional. Since Eq. \eqref{eq: equivalence between R and G} establishes a one-to-one correspondence between the zero modes and the solutions of Eq. \eqref{eq: R function}, it follows that the dimension of the kernel of $\hat{\mathcal{H}}_3$ is three \cite{Yoshioka1983Ground, Tao1984Gauge, Niu1985Quantized, Haldane1985Many, Wen1990Ground}.

Next, we show that the zero modes of $\hat{\mathcal{H}}_3$ are also annihilated by $\hat{\mathcal{H}}_5.$ We claim that $\hat{\mathcal{H}}_5$ can be written as an integral of some function multiplied by $\hat{U}_1(Z)^\dagger \hat{U}_1(Z)$ \cite{Trugman1985Exact, Ledwith2023Vortexability}. It then immediately follows that $\hat{\mathcal{H}}_5\ket{\Phi_L}= 0$ because $\hat{U}_1(Z)\ket{\Phi_L} = 0.$ To write $\hat{\mathcal{H}}_5$ in terms of $\hat{U}_1,$  we write
\begin{equation}
    \begin{split}
        \hat{\mathcal{P}}^\dagger(\mathbf{Z},\mathbf{v}) \hat{\mathcal{P}}(\mathbf{Z},\mathbf{v}) &= \frac{1}{N_\mathrm{UC}^2} \abs{\mathcal{B}\left(\mathbf{Z}+\frac{\mathbf{v}}{2} \right)\mathcal{B}\left(\mathbf{Z}-\frac{\mathbf{v}}{2} \right)}^2 \exp \left[- \frac{\bar{Z}Z}{\ell_B^2}-\frac{\bar{v}v}{4\ell_B^2} \right]\sum_{j,i \geq 1\text{, } \mathrm{odd}} \bar{v}^j v^i \hat{U}^\dagger_j(Z)\hat{U}_i(Z),  \\
        &= \frac{1}{N_\mathrm{UC}^2} \abs{\mathcal{B}\left(\mathbf{Z} \right)}^4 \exp \left[- \frac{\bar{Z}Z}{\ell_B^2} \right] \mathcal{Y}\left(\mathbf{Z},\mathbf{v}\right)\sum_{j,i \geq 1\text{, } \mathrm{odd}} \bar{v}^j v^i \hat{U}^\dagger_j(Z)\hat{U}_i(Z),\\
        \mathcal{Y}\left(\mathbf{Z},\mathbf{v} \right) &= \frac{1}{\abs{\mathcal{B}\left(\mathbf{Z} \right)}^4}\abs{\mathcal{B}\left(\mathbf{Z}+\frac{\mathbf{v}}{2} \right)\mathcal{B}\left(\mathbf{Z}-\frac{\mathbf{v}}{2} \right)}^2 \exp \left[-\frac{\bar{v}v}{4\ell_B^2} \right].
    \end{split}
\end{equation}
The function $\mathcal{Y}$ satisfies $\mathcal{Y}\left(\mathbf{Z},\mathbf{v}\right)=\mathcal{Y}\left(\mathbf{Z},-\mathbf{v}\right)$ and $\mathcal{Y}\left(\mathbf{Z},\mathbf{0}\right) = 1$ wherever $\mathcal{B}(\mathbf{Z}) \neq 0.$ The ratio is not necessarily well-defined when $\mathcal{B}(\mathbf{Z}) = 0.$ Away from these singularities, the function is smooth. However, the $\hat{\mathcal{P}}^\dagger(\mathbf{Z},\mathbf{v}) \hat{\mathcal{P}}(\mathbf{Z},\mathbf{v})$ operator remains well-defined for all $\mathbf{Z}$ and $\mathbf{v}.$ Because $\mathcal{Y}$ is even in $\mathbf{v}$ and is purely real, we can expand it as 
\begin{equation}
    \mathcal{Y}(\mathbf{Z},\mathbf{v}) = 1 + \frac{1}{2}\mathcal{Y}_{v^2}(\mathbf{Z}) v^2 + \frac{1}{2}\overline{ \mathcal{Y}_{v^2}}(\mathbf{Z})  \bar{v}^2 + \mathcal{Y}_{v\bar{v}}(\mathbf{Z})  v\bar{v} + \mathcal{O}\left(|\mathbf{v}|^4 \right),
\end{equation}
where $\mathcal{Y}_{v^q\bar{v}^p} = \partial^q_{v}\partial_{\bar{v}}^p \mathcal{Y}|_{v=0}$ and we have exploited the realness of $\mathcal{Y}$ to substitute $\mathcal{Y}_{\bar{v}^2} = \overline{\mathcal{Y}_{v^2}}.$ Now, recalling that $\hat{\mathcal{H}}_5 = \frac{2\pi \ell_B}{15} \int_\mathrm{Tor} d^2 \mathbf{Z} \left[ \left(\nabla_{\mathbf{v}}^{2}\right)^2\hat{\mathcal{P}}^\dagger(\mathbf{Z},\mathbf{v}) \hat{\mathcal{P}}(\mathbf{Z},\mathbf{v}) \right]_{\mathbf{v} = \mathbf{0}}$ and $\left(\nabla_{\mathbf{v}}^{2}\right)^2 = 16 \partial^2_v \partial^2_{\bar{v}},$ we find
\begin{equation}
    \hat{\mathcal{H}}_5 = \frac{128\pi \ell_B}{15N_\mathrm{UC}^2} \int_{\mathrm{Tor}} d^2\mathbf{Z} \abs{\mathcal{B}(\mathbf{Z})}^4 \exp\left[- \frac{\bar{Z}Z}{\ell_B^2} \right] \mathcal{Y}_{v\bar{v}}(\mathbf{Z})  \hat{U}^\dagger_1(Z)\hat{U}_1(Z),
\end{equation}
which completes the proof. The function $\mathcal{Y}_{v\bar{v}}(\mathbf{Z})$ can be found by derivation:
\begin{equation}
\label{eq: Yvv}
    \begin{split}
        \mathcal{Y}_{v\bar{v}}(\mathbf{Z}) = -\frac{1}{4\ell_B^2} + \frac{1}{8} \nabla_{\mathbf{Z}}^2 \ln w(\mathbf{Z}).
    \end{split}
\end{equation}
This completes the proof that $\left[d_g\hat{\mathcal{H}}_1+d_g^3\hat{\mathcal{H}}_3+d_g^5\hat{\mathcal{H}}_5 \right]\ket{\Phi_L} = 0,$ where $\ket{\Phi_L}$ are the three Laughlin states that span the three-dimensional kernel of $\hat{\mathcal{H}}_3.$

\subsection{Bounds on the Remainder Term}

We now show that the remainder error term $\hat{\mathcal{H}}_R$ is bounded in operator norm. First, we show that $\mathcal{\hat{H}}_7$ does not annihilate the Laughlin states. This term involves $\left(\nabla_{\mathbf{v}}^{2}\right)^3 = 64 \partial^3_v \partial^3_{\bar{v}},$ which means that the only nonzero terms are those involving $v^3\bar{v}^3.$ Explicitly, we have
\begin{equation}
    \hat{\mathcal{H}}_7 = \frac{4352 \pi}{35} \frac{\ell_B}{N_\mathrm{UC}^2} \int_\mathrm{Tor} d^2\mathbf{Z} \exp\left[- \frac{\bar{Z}Z}{\ell_B^2} \right] \left[ \abs{\mathcal{B}(\mathbf{Z})}^4 \hat{U}_3^\dagger(Z)\hat{U}_3(Z) + A(\mathbf{Z})\hat{U}_1^\dagger(Z)\hat{U}_3(Z) + \overline{A(\mathbf{Z})} \hat{U}_3^\dagger(Z)\hat{U}_1(Z) + C(\mathbf{Z})\hat{U}_1^\dagger(Z)\hat{U}_1(Z) \right],
\end{equation}
where $A(\mathbf{Z})$ and $C(\mathbf{Z})$ are functions of $\abs{\mathcal{B}(\mathbf{Z})}^2$ and its derivatives. Because $\hat{\mathcal{H}}_7$ contains $\hat{U}_3$ in addition to $\hat{U}_1,$ it does not generically annihilate the Laughlin zero modes. Consequently, this shows that $\hat{\mathcal{H}}_R$ in general does not annihilate the Laughlin zero modes, which is to be expected. The splitting of the three degenerate zero modes, to leading order in $d_g$, is given by 
\begin{equation}
   e_7(\Phi_L)=d_g^7 \left[ \frac{4352 \pi}{35} \frac{\ell_B}{N_\mathrm{UC}^2} \int_\mathrm{Tor} d^2\mathbf{Z} \exp\left[- \frac{\bar{Z}Z}{\ell_B^2} \right] \abs{\mathcal{B}(\mathbf{Z})}^4 \norm{\hat{U}_3(Z)\Phi_L}^2\right] > 0,
\end{equation}
where $\Phi_L$ is now assumed to be normalized. In fact, the whole remainder can be bounded. Recall that 
\begin{equation}
    \norm{\hat{\mathcal{H}}_R} = \norm{\frac{2\pi \ell_B A_\mathrm{Tor}}{2} \sum_{\mathbf{q} \in \Lambda_\mathrm{Tor}^*} \frac{R[d_gq]}{q} \hat{\mathcal{F}}(-\mathbf{q},\mathbf{q})} \leq \frac{17\pi \ell_B A_\mathrm{Tor} d_g^7 }{315} \sum_{\mathbf{q} \in \Lambda_\mathrm{Tor}^*} q^6 \norm{\hat{\mathcal{F}}(-\mathbf{q},\mathbf{q})} = C_7 d_g^7,
\end{equation}
where, on a fixed torus with fixed $N_\nu,$ $C_7$ is finite because the form factors decay exponentially faster than any polynomial factor in $q$ and the $N_\nu$-particle space is finite-dimensional.

\section{Bounds on Many-Body Gaps}
 
\subsection{Dependence of Gaps on $d_g$}
 
While the previous section deals with ground-state properties, this section considers the effects of the real-space modulation of the band wavefunctions on the excitation gap. At a fixed particle number, the Hilbert space of the Hamiltonian is finite-dimensional with dimension $n_\mathcal{H} = \begin{pmatrix}
    N_\mathrm{UC} \\ N_\nu
\end{pmatrix}.$ Let us denote the eigenvalues of $\hat{\mathcal{H}}$: $0\leq E_1(\mathcal{H}) \leq E_2(\mathcal{H}) \leq E_3(\mathcal{H}) \leq E_4(\mathcal{H}) \leq \dots.$ If the Hamiltonian  contained only 
$\hat{\mathcal{H}}_1,$ $\hat{\mathcal{H}}_3,$ and $\hat{\mathcal{H}}_5,$ then $E_1(\mathcal{H})=E_2(\mathcal{H})=E_3(\mathcal{H}) = 0$ and $E_4(\mathcal{H})> 0$ for any fixed $N_\nu$ and sufficiently small $d_g$ (we have nothing to say about the thermodynamic limit in this work \cite{Moitra2026Instability}). In general, the three lowest-energy states are not degenerate but they should generically be close to each other in energy. To estimate their spread, we use the min-max principle applied to the three-dimensional span of the Laughlin states \cite{horn2012matrix}:
\begin{equation}
\label{eq: min-max}
    E_3(\mathcal{H}) \leq \sup_{\Phi_L \in\ker\hat{\mathcal{H}}_3, \norm{\Phi_L} = 1} \bra{\Phi_L} \hat{\mathcal{H}} \ket{\Phi_L} = \sup_{\Phi_L \in\ker\hat{\mathcal{H}}_3, \norm{\Phi_L} = 1} \bra{\Phi_L} \hat{\mathcal{H}}_R \ket{\Phi_L} \leq C_7d_g^7.
\end{equation}
This shows that the spread of the three lowest energy states is suppressed to order $d_g^7.$ To estimate the many-body gap, we use Weyl's inequality \cite{horn2012matrix}
\begin{equation}
    E_4(d_g^3\mathcal{H}_3) -\norm{\mathcal{H}-d_g^3\mathcal{H}_3} \leq E_4(\mathcal{H}) \leq E_4(d_g^3\mathcal{H}_3) + \norm{\mathcal{H}-d_g^3\mathcal{H}_3}.
\end{equation}
We denote by $\Delta_3>0$ the fourth eigenvalue of $\hat{\mathcal{H}}_3$ and use $\norm{\mathcal{H}-d_g^3\mathcal{H}_3} = O\left(d_g^5 \right)$ to find
\begin{equation}
\label{eq: Weyl's inequality}
    d_g^3 \Delta_3 -O(d_g^5) \leq E_4(\mathcal{H}).
\end{equation}
Thus, the gap is bounded below to leading order by $d_g^3\Delta_3.$ Combining Eq. \eqref{eq: min-max} and Eq. \eqref{eq: Weyl's inequality}, we find that the many-body gap has the following dependence on $d_g$:
\begin{equation}
\label{eq: gap}
    \Delta(d_g) = E_4(\mathcal{H})-E_3(\mathcal{H}) = d_g^3 \Delta_3 + O(d_g^5).
\end{equation}
This analysis implies that, as $d_g\rightarrow 0,$ the full many-body gap $\Delta(d_g)$ is controlled principally by the cubic order gap $\Delta_3$. 
 
\subsection{Pair Function Basis}
 
Inspired by this analysis of the $d_g$ dependence of the many-body gap, we now study the gap $\Delta_3$ of $\hat{\mathcal{H}}_3$ \cite{Trugman1985Exact, Haldane1983Fractional, Haldane1985Finite, duncan1987hierarchy, wojs2000composite, Rezayi2000Incompressible, Morf2002Excitation}. From Eqs. \eqref{eq: definition of D} and \eqref{eq: H_3 in terms of D}, we see that $\hat{\mathcal{H}}_3$ depends on $\mathcal{B}(\mathbf{r})$ in two different ways: (1) through a local multiplicative factor $[w(\mathbf{r})]^2$ and (2) through the normalization factor $\mathcal{N}_\mathbf{k}$ hidden in the definition of $\hat{D}(\mathbf{Z})$ \cite{Sarkar2026Similarity, zhang2026agentic}. To make analytic progress, we assume that $\abs{\mathcal{N}_\mathbf{k}}^2 = A_\mathrm{UC}$ is flat, i.e., independent of $\mathbf{k}.$ In this case, $\hat{\mathcal{H}}_3$ takes the form
\begin{equation}
    \begin{split}
    \hat{\mathcal{H}}_3 &= \frac{1 }{12\pi N_\mathrm{UC}^2 \ell_B^3 }\int_\mathrm{Tor} d^2\mathbf{Z} \left[w(\mathbf{Z})\right]^2  \hat{D}^\dagger(\mathbf{Z}) \hat{D}(\mathbf{Z}),\\
        \hat{D}(\mathbf{Z})&= A_\mathrm{UC} \sum_{\mathbf{k},\mathbf{k}' \in \mathrm{BZ}} \left[ \frac{\partial \psi^\mathrm{0LL}_{\mathbf{k}} \left(\mathbf{Z} \right)}{\partial Z} \psi^\mathrm{0LL}_{\mathbf{k}'} \left(\mathbf{Z} \right)-\psi^\mathrm{0LL}_{\mathbf{k}} \left(\mathbf{Z} \right)\frac{\partial \psi^\mathrm{0LL}_{\mathbf{k}'} \left(\mathbf{Z} \right)}{\partial Z}  \right] \hat{\Psi}_{\mathbf{k}'}\hat{\Psi}_\mathbf{k},
    \end{split}
\end{equation}
where it is now apparent that $\hat{D}$ depends only on properties of the zeroth Landau level through $\psi_\mathbf{k}^{\mathrm{0LL}}$ and does not depend at all on $\mathcal{B}(\mathbf{r}).$ This is the crucial aspect of the flat $\mathcal{N}_\mathbf{k}$ approximation. For every $\mathbf{Z},$ $0 \leq \left[w(\mathbf{Z})\right]^2 \leq \max_{\mathbf{Z}} \left[w(\mathbf{Z})\right]^2,$ so we obtain the following crude bounds
\begin{equation}
    0 \leq \hat{\mathcal{H}}_3 \leq \max_\mathbf{Z} \left[ w\left(\mathbf{Z} \right)\right]^2 \hat{\mathcal{H}}_3^\mathrm{0LL}, \quad \hat{\mathcal{H}}_3^\mathrm{0LL} = \frac{1 }{12\pi N_\mathrm{UC}^2 \ell_B^3 }\int_\mathrm{Tor} d^2\mathbf{Z}   \hat{D}^\dagger(\mathbf{Z}) \hat{D}(\mathbf{Z}).
\end{equation}
The floor is always zero because $\mathcal{B}(\mathbf{r})$ must vanish in every cell due to its phase winding around the cell.

To improve these bounds, we perform a change of basis to rewrite the cubic Hamiltonian in terms of charge-$2e$ lowest-level pair functions. Recalling that $\psi_\mathbf{k}^\mathrm{0LL} = N_\mathbf{k} e^{-Z\bar{Z}/4\ell_B^2}f_\mathbf{k}$ with $f_\mathbf{k}$ entire and $\partial_Z \psi_\mathbf{k}^\mathrm{0LL} = N_\mathbf{k}e^{-Z\bar{Z}/4\ell_B^2} \left( \partial_Z f_\mathbf{k}-\frac{\bar{Z}}{4\ell_B^2}f_\mathbf{k} \right),$ we have
\begin{equation}
    F_{\mathbf{k}\mathbf{k}'} = \frac{\partial \psi^\mathrm{0LL}_{\mathbf{k}} \left(\mathbf{Z} \right)}{\partial Z} \psi^\mathrm{0LL}_{\mathbf{k}'} \left(\mathbf{Z} \right)-\psi^\mathrm{0LL}_{\mathbf{k}} \left(\mathbf{Z} \right)\frac{\partial \psi^\mathrm{0LL}_{\mathbf{k}'} \left(\mathbf{Z} \right)}{\partial Z}  = N_\mathbf{k}N_{\mathbf{k}'} \exp \left[-\frac{Z\bar{Z}}{2\ell_B^2} \right] \left[\frac{\partial f_\mathbf{k}}{\partial Z} f_{\mathbf{k}'} - \frac{\partial f_{\mathbf{k}'}}{\partial Z} f_{\mathbf{k}} \right] = N_\mathbf{k}N_{\mathbf{k}'} \exp \left[-\frac{Z\bar{Z}}{2\ell_B^2} \right] h_{\mathbf{k}\mathbf{k}'}.
\end{equation}
The Gaussian factor $\exp \left[-Z\bar{Z}/2\ell_B^2 \right]$ is that of a charge $2e.$ The function $h_{\mathbf{k}\mathbf{k}'}$ obeys the transformation law
\begin{equation}
\label{eq: transformation of h}
    \begin{split}
        f_\mathbf{k}(Z+L) &= \xi(\mathbf{L}) e^{i\mathbf{k}\cdot \mathbf{L}}  \exp \left[ \frac{\bar{L}}{2\ell_B^2}\left(Z+\frac{L}{2}\right) \right] f_\mathbf{k}(Z), \\
        \frac{\partial f_\mathbf{k}(Z+L)}{\partial Z} &= \xi(\mathbf{L})e^{i\mathbf{k}\cdot \mathbf{L}}  \exp \left[ \frac{\bar{L}}{2\ell_B^2}\left(Z+\frac{L}{2}\right) \right] \left[\frac{\bar{L}}{2\ell_B^2}f_\mathbf{k}(Z)+ \frac{\partial f_\mathbf{k}(Z)}{\partial Z} \right],\\
        h_{\mathbf{k}\mathbf{k}'}(Z+L) &= e^{i\mathbf{Q}\cdot \mathbf{L}} \exp \left[ \frac{2\bar{L}}{2\ell_B^2}\left(Z+\frac{L}{2}\right) \right] h_{\mathbf{k}\mathbf{k}'}(Z), \quad \mathbf{Q} = \mathbf{k}+\mathbf{k}', \quad \mathbf{L} \in \Lambda.
    \end{split}
\end{equation}
Here, $\mathbf{Q}$ is only defined modulo $\Lambda^*.$ Notice the transformation law is of degree $D=2$ because a charge $2e$ sees two flux quanta per unit cell \cite{mumford1983tata}. Denote by $\mathbb{E}_\mathbf{Q}$ the set $ \lbrace  \exp \left[-\frac{Z\bar{Z}}{2\ell_B^2} \right] h_{\mathbf{k}\mathbf{k}'}: h \text{ entire satisfying the transformation law above}  \rbrace.$ The space only depends on total $\mathbf{Q},$ so we henceforth denote the space by $h_\mathbf{Q}.$ We now show that $\mathbb{E}_\mathbf{Q}$ is two-dimensional for every $\mathbf{Q}$. For $\chi \in \mathbb{E}_\mathbf{Q}$ and $\chi' \in \mathbb{E}_{\mathbf{Q}'},$ we have
\begin{equation}
\label{eq: chi chi'}
    \begin{split}
       \overline{ \chi'(\mathbf{Z}+\mathbf{L}) }\chi(\mathbf{Z}+\mathbf{L}) &= \exp\left[-\frac{Z\bar{Z}}{\ell_B^2} \right]\exp\left[-\frac{L\bar{Z} + Z\bar{L} +L\bar{L}}{\ell_B^2} + \frac{\bar{L}}{\ell_B^2}\left(Z+\frac{L}{2}\right) + \frac{L}{\ell_B^2}\left(\bar{Z}+\frac{\bar{L}}{2}\right) \right] e^{i (\mathbf{Q}-\mathbf{Q}')\cdot \mathbf{L}}\overline{h_{\mathbf{Q}'}(Z)} h_{\mathbf{Q}}(Z)\\
       &= e^{i (\mathbf{Q}-\mathbf{Q}')\cdot \mathbf{L}}\overline{ \chi'(\mathbf{Z}) }\chi(\mathbf{Z}).
    \end{split}
\end{equation}
In particular, we have that $|\chi|^2$ is periodic on the lattice. Under charge-$2e$ magnetic translations  $    \mathbb{T}_{2e}(\mathbf{L}) = \exp \left( \frac{i}{\hbar} \mathbf{L} \cdot \mathbf{K}_{2e} \right),$ where $\mathbf{K}_{2e} = \mathbf{p} +2e\mathbf{A}(\mathbf{r})$, these functions obey
\begin{equation}
    \begin{split}
        \mathbb{T}_{2e}(\mathbf{L}) \chi(\mathbf{Z}) &= \exp \left[ -\frac{i}{\ell_B^2} \mathbf{e}_z \cdot \left(\mathbf{L} \times \mathbf{Z}\right) \right] \chi(\mathbf{Z}+\mathbf{L}) = \exp \left[ \frac{L\bar{Z}-\bar{L}Z}{2\ell_B^2} -\frac{Z\bar{Z} +L\bar{Z} + Z\bar{L} +L\bar{L}}{2\ell_B^2}\right] h_\mathbf{Q}(Z+L) \\
        &= \exp \left[ -\frac{Z\bar{Z}}{2\ell_B^2}\right]\exp \left[ -\frac{\bar{L}}{\ell_B^2} \left(Z+\frac{L}{2}\right)\right] h_\mathbf{Q}(Z+L) = \exp \left[ -\frac{Z\bar{Z}}{2\ell_B^2}\right]\mathbb{t}(\mathbf{L})h_\mathbf{Q}(Z),\\
        \mathbb{t}(\mathbf{L})h_\mathbf{Q}(Z) &= \exp \left[ -\frac{\bar{L}}{\ell_B^2} \left(Z+\frac{L}{2}\right)\right] h_\mathbf{Q}(Z+L).
    \end{split}
\end{equation}
These newly defined $\mathbb{t}$ operators obey the composition law 
\begin{equation}
\begin{split}
        \mathbb{t}(\mathbf{L}) \mathbb{t}(\mathbf{L}') h_\mathbf{Q}(Z) &=  \exp \left[ -\frac{\bar{L}}{\ell_B^2} \left(Z+\frac{L}{2}\right)\right] \left[\mathbb{t}(\mathbf{L}')h_\mathbf{Q}\right](Z+L) \\
        &= \exp \left[ -\frac{\bar{L}}{\ell_B^2} \left(Z+\frac{L}{2}\right)\right] \exp \left[ -\frac{\bar{L'}}{\ell_B^2} \left(Z+L+\frac{L'}{2}\right)\right] h_\mathbf{Q}(Z+L' + L),\\
        \mathbb{t}(\mathbf{L}+\mathbf{L}') h_\mathbf{Q}(Z) &= \exp \left[ -\frac{\bar{L'}+\bar{L}}{\ell_B^2} \left(Z+\frac{L'+L}{2}\right)\right]h_\mathbf{Q}(Z+L'+L),\\
        \mathbb{t}(\mathbf{L}) \mathbb{t}(\mathbf{L}')&= \exp\left[\frac{\bar{L}L'-\bar{L'}L}{2\ell_B^2} \right]\mathbb{t}(\mathbf{L}+\mathbf{L}'),\quad 
        \mathbb{t}(\mathbf{L}) \mathbb{t}(\mathbf{L}')= \exp\left[\frac{2i\Im\left(\bar{L}L'\right)}{\ell_B^2} \right]\mathbb{t}(\mathbf{L}') \mathbb{t}(\mathbf{L}).
\end{split}
\end{equation}
For lattice vectors $\mathbf{L},$ we further have
\begin{equation}
\label{eq: property of small t}
    \mathbb{t}(\mathbf{L})h_\mathbf{Q}(Z) = \exp \left[ i \mathbf{Q}\cdot \mathbf{L}\right] h_\mathbf{Q}(Z), \quad \mathbf{L} \in \Lambda.
\end{equation}
We can now build two anticommuting involutions at half-lattice translations. For $\mathbf{L} = n_1\mathbf{a}_1+n_2\mathbf{a}_2,$ we have
\begin{equation}
    \mathbb{t}\left(\frac{\mathbf{a}_i}{2}\right) \mathbb{t}(\mathbf{L})= \exp\left[\frac{i\Im\left(\bar{a}_iL\right)}{\ell_B^2} \right]\mathbb{t}(\mathbf{L}) \mathbb{t}\left(\frac{\mathbf{a}_i}{2}\right) = \mathbb{t}(\mathbf{L})\mathbb{t}\left(\frac{\mathbf{a}_i}{2}\right).
\end{equation}
Therefore, $\mathbb{t}\left(\frac{\mathbf{a}_i}{2}\right)h_\mathbf{Q}(Z)$ obeys Eq. \eqref{eq: property of small t} and it is entire. This shows that half-lattice translations preserve $\mathbb{E}_\mathbf{Q}.$ On the other hand, $\left[\mathbb{t}\left(\frac{\mathbf{a}_i}{2}\right)\right]^2 = \mathbb{t}\left(\mathbf{a}_i\right) $ and so its action on $\mathbb{E}_\mathbf{Q}$ is just multiplication by $ \exp \left[ i \mathbf{Q}\cdot \mathbf{a}_i\right].$ Therefore, the following operators are involutions on $\mathbb{E}_\mathbf{Q}$
\begin{equation}
    \hat{X}_i = \exp \left[ -\frac{i\mathbf{Q}\cdot \mathbf{a}_i}{2} \right]\mathbb{t}\left(\frac{\mathbf{a}_i}{2}\right), \quad \hat{X}_i^2 = 1.
\end{equation}
Because a charge $2e$ encloses half a flux quantum in a quarter of the cell, we also have 
\begin{equation}
    \hat{X}_1\hat{X}_2 = \exp \left[ -\frac{i\mathbf{Q}\cdot (\mathbf{a}_1+\mathbf{a}_2)}{2} \right]\mathbb{t}\left(\frac{\mathbf{a}_1}{2}\right)\mathbb{t}\left(\frac{\mathbf{a}_2}{2}\right)  = \exp \left[ -\frac{i\mathbf{Q}\cdot (\mathbf{a}_1+\mathbf{a}_2)}{2} \right]\exp\left[\frac{i\Im\left(\bar{a}_1a_2\right)}{2\ell_B^2} \right]\mathbb{t}\left(\frac{\mathbf{a}_2}{2}\right)\mathbb{t}\left(\frac{\mathbf{a}_1}{2}\right) = - \hat{X}_2\hat{X_1}.
\end{equation}
Finally, these operators are Hermitian because they are unitary with respect to the unit-cell inner product and are their own inverses. That they are unitary follows from $|\mathbb{T}_{2e}(\mathbf{L}) \chi(\mathbf{Z})| = |\chi(\mathbf{Z}+\mathbf{L})|$ and the periodicity of $|\chi|$.

Now, we show that $\dim \mathbb{E}_\mathbf{Q} = 2.$ Clearly, we know that it is not empty since we can choose $h_\mathbf{Q} = f_{\mathbf{k}} f_{\mathbf{Q}-\mathbf{k}},$ which satisfies Eq. \eqref{eq: transformation of h}. Because $\hat{X}_1^2 = 1,$ its eigenvalues are $\pm 1$; let us split $\mathbb{E}_\mathbf{Q} = \mathbb{E}_\mathbf{Q}^+\oplus \mathbb{E}_\mathbf{Q}^-.$ Because $\hat{X}_2$ anticommutes with $\hat{X}_1,$ it maps $\mathbb{E}_\mathbf{Q}^\pm \mapsto \mathbb{E}_\mathbf{Q}^\mp.$ This is a bijective map because all involutions are bijective. Therefore, $\dim \mathbb{E}_\mathbf{Q}^+ = \dim \mathbb{E}_\mathbf{Q}^- \geq 1.$ The holomorphic factor of a function in $\mathbb{E}_\mathbf{Q}^+$ satisfies $\mathbb{t}\left(\mathbf{a}_2\right) h_\mathbf{Q}(Z) = \exp \left[ i\mathbf{Q}\cdot \mathbf{a}_2\right]h_\mathbf{Q}(Z)$ and
\begin{equation}
    \hat{X}_1 h_\mathbf{Q}(Z) = \exp \left[ -\frac{i\mathbf{Q}\cdot \mathbf{a}_1}{2} \right]\mathbb{t}\left(\frac{\mathbf{a}_1}{2}\right) h_\mathbf{Q}(Z) = +h_\mathbf{Q}(Z) \rightarrow \mathbb{t}\left(\frac{\mathbf{a}_1}{2}\right) h_\mathbf{Q}(Z) = \exp \left[ +\frac{i\mathbf{Q}\cdot \mathbf{a}_1}{2} \right]h_\mathbf{Q}(Z).
\end{equation}
This shows that functions in $\mathbb{E}_\mathbf{Q}^+$ satisfy the transformation law of degree one on the lattice spanned by $\mathbf{a}_1/2$ and $\mathbf{a}_2$:
\begin{equation}
    h_\mathbf{Q}(Z+L) = (-1)^{n_1n_2}e^{i\mathbf{Q}\cdot \mathbf{L}} \exp \left[ \frac{\bar{L}}{\ell_B^2} \left(Z+\frac{L}{2}\right)\right] h_\mathbf{Q}(Z), \quad \mathbf{L} = n_1\frac{\mathbf{a}_1}{2}+n_2\mathbf{a}_2,\ n_1,n_2\in\mathbb{Z}.
\end{equation}
Due to the winding around the unit cell, it must have one zero per unit cell of this reduced lattice. The ratio of two functions in $\mathbb{E}_\mathbf{Q}^+$ must therefore be periodic and meromorphic with at most one simple pole per unit cell.  A meromorphic function that is doubly periodic with at most one simple pole and no other possible singularities in  each unit cell must be constant by the residue theorem and Liouville's theorem \cite{conway1978functions}. Hence, $\dim \mathbb{E}_\mathbf{Q}^+=\dim \mathbb{E}_\mathbf{Q}^- = 1$ and $\dim \mathbb{E}_\mathbf{Q} = 2.$ With this, we now know that $\hat{X}_i$ can be represented by $2\times2$ unitary and Hermitian matrices in an appropriate basis. For example, we take $\chi_{\mathbf{Q},1} \in \mathbb{E}^+$ normalized to the unit cell and define $\chi_{\mathbf{Q},2} = \hat{X}_2 \chi_{\mathbf{Q},1}.$ Because $\hat{X}_2$ is unitary, $\chi_{\mathbf{Q},2}$ is also normalized if $\chi_{\mathbf{Q},1}$ is normalized. We have
\begin{equation}
    \hat{X}_1 \chi_{\mathbf{Q},2} = \hat{X}_1 \hat{X}_2\chi_{\mathbf{Q},1} = -\hat{X}_2\hat{X}_1 \chi_{\mathbf{Q},1} = -\chi_{\mathbf{Q},2}, \quad \quad  \hat{X}_2 \chi_{\mathbf{Q},2} = \hat{X}_2^2 \chi_{\mathbf{Q},1} = \chi_{\mathbf{Q},1}.
\end{equation}
Therefore, in the basis of these functions, we have
\begin{equation}
    \hat{X}_1 = \begin{pmatrix}
        1 & 0 \\
        0 &-1
    \end{pmatrix} = \sigma_z, \quad     \hat{X}_2 = \begin{pmatrix}
        0 & 1 \\
        1 & 0
    \end{pmatrix} = \sigma_x.
\end{equation}

Next, we write $\hat{\mathcal{H}}_3$ in this new $2\times 2$ basis. Because each $F_{\mathbf{k},\mathbf{k}'}$ lies in $\mathbb{E}_\mathbf{Q}$, we can expand it using the basis functions $F_{\mathbf{k},\mathbf{k}'} = \sum_{s} \chi_{\mathbf{Q},s} \bra{\chi_{\mathbf{Q},s}}\ket{F_{\mathbf{k},\mathbf{k}'}}$:
\begin{equation}
    \begin{split}
        \hat{D}(\mathbf{Z}) &=  \sum_{\mathbf{Q}\in \mathrm{BZ}} \sum_{s=1,2} \chi_{\mathbf{Q},s} \left[ A_\mathrm{UC}\sum_{\left[ \mathbf{k}+\mathbf{k}'\right] = \mathbf{Q}}\bra{\chi_{\mathbf{Q},s}}\ket{F_{\mathbf{k},\mathbf{k}'}} \hat{\Psi}_{\mathbf{k}'}\hat{\Psi}_{\mathbf{k}}\right] =  \sum_{\mathbf{Q}\in \mathrm{BZ}} \sum_{s=1,2} \chi_{\mathbf{Q},s}  \hat{d}_{\mathbf{Q},s} \\
        \hat{\mathcal{H}}_3 &=   \frac{1 }{12\pi N_\mathrm{UC}^2 \ell_B^3 }\sum_{\mathbf{Q},\mathbf{Q}'\in \mathrm{BZ}} \sum_{s,s'=1,2}\left[\int_\mathrm{Tor} d^2\mathbf{Z} \overline{\chi_{\mathbf{Q}',s'}(\mathbf{Z})}\left[w(\mathbf{Z})\right]^2\chi_{\mathbf{Q},s}(\mathbf{Z})\right] \hat{d}^\dagger_{\mathbf{Q}',s'} \hat{d}_{\mathbf{Q},s}.
    \end{split}
\end{equation}
Because $w^2$ is periodic in $\mathbf{Z}$, we can expand it in a Fourier series. This allows us to diagonalize the Hamiltonian in independent $\mathbf{Q}$ sectors. Using Eq. \eqref{eq: chi chi'}, we see that whenever $\mathbf{Q} \neq \mathbf{Q}',$ there is a complex exponential factor $e^{i(\mathbf{Q}-\mathbf{Q}')\cdot \mathbf{Z}}$ that enforces a $\delta$ function when integrated over the torus:
\begin{equation}
\begin{split}
\int_\mathrm{Tor} d^2\mathbf{Z} \overline{\chi_{\mathbf{Q}',s'}(\mathbf{Z})}\left[w(\mathbf{Z})\right]^2\chi_{\mathbf{Q},s}(\mathbf{Z}) &= N_\mathrm{UC} \delta_{\mathbf{Q},\mathbf{Q}'} \mathbb{H}_{s',s}(\mathbf{Q}), \quad \mathbb{H}_{s',s}(\mathbf{Q}) = \int_\mathrm{UC} d^2\mathbf{Z} \overline{\chi_{\mathbf{Q},s'}(\mathbf{Z})}\left[w(\mathbf{Z})\right]^2\chi_{\mathbf{Q},s}(\mathbf{Z}),\\
\hat{\mathcal{H}}_3 &=   \frac{1 }{12\pi N_\mathrm{UC} \ell_B^3 }\sum_{\mathbf{Q}\in \mathrm{BZ}} \sum_{s,s'=1,2} \hat{d}^\dagger_{\mathbf{Q},s'}  \mathbb{H}_{s',s}(\mathbf{Q}) \hat{d}_{\mathbf{Q},s}.   
\end{split}
\end{equation}
As shown before, $\hat{\mathcal{H}}_3$ is positive semidefinite. This is reflected in the fact that $\mathbb{H}$ is Hermitian and non-negative. For the lowest Landau level, $w = 1$ and $\mathbb{H} = 1.$ We now work out explicitly the matrix elements of $\mathbb{H}.$ Because $w(\mathbf{Z}) = \sum_{\mathbf{G}} e^{i\mathbf{G}\cdot \mathbf{Z}}\rho^\mathcal{B}_\mathbf{G}$ and $\left(w^2\right)_\mathbf{G} = \sum_{\mathbf{G}'} \rho_{\mathbf{G}'}^\mathcal{B}\rho^\mathcal{B}_{\mathbf{G}-\mathbf{G}'},$ we have
\begin{equation}
    \mathbb{H}_{s',s}(\mathbf{Q}) = \sum_{\mathbf{G}\in \Lambda^*} \left(w^2 \right)_\mathbf{G} M(\mathbf{G},\mathbf{Q}), \quad M_{s',s}(\mathbf{G},\mathbf{Q}) = \int_\mathrm{UC} d^2\mathbf{Z}\overline{\chi_{\mathbf{Q},s'}(\mathbf{Z})}e^{i\mathbf{G}\cdot \mathbf{Z}}\chi_{\mathbf{Q},s}(\mathbf{Z}).
\end{equation}
The integrand is periodic so the integral is independent of the choice of unit cell. The sum converges absolutely because $|M|\leq 1$ and $\rho^\mathcal{B}$ decays like a Gaussian. So the Hamiltonian is well-defined in this basis. To compute $M,$ we write $e^{i\mathbf{G}\cdot \mathbf{Z}} =  \mathbb{D}_{2e}\left(\mathbf{L}_\mathbf{G}/2\right)\mathbb{T}_{2e}\left({\mathbf{L}_\mathbf{G}}/2\right),$ where $\mathbb{D}_{2e}\left(\mathbf{L}/2\right) = \exp \left( \left[L \hat{a}_{2e}^\dagger-\bar{L}\hat{a}_{2e}\right]/2\ell_B \right) = \exp \left[-|L|^2/8\ell_B^2\right] \exp \left[L\hat{a}^\dagger_{2e}/2\ell_B\right] \exp \left[-\bar{L}\hat{a}_{2e}/2\ell_B\right]$ à la the Baker–Campbell–Hausdorff formula \cite{Cahill1969Ordered, Girvin1986Magneto}. With $\chi,\chi'\in \mathbb{E}_\mathbf{Q},$ we have
\begin{equation}
\begin{split}
        \bra{\chi'} \mathbb{D}_{2e}\left(\mathbf{L}/2\right)\ket{\chi} &=\exp \left[-|L|^2/8\ell_B^2\right] \bra{\chi'}  \exp \left[L\hat{a}^\dagger_{2e}/2\ell_B\right] \exp \left[-\bar{L}\hat{a}_{2e}/2\ell_B\right]\ket{\chi} \\
        &=\exp \left[-|L|^2/8\ell_B^2\right] \bra{\exp \left[\bar{L}\hat{a}_{2e}/2\ell_B\right]\chi'}   \ket{\exp \left[-\bar{L}\hat{a}_{2e}/2\ell_B\right]\chi}=\exp \left[-|L|^2/8\ell_B^2\right] \bra{\chi'}   \ket{\chi},
\end{split}
\end{equation}
where in the last step, we have used the fact that $\chi$ is annihilated by $\hat{a}_{2e}$. Putting the pieces together, we have
\begin{equation}
    M_{s',s}(\mathbf{G},\mathbf{Q}) = \exp \left[-|\mathbf{L}_\mathbf{G}|^2/8\ell_B^2\right]\int_\mathrm{UC} d^2\mathbf{Z}\overline{\chi_{\mathbf{Q},s'}(\mathbf{Z})}\mathbb{T}_{2e}(\mathbf{L}_\mathbf{G}/2)\chi_{\mathbf{Q},s}(\mathbf{Z}) = \exp \left[-|\mathbf{L}_\mathbf{G}|^2/8\ell_B^2\right] \left[\mathbb{t}_{\mathbf{Q}}\left(\frac{\mathbf{L}_\mathbf{G}}{2} \right) \right]_{s',s}.
\end{equation}
For $\mathbf{L} = n_1 \mathbf{a}_1 + n_2 \mathbf{a}_2,$ we have
\begin{equation}
    \mathbb{t}_{\mathbf{Q}}\left(\frac{\mathbf{L}}{2} \right) = i^{n_1n_2} \exp \left[ \frac{i\mathbf{Q}\cdot\mathbf{L}}{2}\right] \sigma_x^{n_2}\sigma_z^{n_1}.
\end{equation}
Therefore, the matrix elements are 
\begin{equation}
\label{eq: Hamiltonian in two-body basis}
\begin{split}
    \mathbb{H}(\mathbf{Q}) &= \sum_{\mathbf{G}\in \Lambda^*} \left(w^2 \right)_\mathbf{G} \exp \left[-\frac{|\mathbf{L}_\mathbf{G}|^2}{8\ell_B^2}\right] \mathbb{t}_{\mathbf{Q}}\left(\frac{\mathbf{L_\mathbf{G}}}{2} \right) \\
    &=\sum_{\mathbf G=m_1\mathbf b_1+m_2\mathbf b_2\,\in\,\Lambda^*}(w^2)_{\mathbf G}\;\exp\!\left[-\frac{\ell_B^2|\mathbf G|^2}{8}\right]i^{-m_1m_2}\,\exp\!\left[\frac{i\ell_B^2}{2}\,\mathbf e_z\cdot(\mathbf G\times\mathbf Q)\right]\,\sigma_x^{m_1}\sigma_z^{m_2}.
\end{split}
\end{equation}
As a consistency check, for the pure Landau level, $w = 1$ implies that $w^2 = 1$ and $(w^2)_{\mathbf{G}} = \delta_{\mathbf{G},\mathbf{0}}$ and $\mathbb{H}(\mathbf{Q}) = 1$ for all $\mathbf{Q},$ as claimed.

\subsection{Bounds on $\Delta_3$}

In this section, we show that the excitation gap of $\hat{\mathcal{H}}_3 =   \left[12\pi N_\mathrm{UC} \ell_B^3 \right]^{-1}\sum_{\mathbf{Q}\in \mathrm{BZ}} \sum_{s,s'=1,2} \hat{d}^\dagger_{\mathbf{Q},s'}  \mathbb{H}_{s',s}(\mathbf{Q}) \hat{d}_{\mathbf{Q},s}$ can be bounded \cite{zhang2026agentic,liu2026evaluate}. We denote by $\hat{\mathcal{H}}_3^{\mathrm{0LL}} = \left[12\pi N_\mathrm{UC} \ell_B^3 \right]^{-1}\sum_{\mathbf{Q}\in \mathrm{BZ}} \sum_{s=1,2} \hat{d}^\dagger_{\mathbf{Q},s}  \hat{d}_{\mathbf{Q},s}$ the corresponding Landau-level cubic Hamiltonian \cite{Haldane1983Fractional, Trugman1985Exact}. For any state $\Phi$ (not necessarily a zero mode), we define $\mathbb{g}_{s,s'}(\mathbf{Q})=\bra{\hat{d}_{\mathbf{Q},s'}\Phi}\ket{\hat{d}_{\mathbf{Q},s}\Phi}.$ This matrix is Hermitian and positive semidefinite: for $\mathbf{c} \in \mathbb{C}^2,$ $\mathbf{c}^\dagger \mathbb{g}(\mathbf{Q})\mathbf{c} = \norm{\sum_{s} \bar{c}_s \hat{d}_{\mathbf{Q},s}\Phi}^2\geq 0.$ We have
\begin{equation}
    \begin{split}
        \bra{\Phi} \hat{\mathcal{H}}_3 \ket{\Phi} &= \frac{1}{12\pi N_\mathrm{UC} \ell_B^3} \sum_{\mathbf{Q} \in \mathrm{BZ}} \Tr\left[\mathbb{H}(\mathbf{Q})\mathbb{g}(\mathbf{Q})\right],\quad \quad
        \bra{\Phi} \hat{\mathcal{H}}_3^\mathrm{0LL} \ket{\Phi} = \frac{1}{12\pi N_\mathrm{UC} \ell_B^3} \sum_{\mathbf{Q} \in \mathrm{BZ}} \Tr\left[\mathbb{g}(\mathbf{Q})\right].
    \end{split}
\end{equation}
Defining $\lambda_\mathrm{min} = \min_{\mathbf{Q}\in \mathrm{BZ}}\left( \text{smaller eigenvalue of }\mathbb{H}(\mathbf{Q}) \right),$ we have, for every $\mathbf{Q},$ $\mathbb{H}(\mathbf{Q})-\lambda_\mathrm{min}\geq 0\rightarrow \Tr\left[(\mathbb{H}(\mathbf{Q})-\lambda_\mathrm{min} )\mathbb{g}(\mathbf{Q})\right]\geq 0.$ Summing over $\mathbf{Q}$ gives $\bra{\Phi} \hat{\mathcal{H}}_3 \ket{\Phi} \geq \lambda_\mathrm{min}\bra{\Phi} \hat{\mathcal{H}}_3^\mathrm{0LL} \ket{\Phi}$ for every $\Phi.$ So we can write as an operator statement $\hat{\mathcal{H}}_3 \geq \lambda_\mathrm{min} \hat{\mathcal{H}}_3^\mathrm{0LL}.$ By the same argument, we also have $\hat{\mathcal{H}}_3 \leq \lambda_\mathrm{max} \hat{\mathcal{H}}_3^\mathrm{0LL},$ where $\lambda_\mathrm{max} = \max_{\mathbf{Q}\in \mathrm{BZ}}\left( \text{larger eigenvalue of }\mathbb{H}(\mathbf{Q}) \right).$ To summarize, we have \cite{zhang2026agentic}
\begin{equation}
    \lambda_\mathrm{min} \hat{\mathcal{H}}_3^\mathrm{0LL} \leq \hat{\mathcal{H}}_3 \leq   \lambda_\mathrm{max} \hat{\mathcal{H}}_3^\mathrm{0LL}.
\end{equation}
It is clear that $\mathbb{H}$ is non-negative. We now show that $\mathbb{H}$ is actually positive definite for every $\mathbf{Q}.$ For every $\mathbf{c}\in \mathbb{C}^2,$ setting $\varphi(\mathbf{Q}) = c_1\chi_{\mathbf{Q},1}+c_2\chi_{\mathbf{Q},2},$ we have $\mathbf{c}^\dagger \mathbb{H}(\mathbf{Q}) \mathbf{c} = \int_\mathrm{UC} d^2\mathbf{Z} \left[w(\mathbf{Z})\right]^2 |\varphi(\mathbf{Z})|^2> 0,$ since neither $w$ nor $\varphi$ vanishes on a dense set. Therefore, $\lambda_\mathrm{min} >0.$ Notice that positive definiteness is a property of the $2\times2$ matrix in pair space, not of the many-body operator. Thus, this does not contradict the fact that $\hat{\mathcal{H}}_3$ has a non-empty kernel. Now, for any state $\Phi \in \ker \left( \hat{\mathcal{H}}_3\right), $ $0=\bra{\Phi} \hat{\mathcal{H}}_3 \ket{\Phi} \geq \lambda_\mathrm{min}\bra{\Phi} \hat{\mathcal{H}}_3^\mathrm{0LL} \ket{\Phi} \rightarrow \bra{\Phi} \hat{\mathcal{H}}_3^\mathrm{0LL} \ket{\Phi} = 0.$ Together with $\hat{\mathcal{H}}_3 \leq \lambda_\mathrm{max} \hat{\mathcal{H}}_3^\mathrm{0LL}$, which gives the reverse inclusion, this shows that $\ker \left( \hat{\mathcal{H}}_3\right) = \ker \left( \hat{\mathcal{H}}^\mathrm{0LL}_3\right),$ i.e., the Laughlin states are in the kernel of both the Landau-level Hamiltonian and the modulated Hamiltonian. For the state $\Phi \perp \ker \left( \hat{\mathcal{H}}_3\right)$ with $E_4(\mathcal{H}_3) = \Delta_3 = \min_{\Phi\perp \ker{\hat{\mathcal{H}}_3},\norm{\Phi}=1} \bra{\Phi}\hat{\mathcal{H}}_3 \ket{\Phi},$ we have
\begin{equation}
    \Delta_3 \geq \lambda_\mathrm{min} \bra{\Phi}\hat{\mathcal{H}}_3^\mathrm{0LL}\ket{\Phi} \geq \lambda_\mathrm{min} \Delta_3^\mathrm{0LL},
\end{equation}
where  $\hat{\mathcal{H}}_3^\mathrm{0LL}\geq \Delta_3^\mathrm{0LL}=\min_{\Phi\perp \ker{\hat{\mathcal{H}}_3},\norm{\Phi}=1} \bra{\Phi}\hat{\mathcal{H}}_3^\mathrm{0LL} \ket{\Phi}$ on the orthogonal space to the kernel. By definition of $\Delta_3,$ we also have, for any state $\Phi \perp \ker \left(\hat{\mathcal{H}}_3 \right),$
\begin{equation}
    \Delta_3 \leq \bra{\Phi}\hat{\mathcal{H}}_3 \ket{\Phi} \leq \lambda_\mathrm{max}\bra{\Phi}\hat{\mathcal{H}}_3^\mathrm{0LL} \ket{\Phi}.
\end{equation}
Now, we choose $\Phi$ to be the state that gives the eigenvalue $\Delta_3^\mathrm{0LL}.$ In brief, we have
\begin{equation}
    \lambda_\mathrm{min} \Delta_3^\mathrm{0LL} \leq \Delta_3 \leq \lambda_\mathrm{max} \Delta_3^\mathrm{0LL}.
\end{equation}
The proofs of the ceiling and the floor are similar but not the same. Both cases require the common kernel for $\hat{\mathcal{H}}_3$ and $\hat{\mathcal{H}}_3^\mathrm{0LL}.$ For the floor proof, we take advantage of an operator inequality. For the ceiling proof, we use the gap state of $\hat{\mathcal{H}}_3^\mathrm{0LL}$ as the trial state, but there is considerable flexibility here. As such, there is not much analytical improvement one can implement for the floor bound, but for the ceiling bound, there is significant improvement we can obtain by effectively averaging over the trial states.

We now interpret the meaning of $\lambda_\mathrm{min}.$ It is the smallest contact weight that a pair of particles in the lowest level can experience. Mathematically, it is the minimum of the functional 
\begin{equation}
   \lambda_\mathrm{min}= \min_\mathbf{Q} \min_{\varphi\in\mathbb{E}_\mathbf{Q},\norm{\varphi} = 1} \int_\mathrm{UC} d^2\mathbf{Z}\left[ w(\mathbf{Z})\right]^2 \abs{\varphi(\mathbf{Z})}^2.
\end{equation}
We have numerically checked that this bound cannot be improved much. As an operator bound, it is the best we can obtain. Referring to Eq. \eqref{eq: Hamiltonian in two-body basis}, we can write $\mathbb{H}(\mathbf{Q}) = \mathbb{h}_0(\mathbf{Q}) \sigma_0+\mathbb{h}_x(\mathbf{Q})\sigma_x+\mathbb{h}_y(\mathbf{Q})\sigma_y+\mathbb{h}_z(\mathbf{Q})\sigma_z,$ where $\mathbb{h}_i$ are the sums in Eq. \eqref{eq: Hamiltonian in two-body basis} sorted by the parities of $m_1$ and $m_2$:
\begin{equation}
    \begin{split}
        \mathbb{h}_0(\mathbf{Q}) &= \sum_{ m_1\text{ even, } m_2 \text{ even} } (w^2)_{\mathbf G}\;\exp\!\left[-\frac{\ell_B^2|\mathbf G|^2}{8}\right] \exp \left[i\pi \left( m_1Q_2-m_2Q_1\right) \right], \\
        \mathbb{h}_x(\mathbf{Q}) &= \sum_{ m_1\text{ odd, } m_2 \text{ even} }(w^2)_{\mathbf G}\;\exp\!\left[-\frac{\ell_B^2|\mathbf G|^2}{8}\right](-1)^{m_2/2}\exp \left[i\pi \left( m_1Q_2-m_2Q_1\right) \right],\\
        \mathbb{h}_y(\mathbf{Q}) &= \sum_{ m_1\text{ odd, } m_2 \text{ odd} }(w^2)_{\mathbf G}\;\exp\!\left[-\frac{\ell_B^2|\mathbf G|^2}{8}\right](-1)^{(m_1m_2+1)/2}\exp \left[i\pi \left( m_1Q_2-m_2Q_1\right) \right],\\
        \mathbb{h}_z(\mathbf{Q}) &= \sum_{ m_1\text{ even, } m_2 \text{ odd} }(w^2)_{\mathbf G}\;\exp\!\left[-\frac{\ell_B^2|\mathbf G|^2}{8}\right](-1)^{m_1/2}\exp \left[i\pi \left( m_1Q_2-m_2Q_1\right) \right],\\
    \end{split}
\end{equation}
where $\mathbf{G}=m_1\mathbf{b}_1+m_2\mathbf{b}_2$ and $\mathbf{Q} = Q_1\mathbf{b}_1+Q_2\mathbf{b}_2$ with $Q_1,Q_2\in \left[ 0,1\right).$ Under $Q_1\mapsto Q_1+1,$ $\mathbb{h}_0$ and $\mathbb{h}_x$ are periodic while $\mathbb{h}_y$ and $\mathbb{h}_z$ change sign. Under $Q_2 \mapsto Q_2+1,$ $\mathbb{h}_0$ and $\mathbb{h}_z$ are periodic while $\mathbb{h}_x$ and $\mathbb{h}_y$ change sign. Because of this, we conclude
\begin{equation}
    \mathbb{H}(\mathbf{Q}+\mathbf{b}_1) = \sigma_x \mathbb{H}(\mathbf{Q})\sigma_x, \quad     \mathbb{H}(\mathbf{Q}+\mathbf{b}_2) = \sigma_z \mathbb{H}(\mathbf{Q})\sigma_z,\quad     \mathbb{H}(\mathbf{Q}+\mathbf{b}_1+\mathbf{b}_2) = \sigma_y \mathbb{H}(\mathbf{Q})\sigma_y.
\end{equation}
Thus, the eigenvalues of $\mathbb{H}(\mathbf{Q})$ are periodic in $\mathbf{Q}.$ We can therefore plot them as a two-band band structure in the Brillouin zone. $\lambda_\mathrm{min}$ is the minimum ``energy" in the band structure, while $\lambda_\mathrm{max}$ is the maximum ``energy" in the band structure. The eigenvalues of $\mathbb{H}(\mathbf{Q})$ are
\begin{equation}
    \lambda_\pm(\mathbf{Q}) = \mathbb{h}_0(\mathbf{Q}) \pm \sqrt{\mathbb{h}^2_x(\mathbf{Q})+\mathbb{h}^2_y(\mathbf{Q})+\mathbb{h}^2_z(\mathbf{Q})},
\end{equation}
and $\lambda_\mathrm{min} = \min_{\mathbf{Q}\in\mathrm{BZ}} \lambda_-(\mathbf{Q})$ and $\lambda_\mathrm{max} = \max_{\mathbf{Q}\in\mathrm{BZ}} \lambda_+(\mathbf{Q}).$ Defining  \cite{Sarkar2026Similarity, zhang2026agentic, abrikosov1957magnetic, Kleiner1964Bulk}
\begin{equation}
    M_2 = \frac{1}{A_\mathrm{UC}}\int_\mathrm{UC} \left[w(\mathbf{r})\right]^2 d^2\mathbf{r} = A_\mathrm{UC} \int_\mathrm{UC} \abs{\mathcal{B}(\mathbf{r})}^4 d^2\mathbf{r} = \sum_{\mathbf{G}\in \Lambda^*}\abs{\rho_\mathbf{G}^\mathcal{B}}^2 =\left( w^2\right)_{\mathbf{G}=\mathbf{0}},
\end{equation}
we see that $\mathbb{h}_0(\mathbf{Q}) = M_2 +\sum_{ m_1\text{ even, } m_2 \text{ even, } (m_1,m_2)\neq(0,0) } (w^2)_{\mathbf G}\;\exp\!\left[-\frac{\ell_B^2|\mathbf G|^2}{8}\right] \exp \left[i\pi \left( m_1Q_2-m_2Q_1\right) \right].$ By the triangle inequality, we have, for every $\mathbf{Q},$
\begin{equation}
\begin{split}
    \abs{\mathbb{h}_0(\mathbf{Q}) - M_2} \leq S_0 &= \sum_{ m_1\text{ even, } m_2 \text{ even, } (m_1,m_2)\neq(0,0) } \abs{(w^2)_{\mathbf G}}\;\exp\!\left[-\frac{\ell_B^2|\mathbf G|^2}{8}\right],\\
    \abs{\mathbb{h}_\mu(\mathbf{Q})} \leq S_\mu &=  \sum_{ \mu } \abs{(w^2)_{\mathbf G}}\;\exp\!\left[-\frac{\ell_B^2|\mathbf G|^2}{8}\right], \quad \mu = \lbrace x,y,z\rbrace.
\end{split}
\end{equation}
Here, the index $\mu= \lbrace x,y,z\rbrace$ for the sum indicates the appropriate domain over $(m_1,m_2)$ for each component $\mathbb{h}_\mu.$ We emphasize that by taking the modulus of each term in the sums, all dependence on $\mathbf{Q}$ disappears because $\mathbf{Q}$ only enters as a pure phase: $\lbrace S_0,S_x,S_y,S_z\rbrace$ do not depend on $\mathbf{Q}.$ We have
\begin{equation}
    \sqrt{\abs{\mathbb{h}_x(\mathbf{Q})}^2+\abs{\mathbb{h}_y(\mathbf{Q})}^2+\abs{\mathbb{h}_z(\mathbf{Q})}^2} \leq \sqrt{S_x^2+S_y^2+S_z^2} = \abs{\mathbf{S}}.
\end{equation}
Putting these together, we have 
$M_2-S_0-\abs{\mathbf{S}} \leq \lambda_-(\mathbf{Q}) \leq \lambda_+(\mathbf{Q})\leq M_2 + S_0+\abs{\mathbf{S}}.$ These bounds inform us that we can enhance the many-body gap by simultaneously optimizing $M_2$ and minimizing $S_0$ and $\abs{\mathbf{S}}.$ The bounds have an intuitive explanation. Since $\hat{\mathcal{H}}_3$ is a pair contact potential, the cost of a pair of electrons being in contact at $\mathbf{R}$ is $\left[w(\mathbf{R})\right]^2,$ with the square coming from the fact that each particle comes with one factor of $w.$ Therefore, the energy gap is proportional to the average value of this cost $\langle w^2\rangle_\mathrm{UC}$ subject to the constraint $\langle w\rangle_\mathrm{UC} = 1.$ Squeezing the electrons into peaks raises the mean of the density's square. Generally, $M_2\ge 1$ \cite{Sarkar2026Similarity, zhang2026agentic, Zhang2026Beyond}, with equality only for a uniform density. Therefore, electron localization is a path towards many-body gap enhancement. 
 
\begin{figure}
    \centering
    \includegraphics[width=1.0\linewidth]{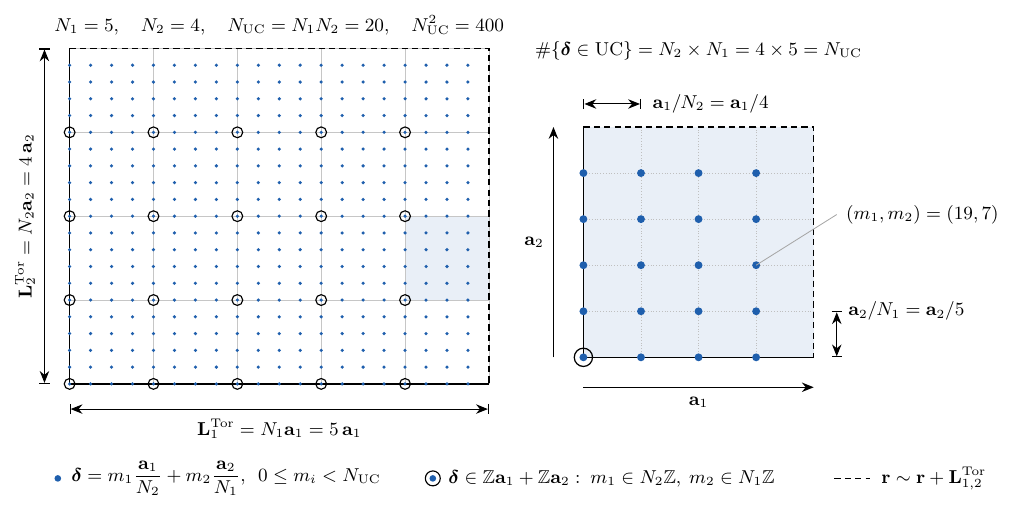}
    \caption{\textbf{Illustration of points sampled by Eq. \eqref{eq: sampled points}.} The lightly shaded unit cell on the left is zoomed in on the right for clarity. Here, we use, as an example, $N_1 = 5$ and $N_2=4.$}
    \label{fig: sampled points}
\end{figure}
 
The upper bound can be tightened significantly. We consider a lattice of $N_\mathrm{UC}^2$  points defined by the following vectors 
\begin{equation}
\label{eq: sampled points}
    \boldsymbol{\delta} = \frac{m_1 \mathbf{L}_1^\mathrm{Tor}+m_2\mathbf{L}_2^\mathrm{Tor}}{N_\mathrm{UC}}, \quad 0 \leq m_i < N_\mathrm{UC}.
\end{equation}
These points are illustrated in Fig. \ref{fig: sampled points}. In each unit cell, $N_\mathrm{UC}$ points are sampled, and there are  $N_\mathrm{UC}$ unit cells. So, there are $N_\mathrm{UC}^2$ points defined by Eq. \eqref{eq: sampled points}. We study the $N_\nu$-body magnetic translation operator $\mathbb{T}_{N_\nu} \left( \boldsymbol{\delta} \right) = \prod_{i=1}^{N_\nu} \mathbb{T}^{(i)}(\boldsymbol{\delta}),$ where $\mathbb{T}^{(i)}(\boldsymbol{\delta})$ is the single-particle magnetic translation operator that acts on the $i^\mathrm{th}$ coordinates \cite{Haldane1985Many, Zak1964Magnetic, Zak1964Magnetic2}. To ensure that $\mathbb{T}_{N_\nu}(\boldsymbol{\delta})$ preserves the boundary conditions of every electron, we demand that $\mathbb{T}(\boldsymbol{\delta})$ commutes with $\mathbb{T}(\mathbf{L})$ for $\mathbf{L} = n_1 \mathbf{L}_1^\mathrm{Tor}+n_2\mathbf{L}_2^\mathrm{Tor} \in \Lambda_\mathrm{Tor}.$ This follows because
\begin{equation}
    \begin{split}
        \mathbb{T}(\mathbf{L})\mathbb{T}(\boldsymbol{\delta}) = \exp \left[\frac{i}{\ell_B^2} \mathbf{e}_z \cdot \left( \mathbf{L} \times \boldsymbol{\delta}\right) \right]\mathbb{T}(\boldsymbol{\delta})\mathbb{T}(\mathbf{L}) = \exp \left[2\pi i \left( n_1m_2-n_2m_1\right) \right]\mathbb{T}(\boldsymbol{\delta})\mathbb{T}(\mathbf{L})  = \mathbb{T}(\boldsymbol{\delta})\mathbb{T}(\mathbf{L}) .
    \end{split}
\end{equation}
In fact, the sampled points are chosen specifically to ensure this boundary-preserving commutation relation. For $\mathbf{L}  = n_1\mathbf{a}_1+n_2\mathbf{a}_2 \in \Lambda,$ we have
$\mathbb{T}(\mathbf{L})\mathbb{T}(\boldsymbol{\delta}) = \exp \left[2\pi i   \left( \frac{n_1}{N_1}m_2-\frac{n_2}{N_2}m_1\right) \right]\mathbb{T}(\boldsymbol{\delta})\mathbb{T}(\mathbf{L}),$ which shows that $\mathbb{T}(\boldsymbol{\delta})$ maps the lowest-level Bloch function at $\mathbf{k}$ to one at $\mathbf{k} + \boldsymbol{\kappa}_{\boldsymbol{\delta}},$ where $\boldsymbol{\kappa}_{\boldsymbol{\delta}} = m_2 \mathbf{b}_1/N_1-m_1\mathbf{b}_2/N_2.$ Therefore, the action of this many-body magnetic translation on Fock space and single-particle wavefunctions is the following:
\begin{equation}
    \begin{split}
        \text{On Fock space: } &\mathbb{T}_{N_\nu}(\boldsymbol{\delta})\hat{\Psi}^\dagger_\mathbf{k}\mathbb{T}^\dagger_{N_\nu}(\boldsymbol{\delta}) = e^{i\theta_{\boldsymbol{\delta}}(\mathbf{k})} \hat{\Psi}^\dagger_{\mathbf{k} +\boldsymbol{\kappa}_{\boldsymbol{\delta}}},\\
        \text{On single-particle wavefunctions: } & \mathbb{T}(\boldsymbol{\delta}) \psi_\mathbf{k}^\mathrm{0LL}(\mathbf{r}) = e^{i\theta_{\boldsymbol{\delta}}(\mathbf{k})}  \psi_{\mathbf{k} +\boldsymbol{\kappa}_{\boldsymbol{\delta}}}^\mathrm{0LL}(\mathbf{r}) = e^{i\alpha_{\boldsymbol{\delta}}(\mathbf{r})} \psi^\mathrm{0LL}_\mathbf{k}(\mathbf{r}+\boldsymbol{\delta}),
    \end{split}
\end{equation}
where $\alpha_{\boldsymbol{\delta}}(\mathbf{r}) = \frac{1}{2\ell_B^2} \mathbf{e}_z \cdot\left( \mathbf{r} \times\boldsymbol{\delta}  \right).$

Now, let us assess how $\mathbb{T}_{N_\nu}(\boldsymbol{\delta})$ acts on the pair operator $\hat{D}(\mathbf{Z}) = A_\mathrm{UC}\left[ \hat{\varphi}(\mathbf{Z)} \partial_Z \hat{\varphi}(\mathbf{Z}) - \partial_Z \hat{\varphi}(\mathbf{Z})\hat{\varphi}(\mathbf{Z)} \right],$ where $\hat{\varphi}(\mathbf{Z)} = \sum_{\mathbf{k} \in \mathrm{BZ}} \psi_{\mathbf{k}}^\mathrm{0LL}(\mathbf{Z}) \hat{\Psi}_\mathbf{k}.$ For a generic one-electron state $\ket{f} = \sum_{\mathbf{k} \in \mathrm{BZ}} f_\mathbf{k} \hat{\Psi}^\dagger_\mathbf{k} \ket{0},$ we have $\bra{0} \hat{\varphi}(\mathbf{Z}) \ket{f} = \sum_{\mathbf{k}\in \mathrm{BZ}} f_\mathbf{k} \psi_\mathbf{k}^{\mathrm{0LL}}(\mathbf{Z}).$ Now, using invariance of the vacuum state under magnetic translation, we have
\begin{equation}
    \begin{split}
        \bra{0} \hat{\varphi}(\mathbf{Z}) \mathbb{T}_{N_\nu}(\boldsymbol{\delta}) \ket{f} &= \sum_{\mathbf{k} \in \mathrm{BZ}} \bra{0} \hat{\varphi}(\mathbf{Z})f_\mathbf{k} \mathbb{T}_{N_\nu}(\boldsymbol{\delta})   \hat{\Psi}^\dagger_\mathbf{k} \ket{0} = \sum_{\mathbf{k} \in \mathrm{BZ}} \bra{0} \hat{\varphi}(\mathbf{Z})f_\mathbf{k} \mathbb{T}_{N_\nu}(\boldsymbol{\delta})   \hat{\Psi}^\dagger_\mathbf{k} \mathbb{T}^\dagger_{N_\nu}(\boldsymbol{\delta})\ket{0} \\
        &=\sum_{\mathbf{k} \in \mathrm{BZ}} e^{i\theta_{\boldsymbol{\delta}}(\mathbf{k})}f_\mathbf{k}\bra{0} \hat{\varphi}(\mathbf{Z})  \hat{\Psi}^\dagger_{\mathbf{k} +\boldsymbol{\kappa}_{\boldsymbol{\delta}}}\ket{0} = \sum_{\mathbf{k} \in \mathrm{BZ}} e^{i\theta_{\boldsymbol{\delta}}(\mathbf{k})}f_\mathbf{k} \psi_{\mathbf{k}+\boldsymbol{\kappa}_{\boldsymbol{\delta}}}^\mathrm{0LL}(\mathbf{Z}) \\
        &=e^{i\alpha_{\boldsymbol{\delta}}(\mathbf{Z})}\sum_{\mathbf{k} \in \mathrm{BZ}} f_\mathbf{k}  \psi^\mathrm{0LL}_\mathbf{k}(\mathbf{Z}+\boldsymbol{\delta}) = e^{i\alpha_{\boldsymbol{\delta}}(\mathbf{Z})}\bra{0} \hat{\varphi}(\mathbf{Z}+\boldsymbol{\delta}) \ket{f} .
    \end{split}
\end{equation}
Since this is true for any state $\ket{f}$ and due to the invariance of the vacuum under translation, we have 
\begin{equation}
    \mathbb{T}^\dagger_{N_\nu}(\boldsymbol{\delta})\hat{\varphi}(\mathbf{Z}) \mathbb{T}_{N_\nu}(\boldsymbol{\delta}) =  e^{i\alpha_{\boldsymbol{\delta}}(\mathbf{Z})}\hat{\varphi}(\mathbf{Z}+\boldsymbol{\delta}).
\end{equation}
Applying this to $\partial_Z\hat{\varphi}(\mathbf{Z}),$ we find
\begin{equation}
     \mathbb{T}^\dagger_{N_\nu}(\boldsymbol{\delta})\partial_Z\hat{\varphi}(\mathbf{Z}) \mathbb{T}_{N_\nu}(\boldsymbol{\delta}) = \partial_Z\left[\mathbb{T}^\dagger_{N_\nu}(\boldsymbol{\delta})\hat{\varphi}(\mathbf{Z}) \mathbb{T}_{N_\nu}(\boldsymbol{\delta})\right] = e^{i\alpha_{\boldsymbol{\delta}}(\mathbf{Z})} \left[\partial_Z \hat{\varphi} (\mathbf{Z}+\boldsymbol{\delta})+i \partial_Z\alpha_{\boldsymbol{\delta}}(\mathbf{Z}) \hat{\varphi}(\mathbf{Z}+\boldsymbol{\delta}) \right].
\end{equation}
Putting all the pieces together, we have 
\begin{equation}
    \mathbb{T}^\dagger_{N_\nu}(\boldsymbol{\delta})\hat{D}(\mathbf{Z}) \mathbb{T}_{N_\nu}(\boldsymbol{\delta}) =  e^{2i\alpha_{\boldsymbol{\delta}}(\mathbf{Z})}\hat{D}(\mathbf{Z}+\boldsymbol{\delta}).
\end{equation}
For the Hamiltonian, the operation of $\mathbb{T}_{N_\nu}$ introduces opposite phases that cancel out: 
\begin{equation}
     \mathbb{T}^\dagger_{N_\nu}(\boldsymbol{\delta})\hat{\mathcal{H}}_3\mathbb{T}_{N_\nu}(\boldsymbol{\delta}) = \frac{1 }{12\pi N_\mathrm{UC}^2 \ell_B^3 }\int_\mathrm{Tor} d^2\mathbf{Z} \left[w(\mathbf{Z})\right]^2  \hat{D}^\dagger(\mathbf{Z}+\boldsymbol{\delta}) \hat{D}(\mathbf{Z}+\boldsymbol{\delta})= \frac{1 }{12\pi N_\mathrm{UC}^2 \ell_B^3 }\int_\mathrm{Tor} d^2\mathbf{Z} \left[w(\mathbf{Z}-\boldsymbol{\delta})\right]^2  \hat{D}^\dagger(\mathbf{Z}) \hat{D}(\mathbf{Z}).\\
\end{equation}
Next, we compute the quantity $N^{-2}_\mathrm{UC} \sum_{\boldsymbol{\delta}}\mathbb{T}^\dagger_{N_\nu}(\boldsymbol{\delta})\hat{\mathcal{H}}_3\mathbb{T}_{N_\nu}(\boldsymbol{\delta})$ by inserting $\left[w(\mathbf{Z}-\boldsymbol{\delta})\right]^2 = \sum_{\mathbf{G} \in \Lambda^*}(w^2)_\mathbf{G} e^{i\mathbf{G} \cdot \mathbf{Z}-i\mathbf{G} \cdot \boldsymbol{\delta}}$ 
\begin{equation}
    \frac{1}{N_\mathrm{UC}^2} \frac{1 }{12\pi N_\mathrm{UC}^2 \ell_B^3 } \sum_{\boldsymbol{\delta}}\int_\mathrm{Tor} d^2\mathbf{Z} \sum_{\mathbf{G} \in \Lambda^*}(w^2)_\mathbf{G} e^{i\mathbf{G} \cdot \mathbf{Z}-i\mathbf{G} \cdot \boldsymbol{\delta}}  \hat{D}^\dagger(\mathbf{Z}) \hat{D}(\mathbf{Z}) = M_2 \hat{\mathcal{H}}_3^\mathrm{0LL}+ \hat{\mathcal{R}}_3,
\end{equation}
where $\hat{\mathcal{R}}_3 = \frac{1 }{12\pi N_\mathrm{UC}^2 \ell_B^3 }  \sum_{\mathbf{G} \neq \mathbf{0} \in \Lambda^*}^{'}(w^2)_\mathbf{G} \int_\mathrm{Tor} d^2\mathbf{Z}e^{i\mathbf{G} \cdot \mathbf{Z}} \hat{D}^\dagger(\mathbf{Z}) \hat{D}(\mathbf{Z})$ contains a restricted sum over $\mathbf{G} \neq \mathbf{0} \in \Lambda^*$ determined by $\sum_{\boldsymbol{\delta}}e^{-i\mathbf{G} \cdot \boldsymbol{\delta}} \neq0.$ Writing $\mathbf{G} = n_1\mathbf{b}_1+n_2\mathbf{b}_2,$ we find
\begin{equation}
    \sum_{\boldsymbol{\delta}}e^{-i\mathbf{G} \cdot \boldsymbol{\delta}} = \left( \sum_{m_1=0}^{N_\mathrm{UC}-1}e^{-2\pi i n_1 m_1/N_2}\right)\left( \sum_{m_2=0}^{N_\mathrm{UC}-1}e^{-2\pi i n_2 m_2/N_1}\right) = N_\mathrm{UC}^2 \delta_{n_1\in N_2\mathbb{Z}}\delta_{n_2\in N_1\mathbb{Z}}.
\end{equation}
Thus, the only nonzero harmonics are those where $n_1 \in N_2\mathbb{Z}$ and $n_2 \in N_1 \mathbb{Z}.$ Writing $\hat{\mathcal{R}}_3 = \sum_{\mathbf{G}\neq \mathbf{0} \in \Lambda^*}^{'} \hat{\mathcal{R}}_\mathbf{G},$ we recast, via Eq. \eqref{eq: Hamiltonian in two-body basis},  each Fourier component in terms of the pair operators defined earlier:
\begin{equation}
\begin{split}
    \hat{\mathcal{R}}_\mathbf{G} &= \frac{(w^2)_\mathbf{G} \exp \left[ - \ell_B^2 \abs{\mathbf{G}}^2/8 \right] }{12\pi N_\mathrm{UC} \ell_B^3 }\sum_{\mathbf{Q}\in \mathrm{BZ}} \sum_{s,s'=1,2} \hat{d}^\dagger_{\mathbf{Q},s'} \left[\mathbb{t}_{\mathbf{Q}}\left(\frac{\mathbf{L_\mathbf{G}}}{2} \right)\right]_{s',s} \hat{d}_{\mathbf{Q},s}.
\end{split}
\end{equation}
This procedure inherits the usual Gaussian blur factor $\exp \left[ - \ell_B^2 \abs{\mathbf{G}}^2/8 \right]$ crucial for the foregoing analysis \cite{Sarkar2026Similarity, Girvin1986Magneto}. For any state $\Phi$, we once again define $\mathbb{g}_{s,s'}(\mathbf{Q})=\bra{\hat{d}_{\mathbf{Q},s'}\Phi}\ket{\hat{d}_{\mathbf{Q},s}\Phi}.$ This matrix is Hermitian and positive semidefinite: for $\mathbf{c} \in \mathbb{C}^2,$ $\mathbf{c}^\dagger \mathbb{g}(\mathbf{Q})\mathbf{c} = \norm{\sum_{s} \bar{c}_s \hat{d}_{\mathbf{Q},s}\Phi}^2\geq 0.$ We have
\begin{equation}
    \begin{split}
        \bra{\Phi} \hat{\mathcal{R}}_\mathbf{G} \ket{\Phi} &= \frac{(w^2)_\mathbf{G} \exp \left[ - \ell_B^2 \abs{\mathbf{G}}^2/8 \right] }{12\pi N_\mathrm{UC} \ell_B^3} \sum_{\mathbf{Q} \in \mathrm{BZ}} \Tr\left[ \mathbb{t}_{\mathbf{Q}}\left(\frac{\mathbf{L_\mathbf{G}}}{2} \right)\mathbb{g}(\mathbf{Q})\right].
    \end{split}
\end{equation}
Because $\mathbb{t}_\mathbf{Q}$ is unitary, $\abs{\bra{\Phi} \hat{\mathcal{R}}_\mathbf{G} \ket{\Phi}} \leq \frac{\abs{(w^2)_\mathbf{G}} \exp \left[ - \ell_B^2 \abs{\mathbf{G}}^2/8 \right] }{12\pi N_\mathrm{UC} \ell_B^3} \sum_{\mathbf{Q} \in \mathrm{BZ}} \Tr\left[\mathbb{g}(\mathbf{Q})\right] = \abs{(w^2)_\mathbf{G}} \exp \left[ - \ell_B^2 \abs{\mathbf{G}}^2/8 \right]  \bra{\Phi} \hat{\mathcal{H}}_3^\mathrm{0LL} \ket{\Phi}.$ Summing over the nonzero harmonics, we have
\begin{equation}
    \abs{\bra{\Phi} \hat{\mathcal{R}}_3\ket{\Phi}} \leq \varepsilon_T \bra{\Phi} \hat{\mathcal{H}}_3^\mathrm{0LL} \ket{\Phi}, \quad \varepsilon_T = \sum_{\mathbf{G}\neq \mathbf{0} \in \Lambda^*}^{'}\abs{(w^2)_\mathbf{G}} \exp \left[ - \ell_B^2 \abs{\mathbf{G}}^2/8 \right].
\end{equation}
The smallest-magnitude $\mathbf{G}$ permissible in the sum is determined by $\min \left(N_1\abs{\mathbf{b}_2}, N_2 \abs{\mathbf{b}_1} \right).$ Therefore, $\varepsilon_T$ becomes exponentially small as $N_1,N_2$ approach the thermodynamic limit, assuming that the Fourier coefficients of $w^2$ do not diverge exponentially fast to compensate for the Gaussian blur factor, which never happens because $\abs{(w^2)_\mathbf{G}} \leq M_2.$  Using these results, we can bound $\Delta_3$ from above much more tightly than before. Let $\Phi$ be the lowest excited state of $\hat{\mathcal{H}}_3^\mathrm{0LL}$: $\Phi \perp \ker \left( \hat{\mathcal{H}}_3\right)$ and $\bra{\Phi}\hat{\mathcal{H}}_3^\mathrm{0LL}\ket{\Phi}= \Delta_3^\mathrm{0LL}.$ 
Every $\boldsymbol{\delta}$-translate of this state $\mathbb{T}_{N_\nu}(\boldsymbol{\delta})\Phi$ is normalized and also perpendicular to the kernel because $\mathbb{T}_{N_\nu}$ commutes with $\hat{\mathcal{H}}_3^\mathrm{0LL}$ and therefore maps the kernel to itself. This also implies that $\mathbb{T}_{N_\nu}(\boldsymbol{\delta})\Phi$ is not in the kernel of $\hat{\mathcal{H}}_3$ if $\Phi$ is not, since the kernel of $\hat{\mathcal{H}}_3$ is the same as the kernel of $\hat{\mathcal{H}}_3^\mathrm{0LL}.$  Using this, we find \cite{Sarkar2026Similarity, zhang2026agentic}
\begin{equation}
    \Delta_3 \leq N^{-2}_\mathrm{UC} \sum_{\boldsymbol{\delta}}\bra{\Phi}\mathbb{T}^\dagger_{N_\nu}(\boldsymbol{\delta})\hat{\mathcal{H}}_3\mathbb{T}_{N_\nu}(\boldsymbol{\delta})\ket{\Phi} = M_2 \Delta_3^\mathrm{0LL} + \bra{\Phi} \hat{\mathcal{R}}_3\ket{\Phi} \leq \left(M_2+\varepsilon_T \right)\Delta_{3}^\mathrm{0LL}.
\end{equation}
The remainder vanishes in the thermodynamic limit. Therefore, we will usually ignore this term and write simply:
\begin{equation}
  \left[ M_2 - S_0-\abs{\mathbf{S}}\right]\Delta_3^\mathrm{0LL} \leq \lambda_\mathrm{min} \Delta_3^\mathrm{0LL}\leq \Delta_3 \leq M_2 \Delta_3^\mathrm{0LL},
\end{equation}
where the upper bound is henceforth understood to contain a finite-size effect that vanishes in the infinite-torus limit.

\section{Design Criteria}

\subsection{General Considerations}
 
In this section, we consider specific models that satisfy the following three conditions simultaneously to maximize the many-body excitation gap, subject to the constraint that $w_{\mathbf{G}=\mathbf{0}}=1$ and $\abs{w_{\mathbf{G}\neq\mathbf{0}}}<1$:
\begin{enumerate}
    \item Large $M_2 = \sum_{\mathbf{G}\in \Lambda^*}\abs{w_\mathbf{G}}^2$. $M_2$ counts every harmonic of the weight $w$ without any Landau-level blur factor. In order to obtain $M_2 \gg 1,$ we must include finite Fourier components at nonzero $\mathbf{G}.$ In general, we need many such $\mathbf{G}$'s. In real space, this implies that $w(\mathbf{r})$ should have significant fluctuations, possibly including density peaks. 
    \item Flat $A_\mathrm{UC}|\mathcal{N}_\mathbf{k}|^{-2}= \sum_{\mathbf{G}\in \Lambda^*} \xi \left(\mathbf{L}_\mathbf{G} \right) w_\mathbf{G} e^{-|\mathbf{G}|^2\ell_B^2/4}e^{i\mathbf{L}_\mathbf{G}\cdot \mathbf{k}}$. Fourier components at large $\abs{\mathbf{G}}$ are suppressed by the one-electron Landau-level blur factor. Therefore, to keep $\abs{\mathcal{N}_\mathbf{k}}$ relatively flat, we want to suppress $w_\mathbf{G}$ for small $\abs{\mathbf{G}}.$
    \item Small $S_0,S_x,S_y,S_z=\sum_{\mathbf{G}\neq \mathbf{0},\mathbf{G}\in \mathrm{class}}\abs{(w^2)_\mathbf{G}} e^{-|\mathbf{G}|^2\ell_B^2/8}$. Here, ``class" denotes the appropriate parity domain for the sum over reciprocal lattice vectors. The Fourier components of $w^2$ are computed using the convolution $(w^2)_\mathbf{G} = \sum_{\mathbf{G}'\in \Lambda^*} w_{\mathbf{G}'}w_{\mathbf{G}-\mathbf{G}'}.$ The Fourier coefficients of the weight squared are damped by the pair Landau level blur factor. Thus, to keep $S_0$ and $\mathbf{S}$ small, we want to suppress the small-$\mathbf{G}$ coefficients of $w^2.$
\end{enumerate}
To satisfy all three requirements simultaneously, we choose the weight and its square to be sharp but to have a
Fourier mode gap \cite{Sarkar2026Similarity}: vanishingly small harmonics of $w$ and of $w^2$ between $\mathbf{G} = \mathbf{0}$ and some  large $\abs{\mathbf{G}_\mathrm{gap}}.$ Choosing the weight to be sharp satisfies Condition 1, demanding that $w$ has a Fourier mode gap satisfies Condition 2, and requiring that $w^2$ has a Fourier mode gap satisfies Condition 3. Notice that we require both $w$ and $w^2$ to have a Fourier mode gap because generally the former does not imply the latter. This is straightforward to illustrate with a one-dimensional example. Consider a periodic function with period one defined by $f(x) = 1+\cos\left(5\times 2\pi  x \right)+\cos\left(6\times 2\pi  x \right).$ This function has no Fourier components $0<G<5\times 2\pi,$ but its square does with $G = 2\pi$ because of the interference between the two cosine terms. One way to ensure that both $w$ and $w^2$ have the same Fourier mode gap is to choose $w(\mathbf{r})$ to satisfy periodicity in a finer lattice $\Lambda' \supset \Lambda.$ Any function of $w$, and in particular $w^2,$ is also invariant under lattice translations of $\Lambda'.$ Then the reciprocal lattice $(\Lambda')^*$ contains only a subset of wavevectors in the reciprocal lattice $\Lambda^*.$ In particular, the first shell of $(\Lambda')^*$ defines the radius of the Fourier mode gap $\mathfrak{r} = \ell_B\abs{\mathbf{G}_\mathrm{gap}}.$ This analysis illustrates the importance of hosting a sublattice structure in real space to satisfy the three aforementioned conditions. One might wonder: if $w(\mathbf{r})$ is invariant under a finer lattice structure, why did we not analyze the problem starting from this finer lattice structure from the beginning? The crucial point is that the Hamiltonian is \textit{not} invariant under $\Lambda'$; it is only invariant under $\Lambda.$

Additionally, we emphasize that flat Berry curvature is \textbf{not} included as a requirement \cite{Wu2012Zoology, Parameswaran2012Fractional, Roy2014Band, Scaffidi2014Exact, jackson2015geometric, Repellin2020Chern, Ledwith2020Fractional, Shi2026Effects, Wang2021Exact, Wang2023Origin, Estienne2023Ideal, Varjas2022Topological}. Although a flat Berry curvature implies a flat $\abs{\mathcal{N}_\mathbf{k}}^2,$ it is not a prerequisite. Indeed, we will show examples where $\abs{\mathcal{N}_\mathbf{k}}^2$ is relatively flat, but their Berry curvature distributions have significant deviations away from the mean. 
 
\begin{figure}
    \centering
    \includegraphics[width=0.9\linewidth]{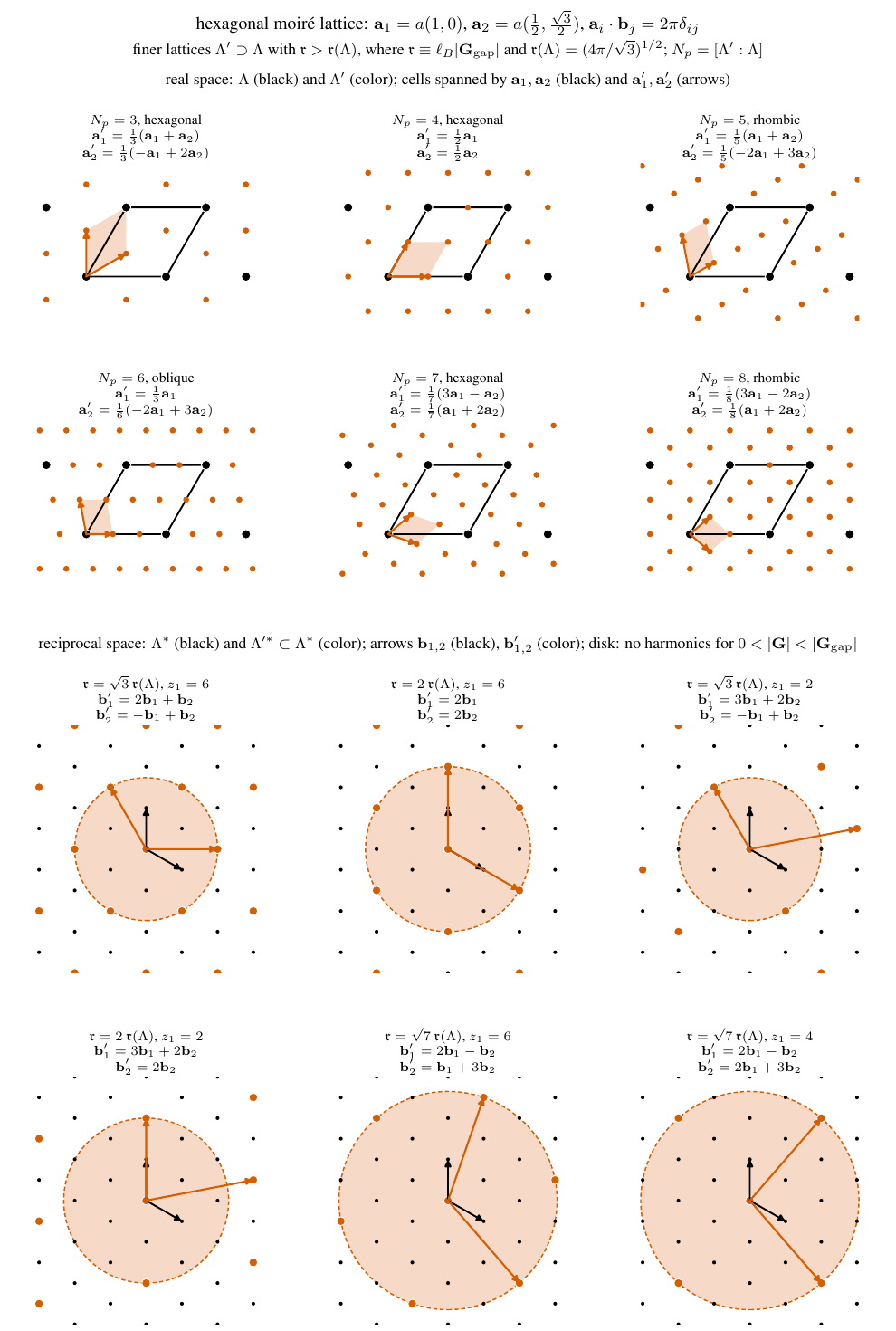}
    \caption{\textbf{Examples of finer lattices $\Lambda'$ for $w(\mathbf{r})$ superimposed on a hexagonal moir\'{e} lattice $\Lambda$.} The top panels are the real-space lattices, while the bottom panels are the reciprocal-space lattices. $z_1$ is the number of reciprocal lattice vectors with magnitude $\abs{\mathbf{G}_\mathrm{gap}}.$  For $\ell_B = 1,$ $\mathfrak{r}(\Lambda) = |\mathbf{b}_1|=\sqrt{4\pi/\sqrt{3}}.$}
    \label{fig: finer_hexagonal}
\end{figure}
 
\begin{figure}
    \centering
    \includegraphics[width=0.9\linewidth]{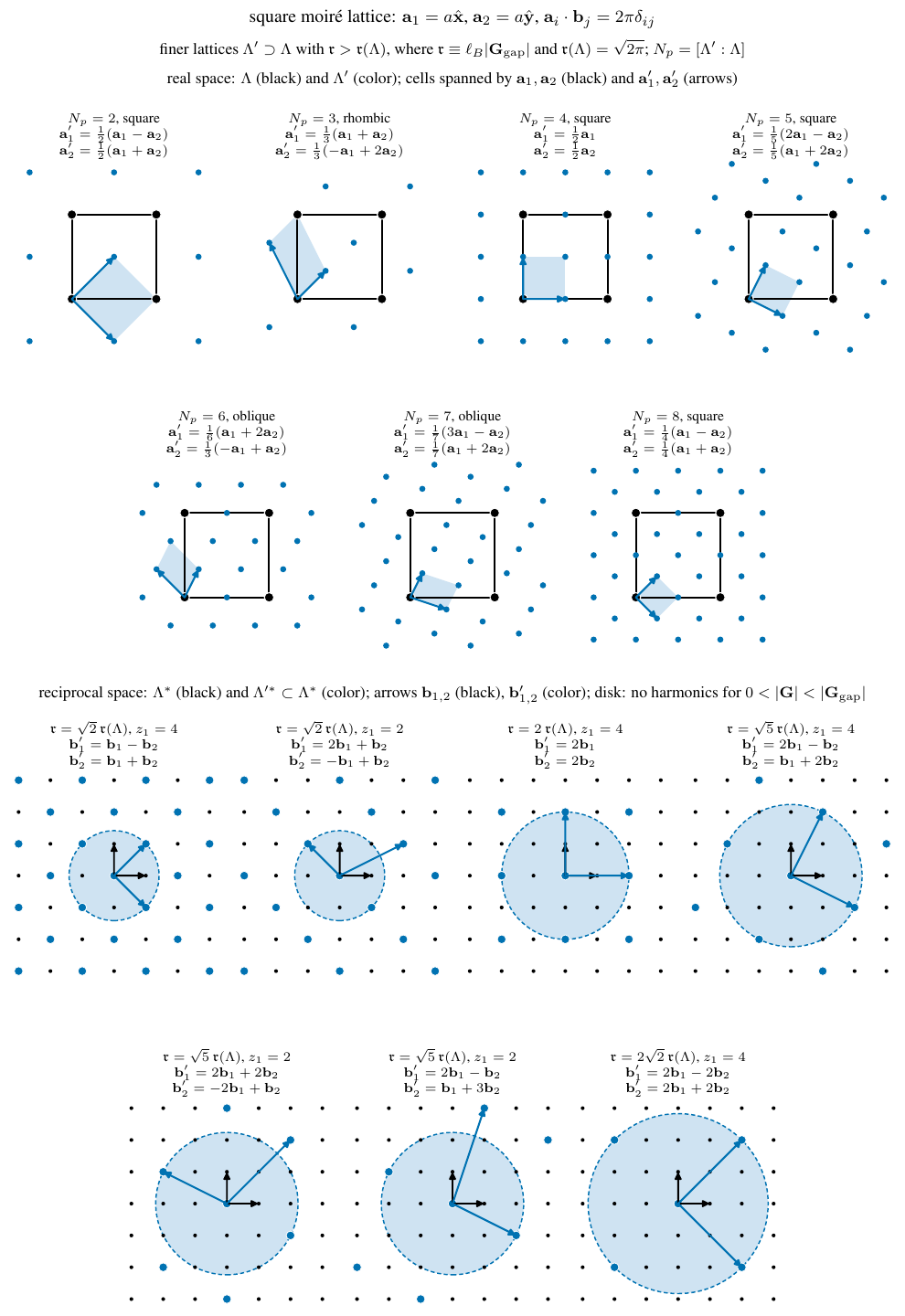}
    \caption{\textbf{Examples of finer lattices $\Lambda'$ for $w(\mathbf{r})$ superimposed on a square moir\'{e} lattice $\Lambda$.} The top panels are the real-space lattices, while the bottom panels are the reciprocal-space lattices. $z_1$ is the number of reciprocal lattice vectors with magnitude $\abs{\mathbf{G}_\mathrm{gap}}.$ For $\ell_B = 1,$ $\mathfrak{r}(\Lambda) = |\mathbf{b}_1|=\sqrt{2\pi}.$}
    \label{fig: finer_square}
\end{figure}
 
\subsection{Gaussian Models and Heat Kernel}
 
The above considerations lead to the following class of models with $N_p$ Gaussian peaks per unit cell \cite{Sarkar2026Similarity}. By translation symmetry, each peak has the same height and width $\ell_B/\sqrt{\gamma}.$ The height is fixed by unit-cell normalization. For a lattice with $N_p$ peaks per unit cell, we place the peaks at $\mathbf{r}_p.$ In Figs. \ref{fig: finer_hexagonal} and \ref{fig: finer_square}, we show a few possible finer lattices $\Lambda'$ superimposed on hexagonal and square moir\'{e} lattices $\Lambda$, respectively. In these figures, the locations of the peaks are colored in the real-space lattices. As an example, for the case of $N_p=3$ on the hexagonal lattice, $\mathbf{r}_1 = \mathbf{0},$ $\mathbf{r}_2 = \frac{1}{3} \left(\mathbf{a}_1+\mathbf{a}_2 \right),$ and $\mathbf{r}_3 = \frac{1}{3} \left( 2 \mathbf{a}_2-\mathbf{a}_1\right),$ where $\mathbf{a}_1 = a\left(1,0\right),$ $\mathbf{a}_2 = a \left( \frac{1}{2}, \frac{\sqrt{3}}{2} \right),$ and $a$ is the lattice constant fixed by $\ell_B.$ In reciprocal space, $\mathbf{b}_1' = 2\mathbf{b}_1+\mathbf{b}_2$ and $\mathbf{b}_2' = -\mathbf{b}_1+\mathbf{b}_2.$ Thus, the Fourier mode gap is $\mathfrak{r} = \ell_B\abs{\mathbf{b}_1'} = \sqrt{3}\,\ell_B\abs{\mathbf{b}_1}.$ Weight functions of the following form satisfy the above conditions:
\begin{equation}
\label{eq: Gaussian}
    w(\mathbf{r}) \simeq \frac{\gamma}{N_p} \sum_{p=1}^{N_p} \sum_{\mathbf{L} \in \Lambda} \exp \left(-\frac{\gamma \abs{\mathbf{r}-\mathbf{L}-\mathbf{r}_p}^2}{2\ell_B^2} \right).
\end{equation}
They are also properly normalized, $\int_\mathrm{UC} w(r) d^2\mathbf{r} = 2\pi \ell_B^2.$ We claim that $b_n$ of the following form approximates Eq. \eqref{eq: Gaussian} \cite{Gottesman2001Encoding, Menicucci2014Fault, Tzitrin2020Progress}:
\begin{equation}
\label{eq: Gaussian b_n}
    \mathcal{B}(\mathbf{r}) = \sum_{n=0}^\infty b_n \overline{\psi^\mathrm{nLL}_\mathbf{0}(\mathbf{r})}, \quad b_n = C e^{-\tau n} \sum_{p=1}^{N_p} e^{i\varphi_p} \psi_\mathbf{0}^\mathrm{nLL}(\mathbf{r}_p),
\end{equation}
where $\varphi_p$ are relative phases between peaks, which we will set $\varphi_p = 0$ because they are not crucial to the physics for the time being. That Eq. \eqref{eq: Gaussian b_n} leads to Eq. \eqref{eq: Gaussian} follows from the observation that $\mathcal{B}(\mathbf{r}) = C\sum_{p=1}^{N_p}e^{i\varphi_p} \left[\sum_{n=0}^\infty  e^{-\tau n} \psi_\mathbf{0}^\mathrm{nLL}(\mathbf{r}_p) \overline{\psi^\mathrm{nLL}_\mathbf{0}(\mathbf{r})}\right]$ is precisely the Landau-problem heat kernel on the torus with $\tau$ playing the role of time \cite{davies1989heat}.

We now prove the claim above. Denoting $\psi_n(\mathbf{r}) = \psi_\mathbf{0}^\mathrm{nLL}(\mathbf{r}),$ we demand that it satisfies 
\begin{equation}
\label{eq: T transformation}
     \mathbb{T}(\mathbf{L})\psi_n(\mathbf{r})= \xi(\mathbf{L}) \psi_n(\mathbf{r}), \quad \mathbf{L} \in \Lambda.
\end{equation} 
In other words, $\psi_n(\mathbf{r})$ are eigenfunctions of the magnetic translation operator for lattice vectors $\mathbf{L}$.  We build $\mathcal{B}(\mathbf{r})$ from the orthogonal projectors $P_n(z,w) = \sum_{m} \varphi_{n,m}(z)\overline{\varphi_{n,m}(w)},$ where $\lbrace \varphi_{n,m}\rbrace$ is an orthonormal basis for the Landau level problem on the plane. We start first with $P_0(z,w)$:
\begin{equation}
    P_0(z,w) = \frac{1}{2\pi\ell_B^2} \exp \left[ \frac{i\mathrm{Im}\left(z\bar{w}\right)}{2\ell_B^2}- \frac{|z-w|^2}{4\ell_B^2} \right].
\end{equation}
The other projectors are obtained by
\begin{equation}
    P_n(z,w) = \frac{1}{n!} \left[\hat{a}^\dagger_z\right]^n\overline{\left[\hat{a}^\dagger_w\right]^n}P_0(z,w), \quad \hat{a}_z^\dagger = \sqrt{2}\ell_B \left(-\partial_z+ \frac{\bar{z}}{4\ell_B^2} \right), \quad \overline{\hat{a}_w^\dagger} = \sqrt{2}\ell_B \left(-\partial_{\bar{w}}+ \frac{w}{4\ell_B^2} \right).
\end{equation}
We consider the ansatz $P_n(z,w) = \frac{1}{2\pi\ell_B^2} \exp \left[ \frac{i\mathrm{Im}\left(z\bar{w}\right)}{2\ell_B^2}- \frac{y}{2} \right]f_n(y),$ where $y = \abs{z-w}^2/2\ell_B^2.$ The action of $\hat{a}^\dagger_z\overline{\hat{a}^\dagger_w}$ on $\exp \left[ \frac{i\mathrm{Im}\left(z\bar{w}\right)}{2\ell_B^2}\right]h(y)$ for some differentiable function $h(y)$ is
\begin{equation}
    \begin{split}
        \hat{a}^\dagger_z \left[ \exp \left[ \frac{i\mathrm{Im}\left(z\bar{w}\right)}{2\ell_B^2} \right]h(y) \right] &= \frac{\bar{z}-\bar{w}}{\sqrt{2}\ell_B} \exp \left[ \frac{i\mathrm{Im}\left(z\bar{w}\right)}{2\ell_B^2} \right] \left(\frac{1}{2}h(y) - \frac{dh(y)}{dy} \right), \\
        \overline{\hat{a}^\dagger_w} \hat{a}^\dagger_z \left[ \exp \left[ \frac{i\mathrm{Im}\left(z\bar{w}\right)}{2\ell_B^2} \right]h(y) \right] &=\exp \left[ \frac{i\mathrm{Im}\left(z\bar{w}\right)}{2\ell_B^2} \right] \left[ \left(1-\frac{y}{2} \right)\left(\frac{1}{2}h(y) - \frac{dh(y)}{dy} \right)+y\left(\frac{1}{2}\frac{dh(y)}{dy} - \frac{d^2h(y)}{dy^2} \right)  \right].
    \end{split}
\end{equation}
Now, using $h(y) = e^{-y/2}f_n(y),$ $\partial_yh = -\frac{1}{2}e^{-y/2}f_n(y)+ e^{-y/2}\partial_yf_n(y), $ and $\partial_y^2h = \frac{1}{4}e^{-y/2}f_n(y)- e^{-y/2}\partial_yf_n(y) + e^{-y/2}\partial_y^2f_n(y), $ we find
\begin{equation}
     \overline{\hat{a}^\dagger_w} \hat{a}^\dagger_z \left[ \exp \left[ \frac{i\mathrm{Im}\left(z\bar{w}\right)}{2\ell_B^2}-\frac{y}{2} \right]h(y) \right] =\exp \left[ \frac{i\mathrm{Im}\left(z\bar{w}\right)}{2\ell_B^2} -\frac{y}{2}\right] \left[ (1-y) f_n(y)+(2y-1) \frac{df_n(y)}{dy}-y\frac{d^2f_n(y)}{dy^2}\right].
\end{equation}
Because $P_{n+1}(z,w) = (n+1)^{-1}\overline{\hat{a}^\dagger_w} \hat{a}^\dagger_zP_{n}(z,w),$ the $f_n(y)$ functions satisfy the recursive differential equation
\begin{equation}
    (n+1)f_{n+1}(y) = (1-y) f_n(y)+(2y-1) \frac{df_n(y)}{dy}-y\frac{d^2f_n(y)}{dy^2}, \quad f_0 = 1.
\end{equation}
Solutions to this equation are Laguerre polynomials. Therefore, we have
\begin{equation}
    P_n(z,w) = \frac{1}{2\pi\ell_B^2} \exp \left[ \frac{i\mathrm{Im}\left(z\bar{w}\right)}{2\ell_B^2}- \frac{\abs{z-w}^2}{4\ell_B^2} \right]L_n\left(\frac{\abs{z-w}^2}{2\ell_B^2} \right),
\end{equation}
where $L_n(x)$ is the Laguerre polynomial of order $n.$ Using this projector, we can build the quantity $\psi_n(\mathbf{r}_p)\overline{\psi_n(\mathbf{r})}.$ We consider the periodization of $P_n(z,w)$:
\begin{equation}
    Q_n(z,w) = \sum_{\mathbf{L}\in \Lambda} \xi \left(\mathbf{L}\right) \exp \left[ -\frac{i\mathrm{Im}\left(\bar{L}z\right)}{2\ell_B^2}\right]P_n(z+L,w).
\end{equation}
The combination $\exp \left[ -\frac{i\mathrm{Im}\left(\bar{L}z\right)}{2\ell_B^2}\right]P_n(z+L,w)$ is exactly the magnetic translation operator acting on the first coordinate of $P_n(z,w)$:
\begin{equation}
    Q_n(z,w) = \sum_{\mathbf{L}\in \Lambda} \xi \left(\mathbf{L}\right) \mathbb{T}_z(\mathbf{L})P_n(z,w),
\end{equation}
where the subscript $z$ on $\mathbb{T}_z(\mathbf{L})$ reminds the readers that the operator acts only on the $z$ coordinate. $Q_n(z,w)$ obeys the following translation property for $\mathbf{L}'\in\Lambda$
\begin{equation}
    \mathbb{T}_z\left(\mathbf{L}' \right)Q_n(z,w) = \sum_{\mathbf{L}\in \Lambda} \xi \left(\mathbf{L}\right) \mathbb{T}_z\left(\mathbf{L}' \right)\mathbb{T}_z(\mathbf{L})P_n(z,w)= \xi \left(\mathbf{L}'\right)\sum_{\mathbf{L}\in \Lambda} \xi \left(\mathbf{L}+\mathbf{L}'\right) \mathbb{T}_z\left(\mathbf{L}' +\mathbf{L}\right)P_n(z,w) = \xi \left(\mathbf{L}'\right)Q_n(z,w),
\end{equation}
where we have used the fact that, with  $\mathbf{L}'=n_1'\mathbf{a}_1+ n_2'\mathbf{a}_2$ and $\mathbf{L}=n_1\mathbf{a}_1+ n_2\mathbf{a}_2,$
\begin{equation}
    \begin{split}
         \mathbb{T}\left(\mathbf{L}'\right)\mathbb{T}\left(\mathbf{L}\right) = (-1)^{n_1'n_2-n_2'n_1}\mathbb{T}\left(\mathbf{L}'+\mathbf{L}\right) = \xi \left(\mathbf{L}'\right)\xi \left(\mathbf{L}\right)\xi \left(\mathbf{L}'+\mathbf{L}\right)\mathbb{T}\left(\mathbf{L}'+\mathbf{L}\right).
    \end{split}
\end{equation}
We have now shown that for every fixed $w$, $Q_n(z,w)$  satisfies Eq. \eqref{eq: T transformation}, and can be written as $Q_n(z,w) = \psi_n(z)g(w).$ Because $P_n$ is Hermitian (as it is an orthogonal projector) and commutes with the magnetic translation operator, $Q_n(z,w)$ is Hermitian as well. This means that $g(w) \propto \overline{\psi_n(w)}.$ Thus, we have $Q_n(z,w) \propto \psi_n(z) \overline{\psi_n(w)}.$ The proportionality constant is obtained by demanding that $\int_\mathrm{UC} Q_n(z,z) d^2z = 1.$ Finally, we find
\begin{equation}
    \psi_n(z)\overline{\psi_n(w)} = \sum_{\mathbf{L}\in \Lambda} \xi \left(\mathbf{L}\right) \exp \left[ -\frac{i\mathrm{Im}\left(\bar{L}z\right)}{2\ell_B^2}\right]P_n(z+L,w).
\end{equation}
Using this, we define the heat kernel
\begin{equation}
\label{eq: heat kernel}
   \begin{split}
        \mathcal{K}_\tau(z,w) &= \sum_{n=0}^\infty e^{-n\tau} \psi_n(z)\overline{\psi_n(w)} =  \sum_{\mathbf{L}\in \Lambda} \xi \left(\mathbf{L}\right) \exp \left[ -\frac{i\mathrm{Im}\left(\bar{L}z\right)}{2\ell_B^2}\right]\left(\sum_{n=0}^\infty e^{-n\tau}P_n(z+L,w)\right) \\
        &=  \frac{1}{2\pi\ell_B^2}\sum_{\mathbf{L}\in \Lambda} \xi \left(\mathbf{L}\right) \exp \left[ -\frac{i\mathrm{Im}\left(\bar{L}z\right)}{2\ell_B^2}\right] \exp \left[ \frac{i\mathrm{Im}\left(z\bar{w}\right)}{2\ell_B^2}+\frac{i\mathrm{Im}\left(L\bar{w}\right)}{2\ell_B^2}- \frac{\abs{z+L-w}^2}{4\ell_B^2} \right]\left(\sum_{n=0}^\infty e^{-n\tau}L_n\left(\frac{\abs{z+L-w}^2}{2\ell_B^2} \right)\right)\\
        &=  \frac{\gamma+1}{4\pi\ell_B^2}\sum_{\mathbf{L}\in \Lambda} \xi \left(\mathbf{L}\right) \exp \left[ -\frac{i\mathrm{Im}\left(\bar{L}z\right)}{2\ell_B^2}+ \frac{i\mathrm{Im}\left((z+L)\bar{w}\right)}{2\ell_B^2}- \frac{\gamma\abs{z+L-w}^2}{4\ell_B^2} \right],
   \end{split}
\end{equation}
where $\gamma = \coth(\tau/2)$ and the order exchange of the sums above is allowed because the sums are absolutely convergent. Eq. \eqref{eq: heat kernel} already contains the crucial factor of $e^{- \gamma\abs{z+L-w}^2/4\ell_B^2}$ needed to realize the weight function in Eq. \eqref{eq: Gaussian}. The factor of $4$ in the denominator becomes a factor of $2$ when $\mathcal{K}$ is squared in the definition of $w$. Explicitly, we have
\begin{equation}
    \mathcal{B}(\mathbf{r}) = C\sum_{p=1}^{N_p}e^{i\varphi_p} \mathcal{K}_\tau(z_p,z),
\end{equation}
where $C$ is fixed by normalization
\begin{equation}
\begin{split}
    1=\int_\mathrm{UC} \abs{\mathcal{B}(\mathbf{r})}^2d^2\mathbf{r} &= C^2 \sum_{p,p'=1}^{N_p} e^{i\varphi_p-i\varphi_{p'}} \int_\mathrm{UC} \mathcal{K}_\tau(z_p,z)\overline{\mathcal{K}_\tau(z_{p'},z)} d^2\mathbf{r} \\
    &= C^2 \sum_{p,p'=1}^{N_p} e^{i\varphi_p-i\varphi_{p'}} \left[\sum_{n,m=0}^\infty e^{-(n+m)\tau} \psi_n(z_p)\overline{\psi_m(z_{p'})}\int_\mathrm{UC} \overline{\psi_n(z)}  \psi_m(z) d^2\mathbf{r} \right] \\
    &= C^2 \sum_{p,p'=1}^{N_p} e^{i\varphi_p-i\varphi_{p'}} \mathcal{K}_{2\tau}(z_p,z_{p'}) = C^2 \mathcal{I}(2\tau).
\end{split}
\end{equation}
This yields $C^{-2} = \mathcal{I}(2\tau),$ where
\begin{equation}
    \mathcal{I}(\tau) = \sum_{p,p'=1}^{N_p} e^{i\varphi_p-i\varphi_{p'}} \mathcal{K}_{\tau}(z_p,z_{p'}) = \sum_{n=0}^\infty e^{-\tau n} \abs{\sum_{p=1}^{N_p} e^{i\varphi_p} \psi_{n}(\mathbf{r}_p)}^2.
\end{equation}
The average $\langle n\rangle$ is given by $\langle n \rangle = - \frac{1}{2}\partial_\tau \mathcal{I}(2\tau)/\mathcal{I}(2\tau).$

The weight function $w(\mathbf{r}) = A_\mathrm{UC}\abs{\mathcal{B}(\mathbf{r})}^2$ contains both the Gaussian peaks and their interference. In the limit where the peaks are well-separated, the interference terms are exponentially suppressed. The peak centers are located at $\mathbf{r}_p+\mathbf{L},$ where $\mathbf{L}\in \Lambda.$ For two centers, we have cross terms of the form $\mathcal{K}_\tau(z_p,z)\overline{\mathcal{K}_\tau(z_{p'},z)}$. These cross terms contain
\begin{equation}
    \exp \left[-\frac{\gamma}{4\ell_B^2}\left( \abs{\mathbf{r}-\mathbf{r}_p-\mathbf{L}}^2+\abs{\mathbf{r}-\mathbf{r}_{p'}-\mathbf{L}'}^2\right)\right] = \exp \left[-\frac{\gamma}{4\ell_B^2}\left(2 \abs{\mathbf{r}- \frac{\mathbf{r}_p+\mathbf{L}+\mathbf{r}_{p'}+\mathbf{L}'}{2}}^2+\frac{1}{2}\abs{\mathbf{r}_p+\mathbf{L}-\mathbf{r}_{p'}-\mathbf{L}'}^2\right)\right].
\end{equation}
Let $d_\mathrm{min}$ be the minimal distance between two peaks, both intercell and intracell. Therefore, the cross terms must decay at least as $\exp\left(-\gamma d_\mathrm{min}^2/8\ell_B^2\right).$ In the limit that $\gamma d_\mathrm{min}^2/8\ell_B^2\gg1,$ these cross terms can be neglected. In this limit, $\mathcal{I}(\tau) \simeq N_p \frac{\gamma+1}{4\pi\ell_B^2},$ $C^{-2} = \mathcal{I}(2\tau) = \frac{N_p}{4\pi\ell_B^2} \frac{(\gamma+1)^2}{2\gamma},$ $\langle n \rangle = (\gamma-1)^2/4\gamma,$
\begin{equation}
    w(\mathbf{r}) = A_\mathrm{UC} \abs{\mathcal{B}(\mathbf{r})}^2 \simeq 2\pi \ell_B^2 C^2\left(\frac{\gamma+1}{4\pi\ell_B^2}\right)^2\sum_{p=1}^{N_p}\sum_{\mathbf{L}\in \Lambda} \exp \left[ - \frac{\gamma\abs{z_p+L-z}^2}{2\ell_B^2} \right] = \frac{\gamma}{N_p}\sum_{p=1}^{N_p}\sum_{\mathbf{L}\in \Lambda} \exp \left[ - \frac{\gamma\abs{z_p+L-z}^2}{2\ell_B^2} \right],
\end{equation}
which is exactly Eq. \eqref{eq: Gaussian}. This exercise shows that the exact heat-kernel model $b_n = C e^{-\tau n} \sum_{p=1}^{N_p} e^{i\varphi_p} \psi_\mathbf{0}^\mathrm{nLL}(\mathbf{r}_p)$ reproduces the Gaussian peaks in $w(\mathbf{r})$ claimed.

\subsection{Properties of Gaussian Model}
 
The Gaussian model is especially useful because we can derive many of its properties analytically. In most of the analysis in this section, we assume that the interference terms can be safely neglected. To start, we calculate the Fourier coefficients of $w(\mathbf{r})$:
\begin{equation}
\begin{split}
     w_\mathbf{G} &\simeq \frac{\gamma}{A_\mathrm{UC}N_p} \sum_{p=1}^{N_p} \sum_{\mathbf{L} \in \Lambda} \int_{\mathrm{UC}}d^2 \mathbf{r} e^{-i\mathbf{G} \cdot \mathbf{r}} \exp \left[-\frac{\gamma\abs{\mathbf{r}-\mathbf{r}_p-\mathbf{L}}^2}{2\ell_B^2}  \right] \\
     &= \frac{\gamma}{A_\mathrm{UC}N_p} \sum_{p=1}^{N_p} e^{-i\mathbf{G} \cdot \mathbf{r}_p} \int_{\mathbb{R}^2}d^2 \mathbf{r} e^{-i\mathbf{G} \cdot \mathbf{r}} \exp \left[-\frac{\gamma\abs{\mathbf{r}}^2}{2\ell_B^2}  \right] = \left[\frac{1}{N_p} \sum_{p=1}^{N_p} e^{-i\mathbf{G}\cdot \mathbf{r}_p} \right]\exp \left[-\frac{\ell_B^2\abs{\mathbf{G}}^2}{2\gamma} \right] = F_\mathbf{G}\exp \left[-\frac{\ell_B^2\abs{\mathbf{G}}^2}{2\gamma} \right],
\end{split}
\end{equation}
where $F_\mathbf{G} = \frac{1}{N_p} \sum_{p=1}^{N_p} e^{-i\mathbf{G}\cdot \mathbf{r}_p}$ has magnitude at most one and $w_\mathbf{G}$ decays as a Gaussian in $|\mathbf{G}|.$ The Fourier coefficients of $\left[w(\mathbf{r})\right]^2$ can be approximated by keeping only the diagonal terms
\begin{equation}
\begin{split}
     (w^2)_\mathbf{G} &\simeq \frac{\gamma^2}{A_\mathrm{UC}N_p^2} \sum_{p=1}^{N_p} \sum_{\mathbf{L} \in \Lambda} \int_{\mathrm{UC}}d^2 \mathbf{r} e^{-i\mathbf{G} \cdot \mathbf{r}} \exp \left[-\frac{\gamma\abs{\mathbf{r}-\mathbf{r}_p-\mathbf{L}}^2}{\ell_B^2}  \right] = \frac{\gamma}{2N_p} F_\mathbf{G}\exp \left[-\frac{\ell_B^2\abs{\mathbf{G}}^2}{4\gamma} \right] .
\end{split}
\end{equation}
From this, we can immediately read off $M_2$ from the zeroth Fourier component of $w^2$
\begin{equation}
    M_2 = \frac{\gamma}{2N_p}.
\end{equation}
To increase $M_2,$ we sharpen the peaks, increasing $\gamma.$ If we add more peaks, increasing $N_p$, $M_2$ decreases.

\begin{table*}[t]
\caption{\label{tab:finer_hexagonal}Finer lattices $\Lambda'\supset\Lambda$ of the hexagonal moir\'e lattice $\Lambda$, $\mathbf a_1=a(1,0)$, $\mathbf a_2=a(\frac{1}{2},\frac{\sqrt{3}}{2})$, with $\mathbf a_i\cdot\mathbf b_j=2\pi\delta_{ij}$.  The lattice constant $a$ is chosen so that the unit cell area is $2\pi\ell_B^2.$ $N_p=[\Lambda':\Lambda]$ is the number of peaks per unit cell of $\Lambda$, and Name gives the Bravais type of $\Lambda'$. The primitive vectors $\mathbf a'_{1,2}$ of $\Lambda'$ and the reciprocal vectors $\mathbf b'_{1,2}$ satisfy $\mathbf a'_i\cdot\mathbf b'_j=2\pi\delta_{ij}$, so that $\Lambda'^*\subset\Lambda^*$. The peaks sit at the points of $\Lambda'$ in one unit cell of $\Lambda$, $\mathbf s=f_1\mathbf a_1+f_2\mathbf a_2$ with $0\le f_1,f_2<1$.  The lattices are illustrated in Fig. \ref{fig: finer_hexagonal}.}
\vspace{4pt}
\centering
\renewcommand{\arraystretch}{1.25}
\begin{tabular}{clclll}
\hline\hline
Identification & Name & $N_p$ & Lattice vectors & Reciprocal lattice vectors & Peak positions $(f_1,f_2)$ \\
\hline
\texttt{triangular1} & hexagonal & 3 & $\mathbf a'_1=\frac{1}{3}(\mathbf a_1+\mathbf a_2)$ & $\mathbf b'_1=2\mathbf b_1+\mathbf b_2$ & $(0,0)$, $(\frac{1}{3},\frac{1}{3})$, $(\frac{2}{3},\frac{2}{3})$ \\
 & & & $\mathbf a'_2=\frac{1}{3}(-\mathbf a_1+2\mathbf a_2)$ & $\mathbf b'_2=-\mathbf b_1+\mathbf b_2$ &  \\[3pt]
\texttt{triangular2} & hexagonal & 4 & $\mathbf a'_1=\frac{1}{2}\mathbf a_1$ & $\mathbf b'_1=2\mathbf b_1$ & $(0,0)$, $(0,\frac{1}{2})$, $(\frac{1}{2},0)$, $(\frac{1}{2},\frac{1}{2})$ \\
 & & & $\mathbf a'_2=\frac{1}{2}\mathbf a_2$ & $\mathbf b'_2=2\mathbf b_2$ &  \\[3pt]
\texttt{triangular3} & rhombic & 5 & $\mathbf a'_1=\frac{1}{5}(\mathbf a_1+\mathbf a_2)$ & $\mathbf b'_1=3\mathbf b_1+2\mathbf b_2$ & $(0,0)$, $(\frac{1}{5},\frac{1}{5})$, $(\frac{2}{5},\frac{2}{5})$, \\
 & & & $\mathbf a'_2=\frac{1}{5}(-2\mathbf a_1+3\mathbf a_2)$ & $\mathbf b'_2=-\mathbf b_1+\mathbf b_2$ & $(\frac{3}{5},\frac{3}{5})$, $(\frac{4}{5},\frac{4}{5})$ \\[3pt]
\texttt{triangular4} & oblique & 6 & $\mathbf a'_1=\frac{1}{3}\mathbf a_1$ & $\mathbf b'_1=3\mathbf b_1+2\mathbf b_2$ & $(0,0)$, $(0,\frac{1}{2})$, $(\frac{1}{3},0)$, \\
 & & & $\mathbf a'_2=\frac{1}{6}(-2\mathbf a_1+3\mathbf a_2)$ & $\mathbf b'_2=2\mathbf b_2$ & $(\frac{1}{3},\frac{1}{2})$, $(\frac{2}{3},0)$, $(\frac{2}{3},\frac{1}{2})$ \\[3pt]
\texttt{triangular5} & hexagonal & 7 & $\mathbf a'_1=\frac{1}{7}(3\mathbf a_1-\mathbf a_2)$ & $\mathbf b'_1=2\mathbf b_1-\mathbf b_2$ & $(0,0)$, $(\frac{1}{7},\frac{2}{7})$, $(\frac{2}{7},\frac{4}{7})$, $(\frac{3}{7},\frac{6}{7})$, \\
 & & & $\mathbf a'_2=\frac{1}{7}(\mathbf a_1+2\mathbf a_2)$ & $\mathbf b'_2=\mathbf b_1+3\mathbf b_2$ & $(\frac{4}{7},\frac{1}{7})$, $(\frac{5}{7},\frac{3}{7})$, $(\frac{6}{7},\frac{5}{7})$ \\[3pt]
\texttt{triangular6} & rhombic & 8 & $\mathbf a'_1=\frac{1}{8}(3\mathbf a_1-2\mathbf a_2)$ & $\mathbf b'_1=2\mathbf b_1-\mathbf b_2$ & $(0,0)$, $(\frac{1}{8},\frac{1}{4})$, $(\frac{1}{4},\frac{1}{2})$, $(\frac{3}{8},\frac{3}{4})$, \\
 & & & $\mathbf a'_2=\frac{1}{8}(\mathbf a_1+2\mathbf a_2)$ & $\mathbf b'_2=2\mathbf b_1+3\mathbf b_2$ & $(\frac{1}{2},0)$, $(\frac{5}{8},\frac{1}{4})$, $(\frac{3}{4},\frac{1}{2})$, $(\frac{7}{8},\frac{3}{4})$ \\
\hline\hline
\end{tabular}
\end{table*}
 
\begin{table*}[t]
\caption{\label{tab:finer_square}Finer lattices $\Lambda'\supset\Lambda$ of the square moir\'e lattice $\Lambda$, $\mathbf a_1=a\hat{\mathbf x}$, $\mathbf a_2=a\hat{\mathbf y}$, with $\mathbf a_i\cdot\mathbf b_j=2\pi\delta_{ij}$. The lattice constant $a$ is chosen so that the unit cell area is $2\pi\ell_B^2.$ $N_p=[\Lambda':\Lambda]$ is the number of peaks per unit cell of $\Lambda$, and Name gives the Bravais type of $\Lambda'$. The primitive vectors $\mathbf a'_{1,2}$ of $\Lambda'$ and the reciprocal vectors $\mathbf b'_{1,2}$ satisfy $\mathbf a'_i\cdot\mathbf b'_j=2\pi\delta_{ij}$, so that $\Lambda'^*\subset\Lambda^*$. The peaks sit at the points of $\Lambda'$ in one unit cell of $\Lambda$, $\mathbf s=f_1\mathbf a_1+f_2\mathbf a_2$ with $0\le f_1,f_2<1$. The lattices are illustrated in Fig. \ref{fig: finer_square}.}
\vspace{4pt}
\centering
\renewcommand{\arraystretch}{1.25}
\begin{tabular}{clclll}
\hline\hline
Identification & Name & $N_p$ & Lattice vectors & Reciprocal lattice vectors & Peak positions $(f_1,f_2)$ \\
\hline
\texttt{square1} & square & 2 & $\mathbf a'_1=\frac{1}{2}(\mathbf a_1-\mathbf a_2)$ & $\mathbf b'_1=\mathbf b_1-\mathbf b_2$ & $(0,0)$, $(\frac{1}{2},\frac{1}{2})$ \\
 & & & $\mathbf a'_2=\frac{1}{2}(\mathbf a_1+\mathbf a_2)$ & $\mathbf b'_2=\mathbf b_1+\mathbf b_2$ &  \\[3pt]
\texttt{square2} & rhombic & 3 & $\mathbf a'_1=\frac{1}{3}(\mathbf a_1+\mathbf a_2)$ & $\mathbf b'_1=2\mathbf b_1+\mathbf b_2$ & $(0,0)$, $(\frac{1}{3},\frac{1}{3})$, $(\frac{2}{3},\frac{2}{3})$ \\
 & & & $\mathbf a'_2=\frac{1}{3}(-\mathbf a_1+2\mathbf a_2)$ & $\mathbf b'_2=-\mathbf b_1+\mathbf b_2$ &  \\[3pt]
\texttt{square3} & square & 4 & $\mathbf a'_1=\frac{1}{2}\mathbf a_1$ & $\mathbf b'_1=2\mathbf b_1$ & $(0,0)$, $(0,\frac{1}{2})$, $(\frac{1}{2},0)$, $(\frac{1}{2},\frac{1}{2})$ \\
 & & & $\mathbf a'_2=\frac{1}{2}\mathbf a_2$ & $\mathbf b'_2=2\mathbf b_2$ &  \\[3pt]
\texttt{square4} & square & 5 & $\mathbf a'_1=\frac{1}{5}(2\mathbf a_1-\mathbf a_2)$ & $\mathbf b'_1=2\mathbf b_1-\mathbf b_2$ & $(0,0)$, $(\frac{1}{5},\frac{2}{5})$, $(\frac{2}{5},\frac{4}{5})$, \\
 & & & $\mathbf a'_2=\frac{1}{5}(\mathbf a_1+2\mathbf a_2)$ & $\mathbf b'_2=\mathbf b_1+2\mathbf b_2$ & $(\frac{3}{5},\frac{1}{5})$, $(\frac{4}{5},\frac{3}{5})$ \\[3pt]
\texttt{square5} & oblique & 6 & $\mathbf a'_1=\frac{1}{6}(\mathbf a_1+2\mathbf a_2)$ & $\mathbf b'_1=2\mathbf b_1+2\mathbf b_2$ & $(0,0)$, $(\frac{1}{6},\frac{1}{3})$, $(\frac{1}{3},\frac{2}{3})$, \\
 & & & $\mathbf a'_2=\frac{1}{3}(-\mathbf a_1+\mathbf a_2)$ & $\mathbf b'_2=-2\mathbf b_1+\mathbf b_2$ & $(\frac{1}{2},0)$, $(\frac{2}{3},\frac{1}{3})$, $(\frac{5}{6},\frac{2}{3})$ \\[3pt]
\texttt{square6} & oblique & 7 & $\mathbf a'_1=\frac{1}{7}(3\mathbf a_1-\mathbf a_2)$ & $\mathbf b'_1=2\mathbf b_1-\mathbf b_2$ & $(0,0)$, $(\frac{1}{7},\frac{2}{7})$, $(\frac{2}{7},\frac{4}{7})$, $(\frac{3}{7},\frac{6}{7})$, \\
 & & & $\mathbf a'_2=\frac{1}{7}(\mathbf a_1+2\mathbf a_2)$ & $\mathbf b'_2=\mathbf b_1+3\mathbf b_2$ & $(\frac{4}{7},\frac{1}{7})$, $(\frac{5}{7},\frac{3}{7})$, $(\frac{6}{7},\frac{5}{7})$ \\[3pt]
\texttt{square7} & square & 8 & $\mathbf a'_1=\frac{1}{4}(\mathbf a_1-\mathbf a_2)$ & $\mathbf b'_1=2\mathbf b_1-2\mathbf b_2$ & $(0,0)$, $(0,\frac{1}{2})$, $(\frac{1}{4},\frac{1}{4})$, $(\frac{1}{4},\frac{3}{4})$, \\
 & & & $\mathbf a'_2=\frac{1}{4}(\mathbf a_1+\mathbf a_2)$ & $\mathbf b'_2=2\mathbf b_1+2\mathbf b_2$ & $(\frac{1}{2},0)$, $(\frac{1}{2},\frac{1}{2})$, $(\frac{3}{4},\frac{1}{4})$, $(\frac{3}{4},\frac{3}{4})$ \\
\hline\hline
\end{tabular}
\end{table*}

Next, we assess the flatness of $\abs{\mathcal{N}_\mathbf{k}}^2.$ We define a dimensionless normalization constant $n_\mathbf{k} = \abs{\mathcal{N}_\mathbf{k}}/\sqrt{A_\mathrm{UC}}.$ Recalling that $n_\mathbf{k}^{-2} = \sum_{\mathbf{G}\in \Lambda^*} \xi \left(\mathbf{L}_\mathbf{G} \right) w_\mathbf{G} e^{-|\mathbf{G}|^2\ell_B^2/4}e^{i\mathbf{L}_\mathbf{G}\cdot \mathbf{k}} = 1+\sum_{\mathbf{G}\neq \mathbf{0}} \xi \left(\mathbf{L}_\mathbf{G} \right) w_\mathbf{G} e^{-|\mathbf{G}|^2\ell_B^2/4}e^{i\mathbf{L}_\mathbf{G}\cdot \mathbf{k}},$ we find
\begin{equation}
\label{eq: bounds on n_k}
    \abs{n_\mathbf{k}^{-2}-1} \leq \sum_{\mathbf{G}\neq \mathbf{0}} \abs{ w_\mathbf{G} } e^{-|\mathbf{G}|^2\ell_B^2/4} = \delta_N \rightarrow \frac{1}{\sqrt{1+\delta_N}} \leq n_\mathbf{k} \leq \frac{1}{\sqrt{1-\delta_N}}.
\end{equation}
The quantity $\delta_N$ is
\begin{equation}
    \delta_N = \sum_{\mathbf{G}\neq \mathbf{0}} \abs{ F_\mathbf{G} } \exp \left[-\ell_B^2\abs{\mathbf{G}}^2\frac{2+\gamma}{4\gamma} \right],
\end{equation}
which depends on the distribution of $\mathbf{r}_p$ through $F_\mathbf{G}.$ For example, we can choose the peak centers at 
\begin{equation}
    \mathbf{r}_p = \frac{n_1}{N_1'}\mathbf{a}_1+\frac{n_2}{N_2'}\mathbf{a}_2,
\end{equation}
where $n_i = 0,\dots,N_i'-1$ and $N_p = N_1'N_2'.$ Then, 
\begin{equation}
    F_{\mathbf{G}=m_1\mathbf{b}_1+m_2\mathbf{b}_2} = \left[\frac{1}{N_1'} \sum_{n_1=0}^{N_1'-1} e^{-2\pi i n_1 m_1/N_1'}\right]\left[\frac{1}{N_2'} \sum_{n_2=0}^{N_2'-1} e^{-2\pi i n_2 m_2/N_2'}\right] = \begin{cases}
1, & N_1'|m_1 \text{ and } N_2'|m_2,\\
0, & \text{otherwise}.
\end{cases}
\end{equation}
In this case, most of the contributions to $\delta_N$ are simply zero because $F_\mathbf{G}$ vanishes there.  This illustrates that $\delta_N$ depends on the precise distribution of the Gaussian centers. Indeed, this is the point of using a finer lattice to suppress the first stars of vectors in $F_\mathbf{G}.$ Next, we consider the Berry curvature, given by the equation:
\begin{equation}
    \frac{\Omega(\mathbf{k})}{\Omega_\mathrm{0LL}} = 1  + \frac{1}{2\ell_B^2} \nabla^2_\mathbf{k} \ln n_\mathbf{k}^{-2} = 1  + \frac{1}{2\ell_B^2} \left[ \frac{\nabla_\mathbf{k}^2 (n_\mathbf{k}^{-2})}{n_\mathbf{k}^{-2}}- \frac{\abs{\nabla_\mathbf{k}n_\mathbf{k}^{-2}}^2}{n_\mathbf{k}^{-4}}  \right].
\end{equation}
To bound the Berry curvature fluctuation, we use the following inequalities
\begin{equation}
\begin{split}
    \abs{\nabla_\mathbf{k}^2 (n_\mathbf{k}^{-2})} &\leq \ell_B^2\sum_{\mathbf{G}\neq \mathbf{0}} \ell_B^2\abs{\mathbf{G}}^2\abs{w_\mathbf{G}} e^{-\abs{\mathbf{G}}^2\ell_B^2/4} \\
    \abs{\nabla_\mathbf{k}n_\mathbf{k}^{-2}} &\leq  \ell_B\sum_{\mathbf{G}\neq \mathbf{0}} \ell_B\abs{\mathbf{G}}\abs{w_\mathbf{G}} e^{-\abs{\mathbf{G}}^2\ell_B^2/4}
\end{split}
\end{equation}
 to find
 \begin{equation}
 \label{eq: bounds on omega}
     \abs{\frac{\Omega(\mathbf{k})}{\Omega_\mathrm{0LL}}-1} \leq \frac{\delta_\Omega}{1-\delta_N}+ \frac{\eta^2}{2(1-\delta_N)^2}, \quad \delta_\Omega = \frac{1}{2}\sum_{\mathbf{G}\neq \mathbf{0}} \ell_B^2\abs{\mathbf{G}}^2\abs{w_\mathbf{G}} e^{-\abs{\mathbf{G}}^2\ell_B^2/4}, \quad \eta = \sum_{\mathbf{G}\neq \mathbf{0}} \ell_B\abs{\mathbf{G}}\abs{w_\mathbf{G}} e^{-\abs{\mathbf{G}}^2\ell_B^2/4}.
 \end{equation}
Again, similar to $n_\mathbf{k},$ $\Omega(\mathbf{k})$ also depends on the distribution of the peak centers through $F_\mathbf{G}.$

Next, we consider the behavior of $\lambda_\mathrm{min}$ in the Gaussian model. Recall that
\begin{equation}
\label{eq: H Gaussian}
    \mathbb{H}(\mathbf{Q}) = \sum_{\mathbf{G}\in \Lambda^*} \left(w^2 \right)_\mathbf{G} \exp \left[-\frac{|\mathbf{L}_\mathbf{G}|^2}{8\ell_B^2}\right] \mathbb{t}_{\mathbf{Q}}\left(\frac{\mathbf{L_\mathbf{G}}}{2} \right) \simeq \frac{\gamma}{2N_p} \sum_{\mathbf{G}\in \Lambda^*} F_\mathbf{G}\exp \left[-\frac{\ell_B^2\abs{\mathbf{G}}^2}{8} \left( 1+\frac{2}{\gamma}\right) \right] \mathbb{t}_{\mathbf{Q}}\left(\frac{\mathbf{L_\mathbf{G}}}{2} \right).
\end{equation}
If we assume that $F_\mathbf{G}$ is nonzero only on the reciprocal space of $\Lambda',$ then the sum can be restricted to $(\Lambda')^*.$ In this case, we can write
\begin{equation}
    \mathbb{H}(\mathbf{Q})  \simeq \frac{\gamma}{2N_p} \sum_{\mathbf{G}\in (\Lambda')^*} e^{-i\mathbf{G}\cdot \mathbf{r}_0}\exp \left[-\frac{\ell_B^2\abs{\mathbf{G}}^2}{8} \left( 1+\frac{2}{\gamma}\right) \right] \mathbb{t}_{\mathbf{Q}}\left(\frac{\mathbf{L_\mathbf{G}}}{2} \right),
\end{equation}
where $F_\mathbf{G} = e^{-i\mathbf{G}\cdot \mathbf{r}_0}$ for $\mathbf{G} \in (\Lambda')^*$ and $F_\mathbf{G}= 0$ for $\mathbf{G} \notin (\Lambda')^*.$ Because of the Gaussian suppression factor, the leading order terms are those with $\ell_B\abs{\mathbf{G}} \leq \mathfrak{r}.$ Therefore, we have
\begin{equation}
\label{eq: first shell}
    \frac{\lambda_\mathrm{min}}{M_2} \simeq 1 - \kappa \exp \left[-\frac{\mathfrak{r}^2}{8} \left( 1+\frac{2}{\gamma}\right) \right],
\end{equation}
where 
\begin{equation}
    \kappa = - \min_\mathbf{Q} \bigg\lbrace \text{lower eigenvalue of} \sum_{\mathbf{G}\in(\Lambda')^*,\,\ell_B\abs{\mathbf{G}}=\mathfrak{r}} e^{-i\mathbf{G}\cdot \mathbf{r}_0} \mathbb{t}_{\mathbf{Q}}\left(\frac{\mathbf{L_\mathbf{G}}}{2} \right)\bigg\rbrace.
\end{equation}
Eq.~\eqref{eq: first shell} keeps only the first shell of $(\Lambda')^*$, so it is reliable when $\kappa e^{-\mathfrak{r}^2(1+2/\gamma)/8}\ll 1$. For every lattice in Table~\ref{tab:kappa} with $N_p\geq 3$, it agrees with the full sum in Eq.~\eqref{eq: H Gaussian} to better than $1\%$. The exception is $N_p=2$, where $\kappa e^{-\mathfrak{r}^2/8}=4e^{-\pi/2}\approx 0.83$. For sharp peaks, the contact weight of a pair function is set by its values at the peaks, and every function in $\mathbb{E}_\mathbf{Q}$ has two zeros per unit cell whose positions move with $\mathbf{Q}$; for some $\mathbf{Q}$, one of them vanishes at both peaks. Consequently, $\lambda_\mathrm{min}$ saturates instead of growing with $M_2$: for the square lattice with $N_p=2$, it approaches $0.91$, so this floor never exceeds $\Delta_3^\mathrm{0LL}$. At least three peaks per unit cell are needed for the floor to grow with $\gamma$, which is the sampling threshold of the charge-$2e$ Bargmann--Fock space \cite{bargmann1971completeness,daubechies1988frames,seip1992density}. For two-dimensional Bravais lattices, $0 \leq\kappa \leq 6.$ For the thirteen lattices in Fig. \ref{fig: finer_hexagonal} and Fig. \ref{fig: finer_square}, we can calculate $\kappa$ exactly. The results are listed in Table \ref{tab:kappa}. As can be seen there, all values of $\kappa$ follow the appropriate bounds.

\begin{table}[t]
\caption{\label{tab:kappa}Coefficient $\kappa$ of the fractional discount, ${1-\lambda_{\min}/M_2}\simeq\kappa\,e^{-\mathfrak{r}^2(1+2/\gamma)/8}$, for equal peaks of sharpness $\gamma$ on the sites of the finer lattices $\Lambda'$ of Tables~\ref{tab:finer_hexagonal} and~\ref{tab:finer_square}. Here $\mathfrak{r}^2=\ell_B^2|\mathbf G_\mathrm{gap}|^2$, with $\mathbf G_\mathrm{gap}$ a shortest nonzero vector of $(\Lambda')^*$, and $\kappa$ is fixed by the vectors of $(\Lambda')^*$ of that length.}
\vspace{4pt}
\centering
\renewcommand{\arraystretch}{1.25}
\begin{tabular}{lcc}
\hline\hline
Name & $N_p$ & $\kappa$ \\
\hline
\multicolumn{3}{l}{\emph{Square moir\'e lattice}} \\
square & 2 & $4$ \\
rhombic & 3 & $2$ \\
square & 4 & $4$ \\
square & 5 & $2\sqrt{2}$ \\
oblique & 6 & $2$ \\
oblique & 7 & $2$ \\
square & 8 & $4$ \\
\hline
\multicolumn{3}{l}{\emph{Hexagonal moir\'e lattice}} \\
hexagonal & 3 & $2\sqrt{3}$ \\
hexagonal & 4 & $3$ \\
rhombic & 5 & $2$ \\
oblique & 6 & $2$ \\
hexagonal & 7 & $2\sqrt{3}$ \\
rhombic & 8 & $4$ \\
\hline\hline
\end{tabular}
\end{table}

Finally, we comment on the localization parameter $\gamma.$ So far, it has been regarded as a tunable parameter that can approach $+\infty.$ This is not true! Recall that our theory based on $\hat{\mathcal{H}}_3$ assumes that the remainder, and in particular, $\hat{\mathcal{H}}_5,$ is small. We want Eq. \eqref{eq: Yvv} to be small:
\begin{equation}
   \frac{32}{5}d_g^2 \abs{\mathcal{Y}_{v\bar{v}}(\mathbf{Z})} = \frac{32}{5}d_g^2\abs{-\frac{1}{4\ell_B^2} + \frac{1}{8} \nabla_{\mathbf{Z}}^2 \ln w(\mathbf{Z})} \ll 1.
\end{equation}
Away from the peaks, this quantity is negligible. Near the peaks, $w(\mathbf{Z}) \simeq \gamma \exp \left(-\gamma\abs{\mathbf{Z}-\mathbf{r}_p}^2/2\ell_B^2 \right),$ and $\nabla^2_\mathbf{Z}\ln w(\mathbf{Z}) = -2\gamma/\ell_B^2.$ Thus, we have a restriction on $\gamma$:
\begin{equation}
    \frac{8d_g^2}{5\ell_B^2}(\gamma+1) \lesssim 1 \rightarrow \gamma \lesssim \frac{5\ell_B^2}{8d_g^2}-1.
\end{equation}

\begin{figure}
    \centering
    \includegraphics[width=\linewidth]{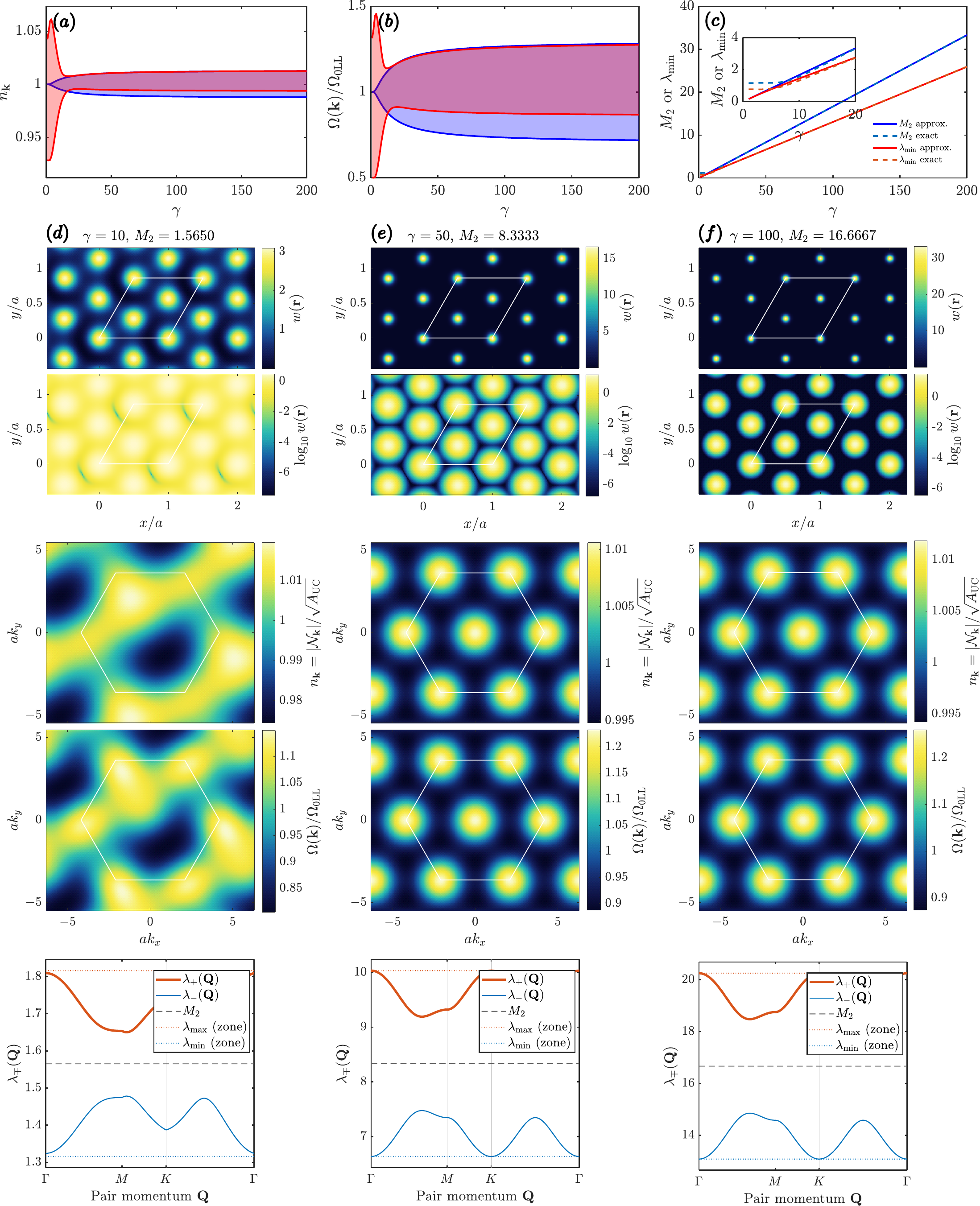}
    \caption{\textbf{Properties of a \texttt{triangular1} lattice.} Here, $\kappa = 2\sqrt{3}$ and $\mathfrak{r} = \sqrt{3} \mathfrak{r}(\Lambda)$. (a) Plot of the range of $n_\mathbf{k}$ as a function of $\gamma$ from exact calculations (red) and from  Eq. \eqref{eq: bounds on n_k}. (b) Plot of the range of $\Omega(\mathbf{k})$ as a function of $\gamma$ from exact calculations (red) and from  Eq. \eqref{eq: bounds on omega}. (c) Plot of $M_2$ (blue) and $\lambda_\mathrm{min}$ (red) as a function of $\gamma$. In panels (d), (e), and (f), displayed vertically, we show $w(\mathbf{r})$ and $\log_{10}w(\mathbf{r})$ over real space in the first two plots, $n_\mathbf{k}$ and $\Omega(\mathbf{k})$ over momentum space in the next two plots, and the eigenvalues $\lambda_\pm(\mathbf{Q})$ of $\mathbb{H}(\mathbf{Q})$ along high-symmetry lines in the Brillouin zone in the last plot for $\gamma=10,50,100$, respectively. }
    \label{fig:lattice1}
\end{figure}

\begin{figure}
    \centering
    \includegraphics[width=\linewidth]{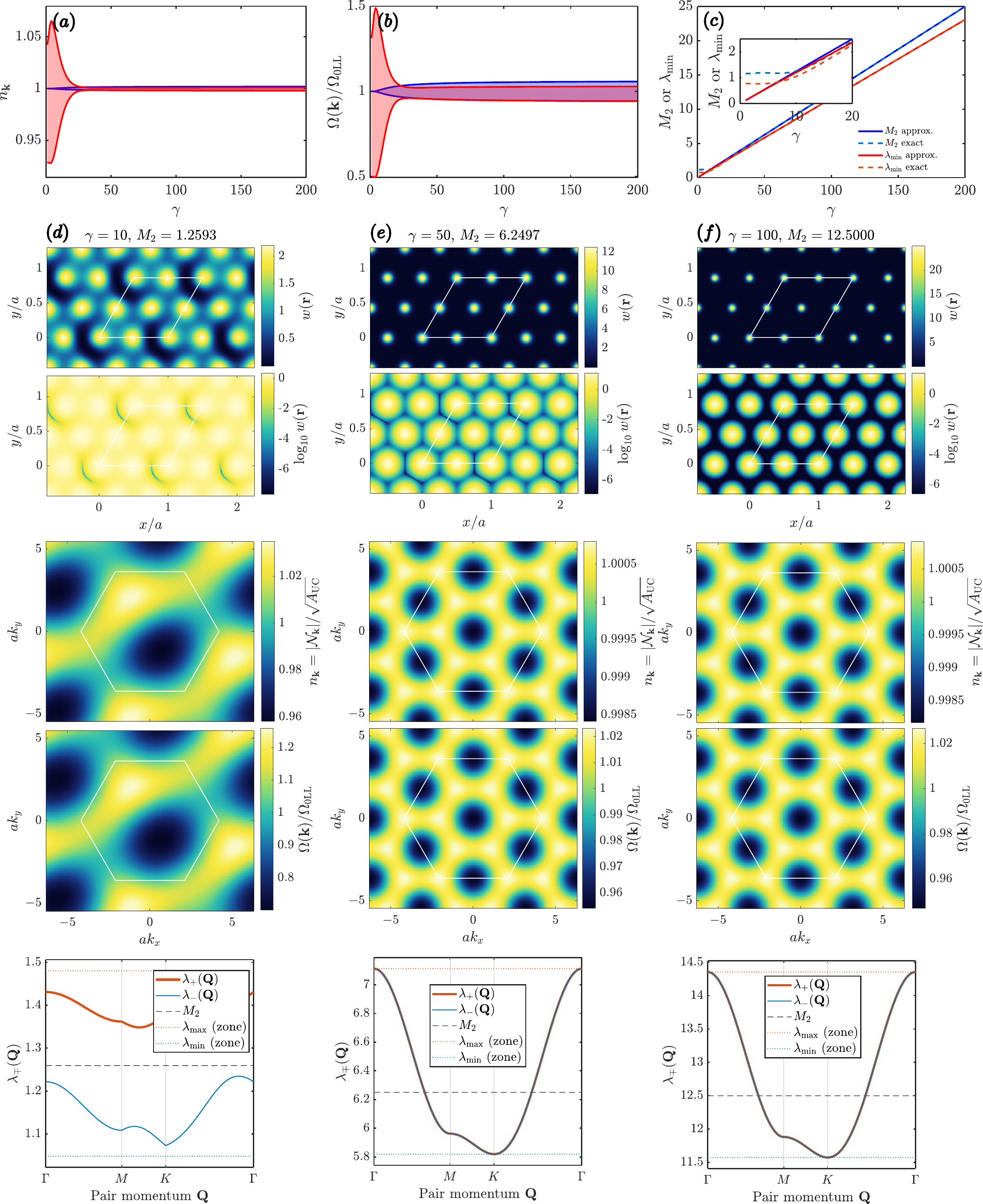}
    \caption{\textbf{Properties of a \texttt{triangular2} lattice.} Here, $\kappa = 3$ and $\mathfrak{r} = 2 \mathfrak{r}(\Lambda)$. (a) Plot of the range of $n_\mathbf{k}$ as a function of $\gamma$ from exact calculations (red) and from  Eq. \eqref{eq: bounds on n_k}. (b) Plot of the range of $\Omega(\mathbf{k})$ as a function of $\gamma$ from exact calculations (red) and from  Eq. \eqref{eq: bounds on omega}. (c) Plot of $M_2$ (blue) and $\lambda_\mathrm{min}$ (red) as a function of $\gamma$. In panels (d), (e), and (f), displayed vertically, we show $w(\mathbf{r})$ and $\log_{10}w(\mathbf{r})$ over real space in the first two plots, $n_\mathbf{k}$ and $\Omega(\mathbf{k})$ over momentum space in the next two plots, and the eigenvalues $\lambda_\pm(\mathbf{Q})$ of $\mathbb{H}(\mathbf{Q})$ along high-symmetry lines in the Brillouin zone in the last plot for $\gamma=10,50,100$, respectively. }
    \label{fig:lattice2}
\end{figure}

\begin{figure}
    \centering
    \includegraphics[width=\linewidth]{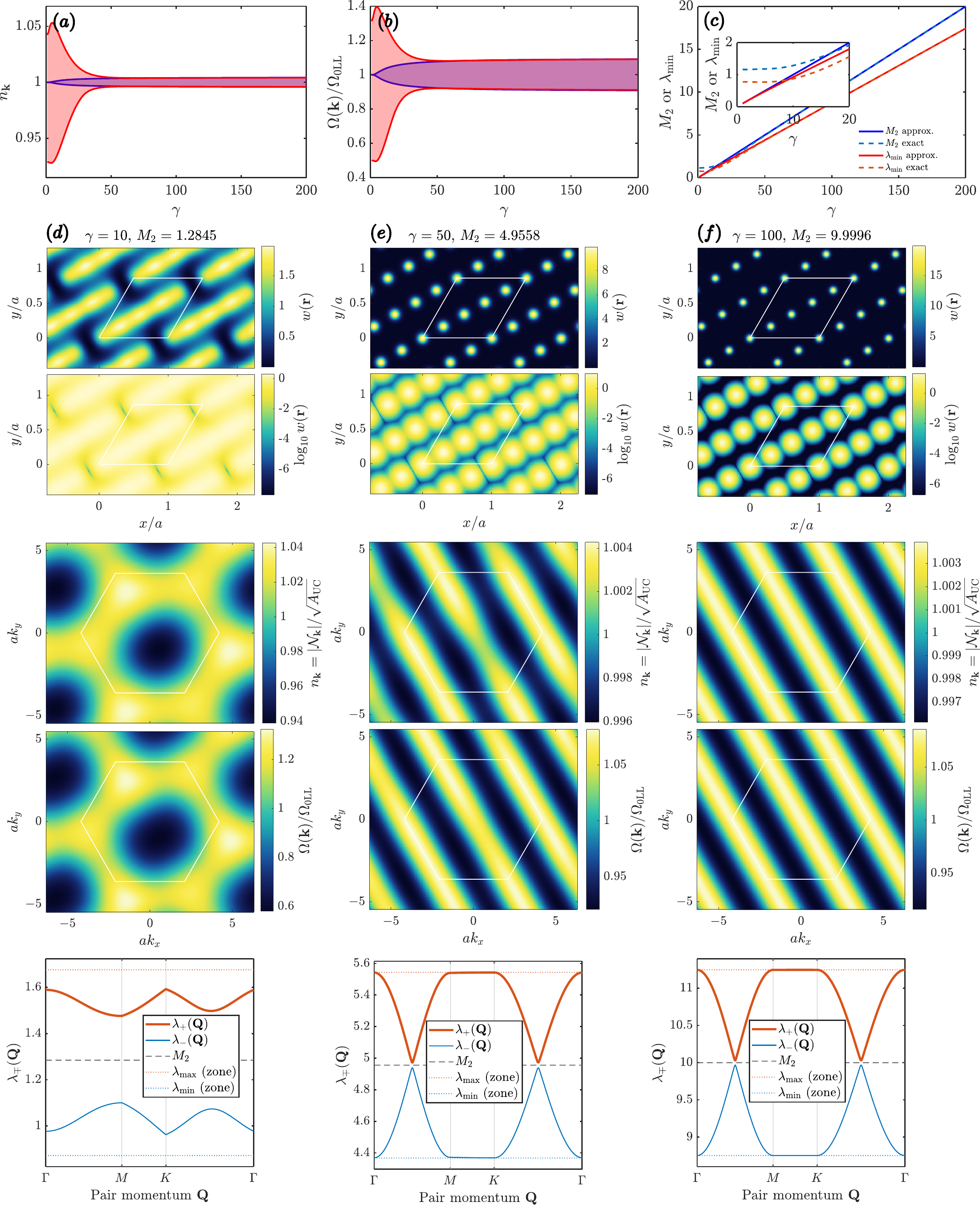}
    \caption{\textbf{Properties of a \texttt{triangular3} lattice.} Here, $\kappa = 2$ and $\mathfrak{r} = \sqrt{3} \mathfrak{r}(\Lambda)$. (a) Plot of the range of $n_\mathbf{k}$ as a function of $\gamma$ from exact calculations (red) and from  Eq. \eqref{eq: bounds on n_k}. (b) Plot of the range of $\Omega(\mathbf{k})$ as a function of $\gamma$ from exact calculations (red) and from  Eq. \eqref{eq: bounds on omega}. (c) Plot of $M_2$ (blue) and $\lambda_\mathrm{min}$ (red) as a function of $\gamma$. In panels (d), (e), and (f), displayed vertically, we show $w(\mathbf{r})$ and $\log_{10}w(\mathbf{r})$ over real space in the first two plots, $n_\mathbf{k}$ and $\Omega(\mathbf{k})$ over momentum space in the next two plots, and the eigenvalues $\lambda_\pm(\mathbf{Q})$ of $\mathbb{H}(\mathbf{Q})$ along high-symmetry lines in the Brillouin zone in the last plot for $\gamma=10,50,100$, respectively. }
    \label{fig:lattice3}
\end{figure}

\begin{figure}
    \centering
    \includegraphics[width=\linewidth]{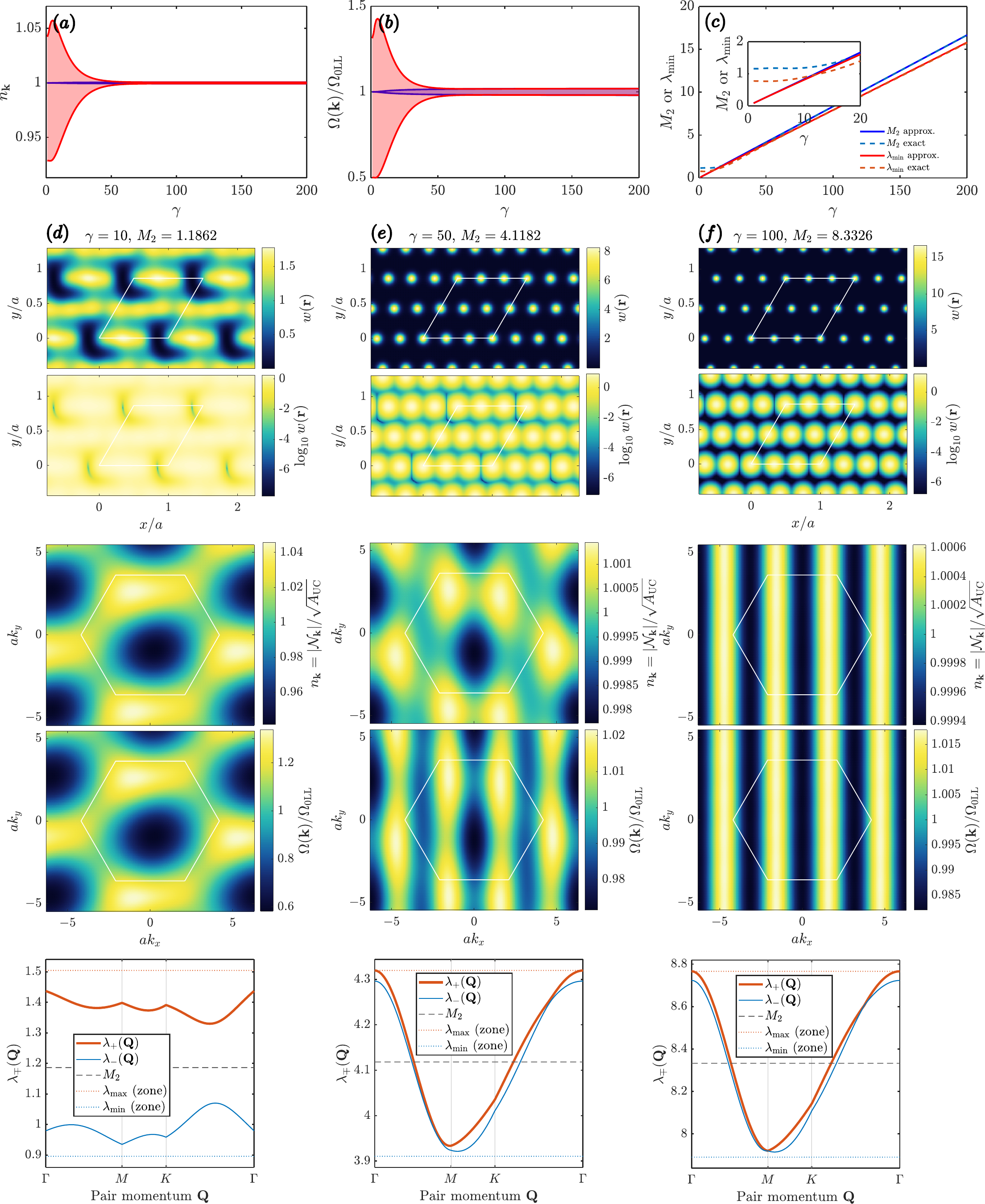}
    \caption{\textbf{Properties of a \texttt{triangular4} lattice.} Here, $\kappa = 2$ and $\mathfrak{r} = 2\mathfrak{r}(\Lambda)$. (a) Plot of the range of $n_\mathbf{k}$ as a function of $\gamma$ from exact calculations (red) and from  Eq. \eqref{eq: bounds on n_k}. (b) Plot of the range of $\Omega(\mathbf{k})$ as a function of $\gamma$ from exact calculations (red) and from  Eq. \eqref{eq: bounds on omega}. (c) Plot of $M_2$ (blue) and $\lambda_\mathrm{min}$ (red) as a function of $\gamma$. In panels (d), (e), and (f), displayed vertically, we show $w(\mathbf{r})$ and $\log_{10}w(\mathbf{r})$ over real space in the first two plots, $n_\mathbf{k}$ and $\Omega(\mathbf{k})$ over momentum space in the next two plots, and the eigenvalues $\lambda_\pm(\mathbf{Q})$ of $\mathbb{H}(\mathbf{Q})$ along high-symmetry lines in the Brillouin zone in the last plot for $\gamma=10,50,100$, respectively. }
    \label{fig:lattice4}
\end{figure}

\begin{figure}
    \centering
    \includegraphics[width=\linewidth]{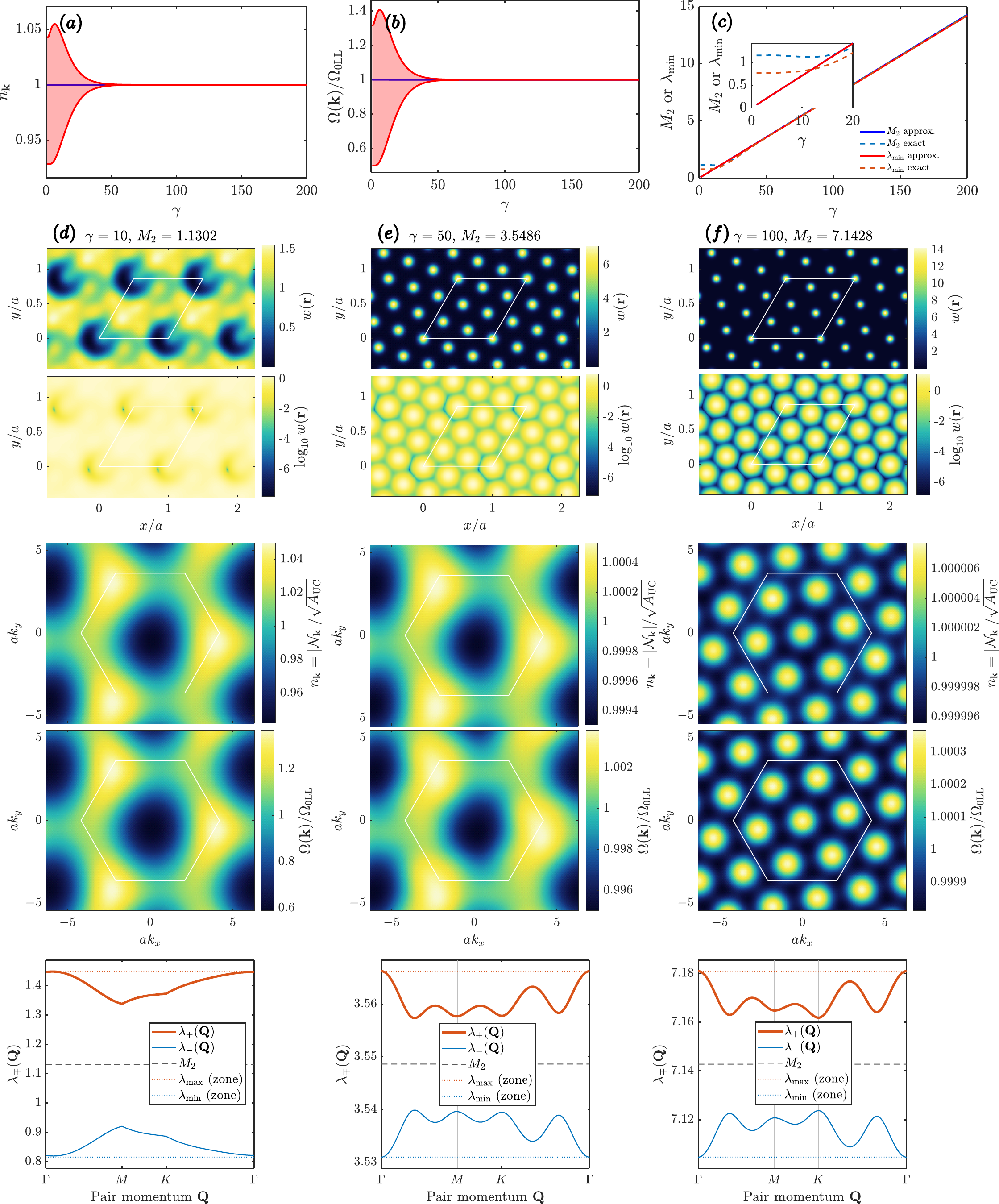}
    \caption{\textbf{Properties of a \texttt{triangular5} lattice.} Here, $\kappa = 2\sqrt{3}$ and $\mathfrak{r} = \sqrt{7}\mathfrak{r}(\Lambda)$. (a) Plot of the range of $n_\mathbf{k}$ as a function of $\gamma$ from exact calculations (red) and from  Eq. \eqref{eq: bounds on n_k}. (b) Plot of the range of $\Omega(\mathbf{k})$ as a function of $\gamma$ from exact calculations (red) and from  Eq. \eqref{eq: bounds on omega}. (c) Plot of $M_2$ (blue) and $\lambda_\mathrm{min}$ (red) as a function of $\gamma$. In panels (d), (e), and (f), displayed vertically, we show $w(\mathbf{r})$ and $\log_{10}w(\mathbf{r})$ over real space in the first two plots, $n_\mathbf{k}$ and $\Omega(\mathbf{k})$ over momentum space in the next two plots, and the eigenvalues $\lambda_\pm(\mathbf{Q})$ of $\mathbb{H}(\mathbf{Q})$ along high-symmetry lines in the Brillouin zone in the last plot for $\gamma=10,50,100$, respectively.}
    \label{fig:lattice5}
\end{figure}

\begin{figure}
    \centering
    \includegraphics[width=\linewidth]{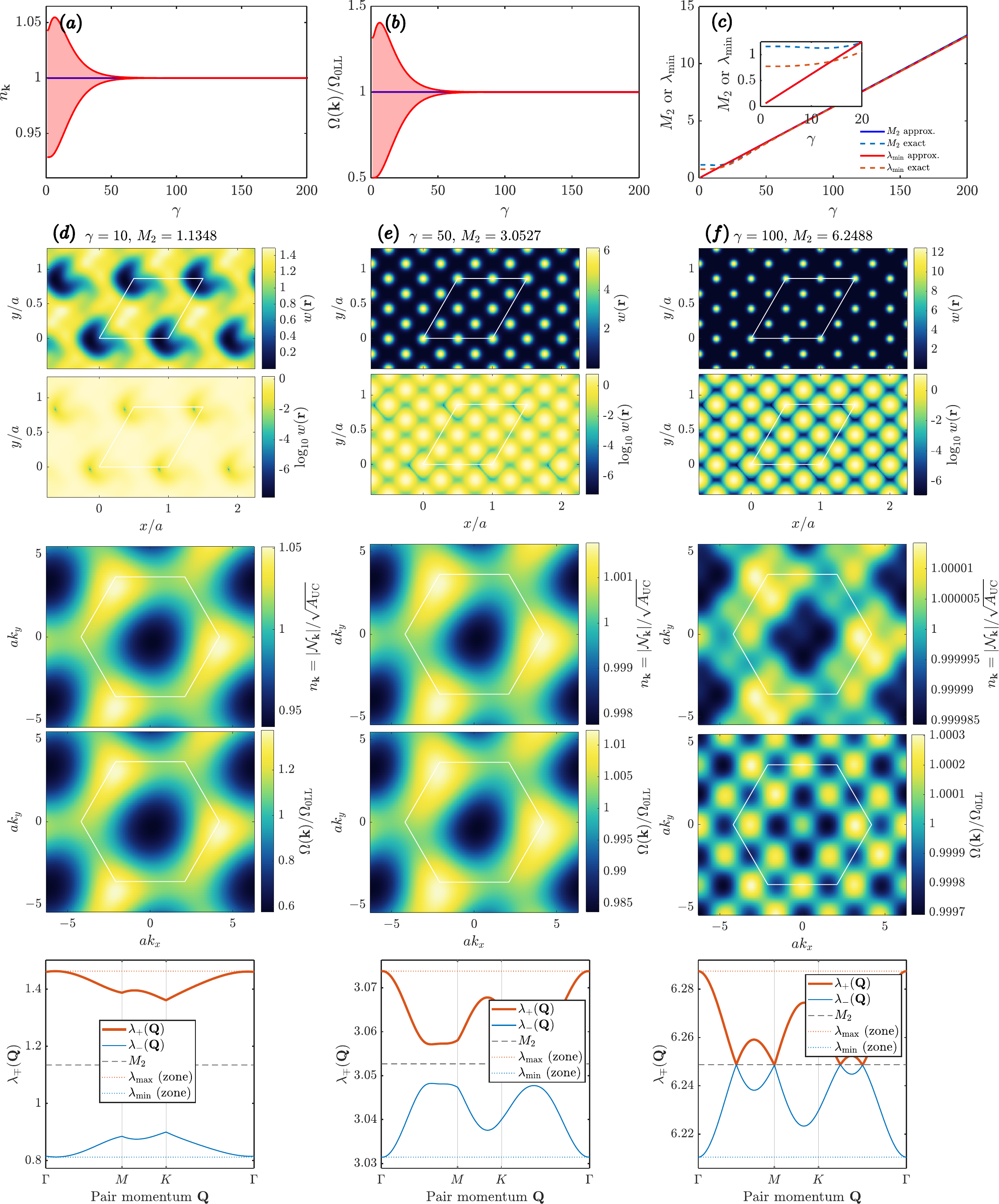}
    \caption{\textbf{Properties of a \texttt{triangular6} lattice.} Here, $\kappa = 4$ and $\mathfrak{r} = \sqrt{7}\mathfrak{r}(\Lambda)$. (a) Plot of the range of $n_\mathbf{k}$ as a function of $\gamma$ from exact calculations (red) and from  Eq. \eqref{eq: bounds on n_k}. (b) Plot of the range of $\Omega(\mathbf{k})$ as a function of $\gamma$ from exact calculations (red) and from  Eq. \eqref{eq: bounds on omega}. (c) Plot of $M_2$ (blue) and $\lambda_\mathrm{min}$ (red) as a function of $\gamma$. In panels (d), (e), and (f), displayed vertically, we show $w(\mathbf{r})$ and $\log_{10}w(\mathbf{r})$ over real space in the first two plots, $n_\mathbf{k}$ and $\Omega(\mathbf{k})$ over momentum space in the next two plots, and the eigenvalues $\lambda_\pm(\mathbf{Q})$ of $\mathbb{H}(\mathbf{Q})$ along high-symmetry lines in the Brillouin zone in the last plot for $\gamma=10,50,100$, respectively. }
    \label{fig:lattice6}
\end{figure}

\begin{figure}
    \centering
    \includegraphics[width=0.87\linewidth]{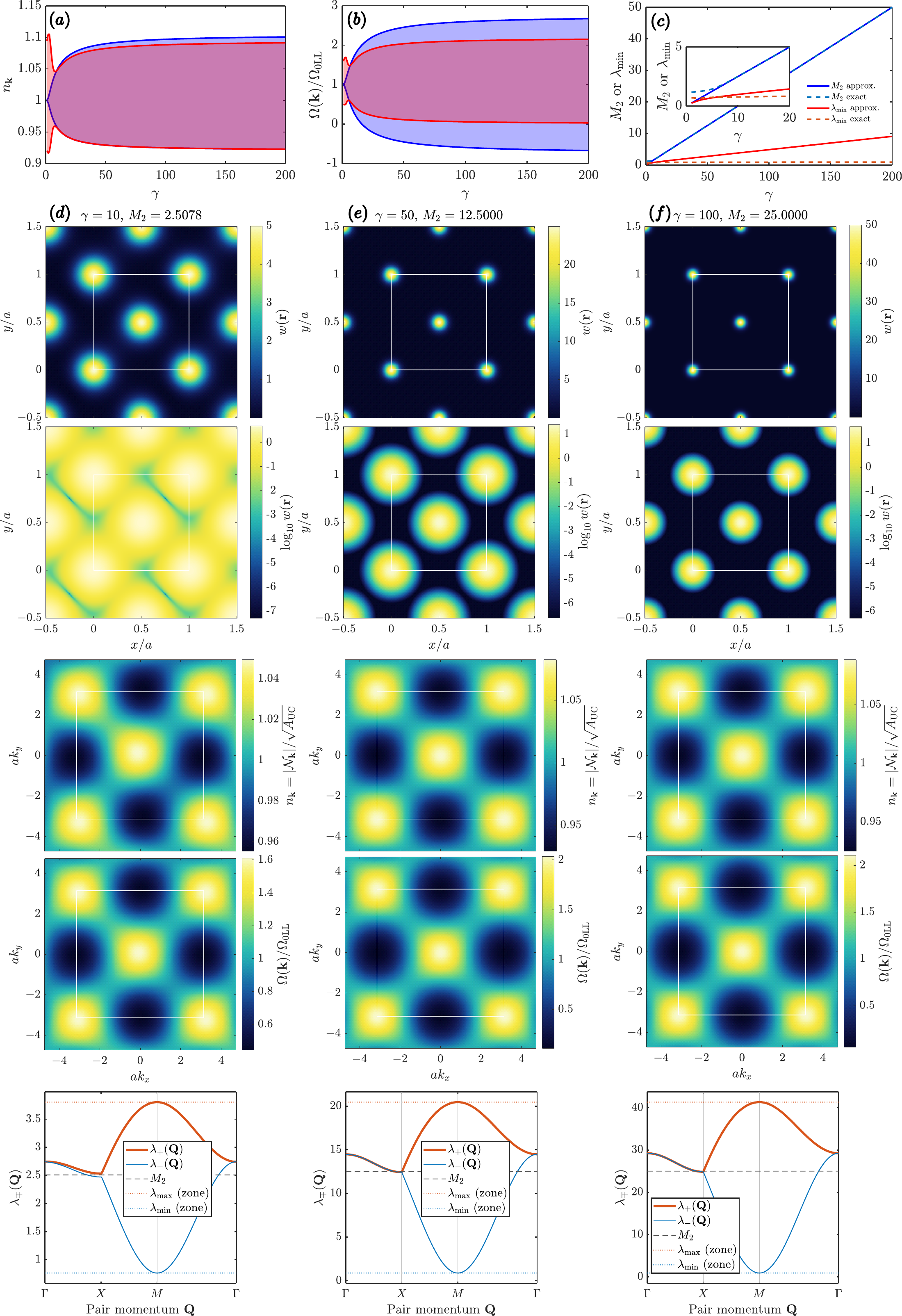}
    \caption{\textbf{Properties of a \texttt{square1} lattice.} Here, $\kappa = 4$ and $\mathfrak{r} = \sqrt{2}\mathfrak{r}(\Lambda)$. (a) Plot of the range of $n_\mathbf{k}$ as a function of $\gamma$ from exact calculations (red) and from  Eq. \eqref{eq: bounds on n_k}. (b) Plot of the range of $\Omega(\mathbf{k})$ as a function of $\gamma$ from exact calculations (red) and from  Eq. \eqref{eq: bounds on omega}. (c) Plot of $M_2$ (blue) and $\lambda_\mathrm{min}$ (red) as a function of $\gamma$. In panels (d), (e), and (f), displayed vertically, we show $w(\mathbf{r})$ and $\log_{10}w(\mathbf{r})$ over real space in the first two plots, $n_\mathbf{k}$ and $\Omega(\mathbf{k})$ over momentum space in the next two plots, and the eigenvalues $\lambda_\pm(\mathbf{Q})$ of $\mathbb{H}(\mathbf{Q})$ along high-symmetry lines in the Brillouin zone in the last plot for $\gamma=10,50,100$, respectively. }
    \label{fig:rec1}
\end{figure}

\begin{figure}
    \centering
    \includegraphics[width=0.87\linewidth]{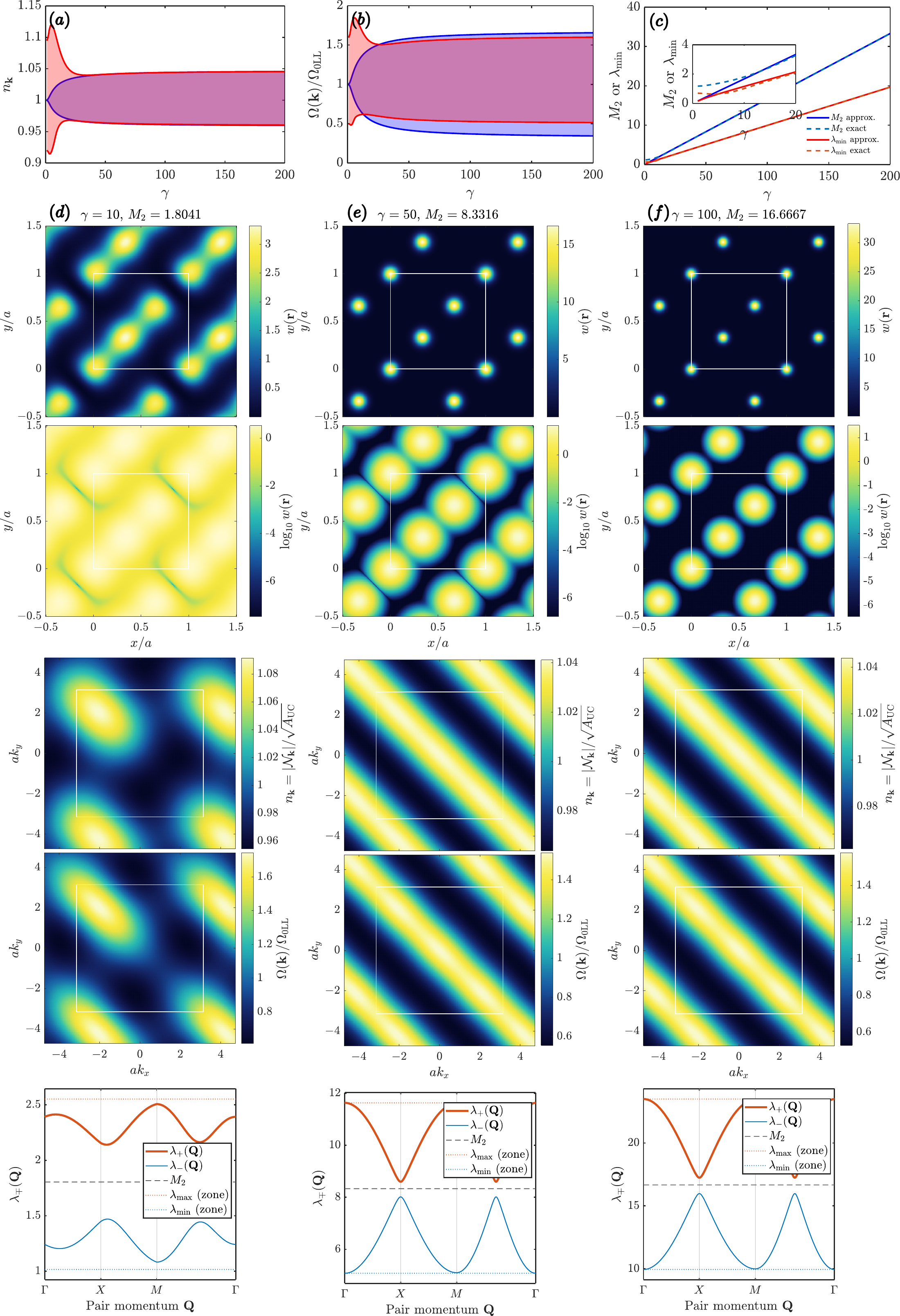}
    \caption{\textbf{Properties of a \texttt{square2} lattice.} Here, $\kappa = 2$ and $\mathfrak{r} = \sqrt{2}\mathfrak{r}(\Lambda)$. (a) Plot of the range of $n_\mathbf{k}$ as a function of $\gamma$ from exact calculations (red) and from  Eq. \eqref{eq: bounds on n_k}. (b) Plot of the range of $\Omega(\mathbf{k})$ as a function of $\gamma$ from exact calculations (red) and from  Eq. \eqref{eq: bounds on omega}. (c) Plot of $M_2$ (blue) and $\lambda_\mathrm{min}$ (red) as a function of $\gamma$. In panels (d), (e), and (f), displayed vertically, we show $w(\mathbf{r})$ and $\log_{10}w(\mathbf{r})$ over real space in the first two plots, $n_\mathbf{k}$ and $\Omega(\mathbf{k})$ over momentum space in the next two plots, and the eigenvalues $\lambda_\pm(\mathbf{Q})$ of $\mathbb{H}(\mathbf{Q})$ along high-symmetry lines in the Brillouin zone in the last plot for $\gamma=10,50,100$, respectively. }
    \label{fig:rec2}
\end{figure}

\begin{figure}
    \centering
    \includegraphics[width=0.87\linewidth]{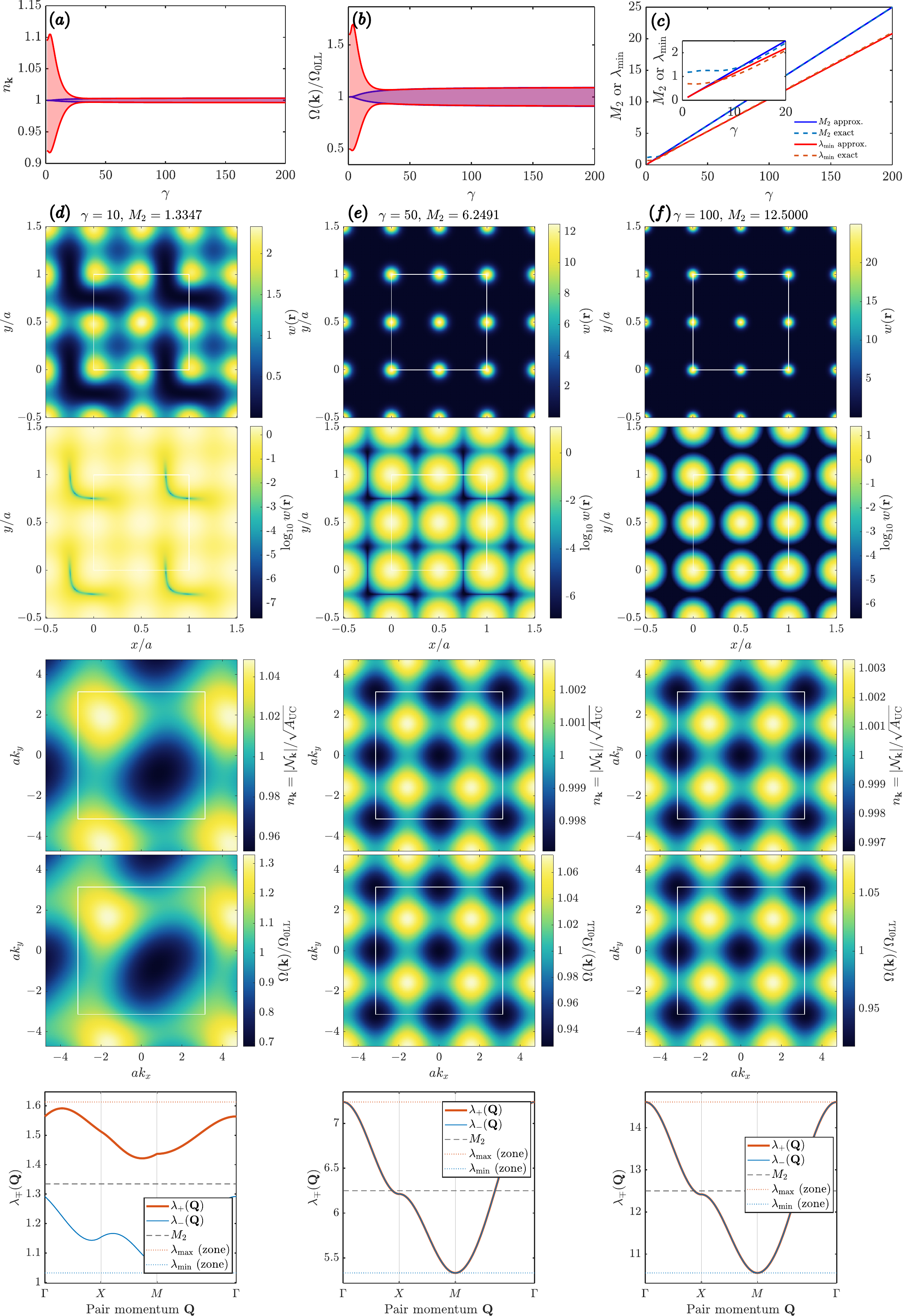}
    \caption{\textbf{Properties of a \texttt{square3} lattice.} Here, $\kappa = 4$ and $\mathfrak{r} = 2\mathfrak{r}(\Lambda)$. (a) Plot of the range of $n_\mathbf{k}$ as a function of $\gamma$ from exact calculations (red) and from  Eq. \eqref{eq: bounds on n_k}. (b) Plot of the range of $\Omega(\mathbf{k})$ as a function of $\gamma$ from exact calculations (red) and from  Eq. \eqref{eq: bounds on omega}. (c) Plot of $M_2$ (blue) and $\lambda_\mathrm{min}$ (red) as a function of $\gamma$. In panels (d), (e), and (f), displayed vertically, we show $w(\mathbf{r})$ and $\log_{10}w(\mathbf{r})$ over real space in the first two plots, $n_\mathbf{k}$ and $\Omega(\mathbf{k})$ over momentum space in the next two plots, and the eigenvalues $\lambda_\pm(\mathbf{Q})$ of $\mathbb{H}(\mathbf{Q})$ along high-symmetry lines in the Brillouin zone in the last plot for $\gamma=10,50,100$, respectively. }
    \label{fig:rec3}
\end{figure}

\begin{figure}
    \centering
    \includegraphics[width=0.87\linewidth]{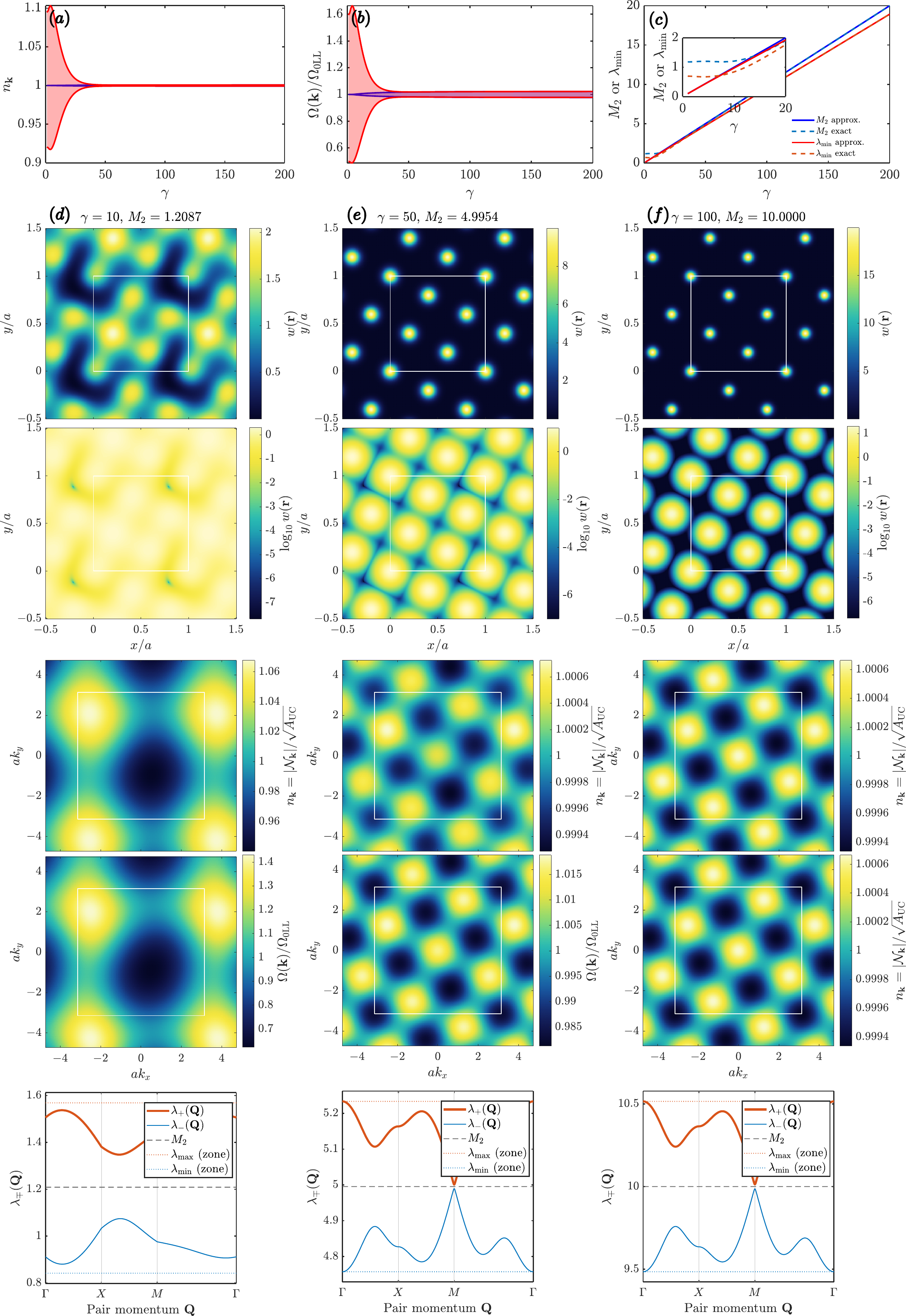}
    \caption{\textbf{Properties of a \texttt{square4} lattice.} Here, $\kappa = 2\sqrt2$ and $\mathfrak{r} = \sqrt5\mathfrak{r}(\Lambda)$. (a) Plot of the range of $n_\mathbf{k}$ as a function of $\gamma$ from exact calculations (red) and from  Eq. \eqref{eq: bounds on n_k}. (b) Plot of the range of $\Omega(\mathbf{k})$ as a function of $\gamma$ from exact calculations (red) and from  Eq. \eqref{eq: bounds on omega}. (c) Plot of $M_2$ (blue) and $\lambda_\mathrm{min}$ (red) as a function of $\gamma$. In panels (d), (e), and (f), displayed vertically, we show $w(\mathbf{r})$ and $\log_{10}w(\mathbf{r})$ over real space in the first two plots, $n_\mathbf{k}$ and $\Omega(\mathbf{k})$ over momentum space in the next two plots, and the eigenvalues $\lambda_\pm(\mathbf{Q})$ of $\mathbb{H}(\mathbf{Q})$ along high-symmetry lines in the Brillouin zone in the last plot for $\gamma=10,50,100$, respectively. }
    \label{fig:rec4}
\end{figure}

\begin{figure}
    \centering
    \includegraphics[width=0.87\linewidth]{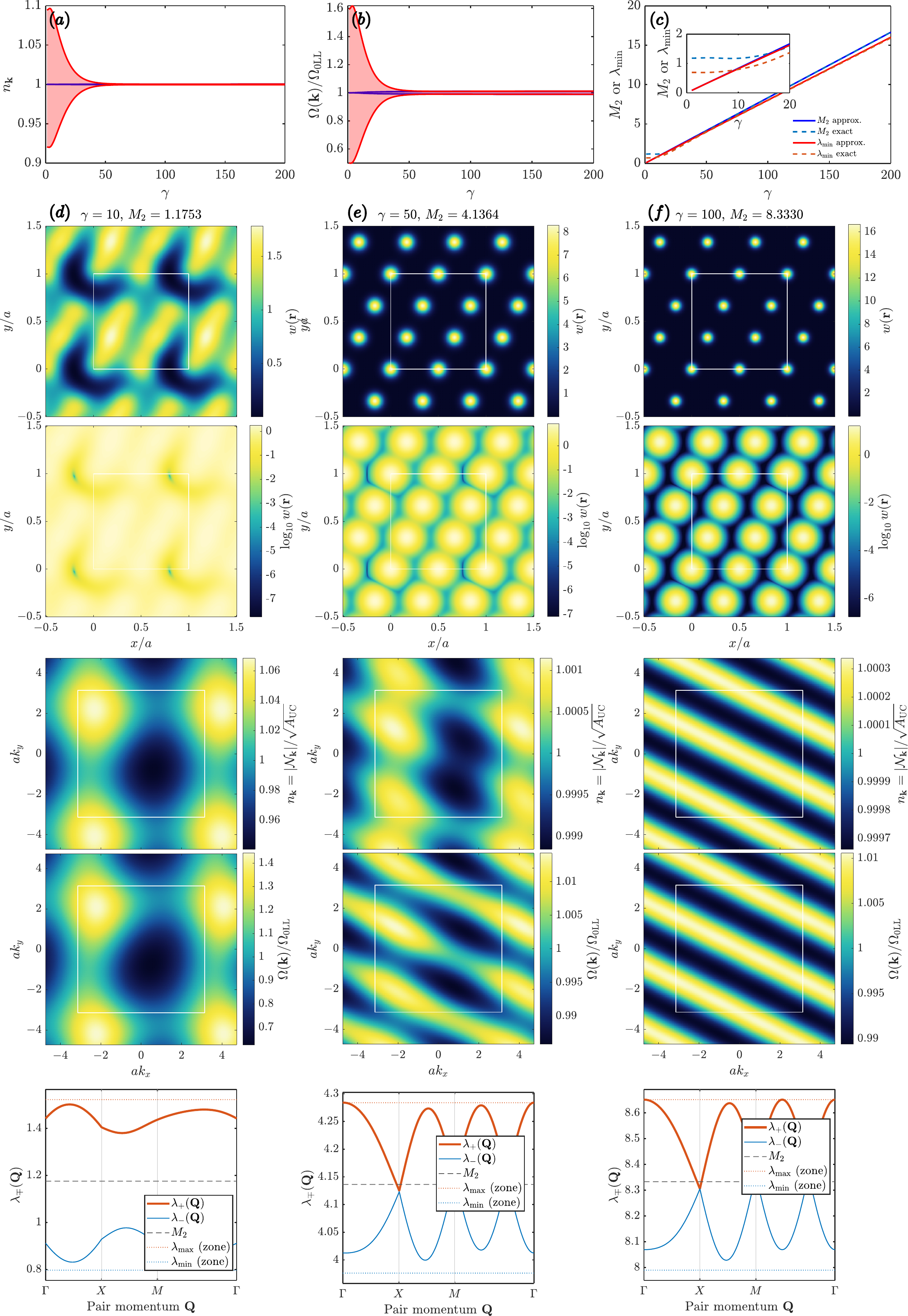}
    \caption{\textbf{Properties of a \texttt{square5} lattice.} Here, $\kappa = 2$ and $\mathfrak{r} = \sqrt5\mathfrak{r}(\Lambda)$. (a) Plot of the range of $n_\mathbf{k}$ as a function of $\gamma$ from exact calculations (red) and from  Eq. \eqref{eq: bounds on n_k}. (b) Plot of the range of $\Omega(\mathbf{k})$ as a function of $\gamma$ from exact calculations (red) and from  Eq. \eqref{eq: bounds on omega}. (c) Plot of $M_2$ (blue) and $\lambda_\mathrm{min}$ (red) as a function of $\gamma$. In panels (d), (e), and (f), displayed vertically, we show $w(\mathbf{r})$ and $\log_{10}w(\mathbf{r})$ over real space in the first two plots, $n_\mathbf{k}$ and $\Omega(\mathbf{k})$ over momentum space in the next two plots, and the eigenvalues $\lambda_\pm(\mathbf{Q})$ of $\mathbb{H}(\mathbf{Q})$ along high-symmetry lines in the Brillouin zone in the last plot for $\gamma=10,50,100$, respectively. }
    \label{fig:rec5}
\end{figure}

\begin{figure}
    \centering
    \includegraphics[width=0.87\linewidth]{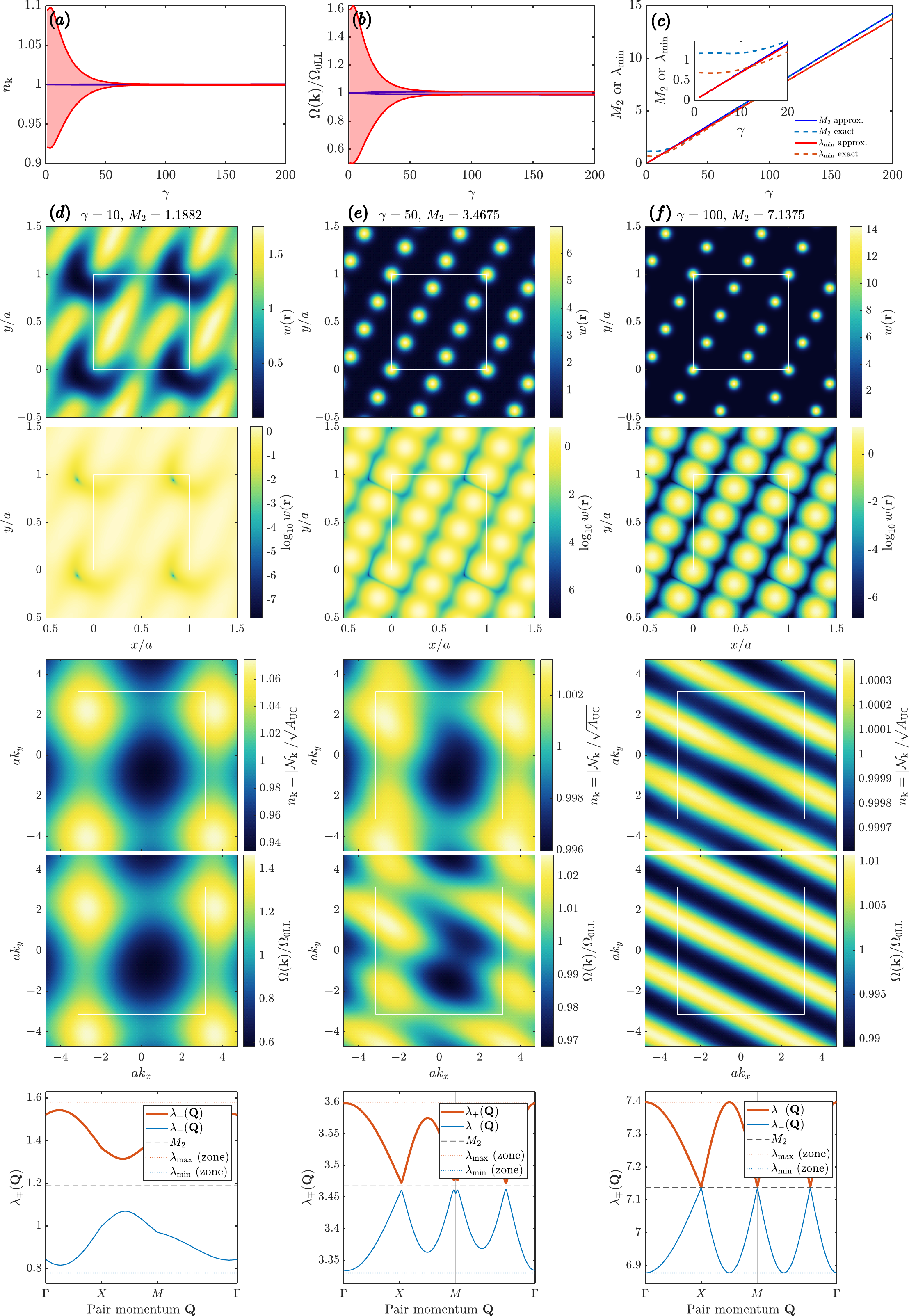}
    \caption{\textbf{Properties of a \texttt{square6} lattice.} Here, $\kappa = 2$ and $\mathfrak{r} = \sqrt5\mathfrak{r}(\Lambda)$. (a) Plot of the range of $n_\mathbf{k}$ as a function of $\gamma$ from exact calculations (red) and from  Eq. \eqref{eq: bounds on n_k}. (b) Plot of the range of $\Omega(\mathbf{k})$ as a function of $\gamma$ from exact calculations (red) and from  Eq. \eqref{eq: bounds on omega}. (c) Plot of $M_2$ (blue) and $\lambda_\mathrm{min}$ (red) as a function of $\gamma$. In panels (d), (e), and (f), displayed vertically, we show $w(\mathbf{r})$ and $\log_{10}w(\mathbf{r})$ over real space in the first two plots, $n_\mathbf{k}$ and $\Omega(\mathbf{k})$ over momentum space in the next two plots, and the eigenvalues $\lambda_\pm(\mathbf{Q})$ of $\mathbb{H}(\mathbf{Q})$ along high-symmetry lines in the Brillouin zone in the last plot for $\gamma=10,50,100$, respectively. }
    \label{fig:rec6}
\end{figure}

\begin{figure}
    \centering
    \includegraphics[width=0.87\linewidth]{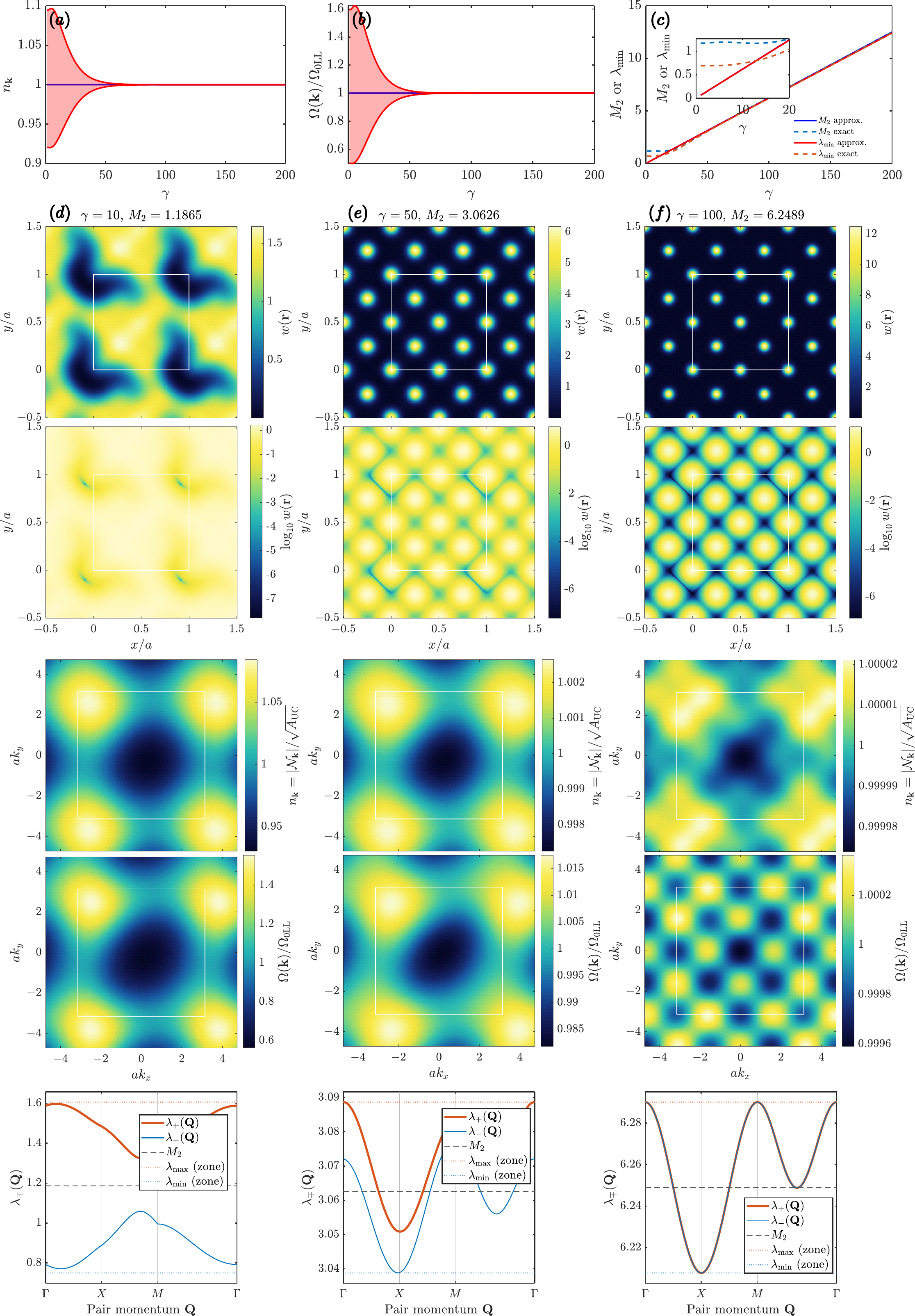}
    \caption{\textbf{Properties of a \texttt{square7} lattice.} Here, $\kappa = 4$ and $\mathfrak{r} = 2\sqrt2\mathfrak{r}(\Lambda)$. (a) Plot of the range of $n_\mathbf{k}$ as a function of $\gamma$ from exact calculations (red) and from  Eq. \eqref{eq: bounds on n_k}. (b) Plot of the range of $\Omega(\mathbf{k})$ as a function of $\gamma$ from exact calculations (red) and from  Eq. \eqref{eq: bounds on omega}. (c) Plot of $M_2$ (blue) and $\lambda_\mathrm{min}$ (red) as a function of $\gamma$. In panels (d), (e), and (f), displayed vertically, we show $w(\mathbf{r})$ and $\log_{10}w(\mathbf{r})$ over real space in the first two plots, $n_\mathbf{k}$ and $\Omega(\mathbf{k})$ over momentum space in the next two plots, and the eigenvalues $\lambda_\pm(\mathbf{Q})$ of $\mathbb{H}(\mathbf{Q})$ along high-symmetry lines in the Brillouin zone in the last plot for $\gamma=10,50,100$, respectively. }
    \label{fig:rec7}
\end{figure}

Simulation results of $w(\mathbf{r}),$ $n_\mathbf{k},$ $\Omega_\mathbf{k},$ $\lambda_\mathrm{min},$ $\lambda_\mathrm{max},$ and $M_2$ for the lattices listed in Fig. \ref{fig: finer_hexagonal} and Fig. \ref{fig: finer_square} are shown in Figs. \ref{fig:lattice1}, \ref{fig:lattice2}, \ref{fig:lattice3}, \ref{fig:lattice4}, \ref{fig:lattice5}, \ref{fig:lattice6}, \ref{fig:rec1}, \ref{fig:rec2}, \ref{fig:rec3}, \ref{fig:rec4}, \ref{fig:rec5}, \ref{fig:rec6}, and \ref{fig:rec7}. In each of these figures, (a) shows a plot of the bounds on $n_\mathbf{k}$ calculated from the exact model in red and those calculated from the approximate Gaussian model in Eq. \eqref{eq: bounds on n_k} in blue; (b) shows a plot of the bounds on the Berry curvature normalized by $\Omega_\mathrm{0LL}=\ell_B^2$ calculated from the exact model in red and those calculated from the approximate Gaussian model in Eq. \eqref{eq: bounds on omega} in blue; (c) shows $M_2$ and $\lambda_\mathrm{min}$ calculated both exactly and approximately. In panels (d), (e), and (f), displayed vertically, we show $w(\mathbf{r})$ and $\log_{10}w(\mathbf{r})$ over real space in the first two plots, $n_\mathbf{k}$ and $\Omega(\mathbf{k})$ over momentum space in the next two plots, and the eigenvalues $\lambda_\pm(\mathbf{Q})$ of $\mathbb{H}(\mathbf{Q})$ along high-symmetry lines in the Brillouin zone in the last plot for $\gamma=10,50,100,$ respectively. In panels (d), (e), and (f), all calculations are done using the exact models. With the exception of the results in Fig. \ref{fig:rec1}, we see that the exact results agree with the approximate results in all other cases for sufficiently large $\gamma.$ As $\gamma$ gets larger, we observe from the plots of $w(\mathbf{r})$ that the weight becomes more localized around the peak centers. As $N_p$ gets larger, we see that $(M_2-\lambda_\mathrm{min})/M_2\rightarrow0$ and $n_\mathbf{k}$ and $\Omega_\mathbf{k}$ become flatter for sufficiently large $\gamma.$ 
 
\end{document}